\pdfoutput=1
\documentclass[sigconf,nonacm]{acmart}

\usepackage{tikz}
\usetikzlibrary{arrows.meta,positioning,calc,shapes.geometric,fit,backgrounds}
\usepackage{pgfplots}
\pgfplotsset{compat=1.18}
\providecommand{\fcode}[1]{{\scriptsize\ttfamily #1}}
\definecolor{cB}{HTML}{0072B2}
\definecolor{cG}{HTML}{009E73}
\definecolor{cR}{HTML}{D55E00}
\definecolor{cA}{HTML}{E69F00}
\definecolor{cK}{HTML}{4D4D4D}
\providecommand{\hl}[2]{{\setlength{\fboxsep}{0.9pt}\colorbox{#1}{\vphantom{Ag}#2}}}
\tikzset{
  >={Stealth[length=3.4pt,width=3pt]},
  every picture/.style={line width=0.5pt, draw=cK,
    execute at begin picture={%
      \renewcommand{\footnotesize}{\fontsize{8}{9.6}\selectfont}%
      \renewcommand{\scriptsize}{\fontsize{7}{8.4}\selectfont}%
      \renewcommand{\small}{\fontsize{8.5}{10.2}\selectfont}%
      \footnotesize},
    font=\footnotesize},
  box/.style={draw=cK, rounded corners=1.5pt, inner sep=2.8pt, align=left, fill=white},
  ctx/.style={draw=cK, fill=black!6},
  know/.style={draw=cB, fill=cB!7, line width=0.7pt},
  good/.style={draw=cG, fill=cG!10, line width=0.7pt},
  bad/.style={draw=cR, fill=cR!9, line width=0.7pt},
  wait/.style={draw=cA, fill=cA!14, line width=0.7pt},
  note/.style={font=\scriptsize\itshape, align=left, inner sep=1pt, text=black!72},
  num/.style={circle, draw=cK, fill=white, inner sep=0.5pt, font=\scriptsize\bfseries, minimum size=9.5pt},
  rnum/.style={circle, draw=none, fill=cB, text=white, inner sep=0.4pt, font=\scriptsize\bfseries, minimum size=9pt},
  store/.style={cylinder, shape border rotate=90, aspect=0.22, draw=cK,
    cylinder uses custom fill, cylinder body fill=black!5, cylinder end fill=black!11,
    minimum width=1.3cm, minimum height=0.82cm, inner sep=1pt, align=center, font=\scriptsize},
  use/.style={->, dashed, draw=cB, line width=0.9pt},
  state/.style={draw=cK, rounded corners=6pt, inner sep=2.2pt, minimum width=1.62cm, minimum height=0.5cm, font=\footnotesize},
}

\definecolor{cP}{HTML}{CC79A7}
\definecolor{cBr}{HTML}{8C564B}%

\usepackage[ruled,linesnumbered,noend]{algorithm2e}
\SetAlFnt{\footnotesize}
\SetAlCapFnt{\small}
\SetAlCapNameFnt{\small}

\AtBeginDocument{\setlength{\abovecaptionskip}{5pt}\setlength{\belowcaptionskip}{5pt}}
\AtBeginEnvironment{figure}{\setlength{\belowcaptionskip}{0pt}}
\AtBeginEnvironment{figure*}{\setlength{\belowcaptionskip}{0pt}}

\usepackage{afterpage}
\makeatletter
\patchcmd{\@mkauthors@iii}{\lineskip=1pc}{\lineskip=6pt}{}{\errmessage{acmart author block changed}}
\patchcmd{\@mkauthors@iii}{\and\par\bigskip}{\and\par\smallskip}{}{\errmessage{acmart author block changed}}
\makeatother
\newskip\savedtextfloatsep
\newcommand{\pageonefloats}{%
  \global\savedtextfloatsep=\textfloatsep
  \gdef\topfraction{0.99}\gdef\textfraction{0.01}\global\textfloatsep=4pt
  \afterpage{\gdef\topfraction{0.7}\gdef\textfraction{0.2}\global\textfloatsep=\savedtextfloatsep}}

\AtBeginDocument{\widowpenalty=0 \clubpenalty=0 \displaywidowpenalty=0 \setlength{\parskip}{0pt plus 0.8pt}}

\newcommand{\sysname}{RIO}

\newcommand{\evoname}{EvoOntology}

\newcommand{\ontstate}{\ensuremath{\mathcal{O}}}
\newcommand{\evstate}{\ensuremath{\mathcal{E}}}

\newcommand{\stitle}[1]{\vspace{1mm}\noindent{\bfseries #1}}
\newcommand{\etitle}[2]{\vspace{0.5mm}\noindent\textbf{(#1)}~\emph{#2}}
\newcommand{\Cn}[1]{\textbf{C#1}}

\title[RIO: Recursively Self-Improving Cloud Operations Agent]{%
  RIO: Recursively Self-Improving Cloud Operations Agent\\ via Evolving Its Ontology}

\author{Yin Wu}\authornote{Email: \href{mailto:ywu450@connect.hkust-gz.edu.cn}{ywu450@connect.hkust-gz.edu.cn}.}\affiliation{\institution{HKUST (Guangzhou)}\city{Guangzhou}\country{China}}
\author{Yijing Liu}\affiliation{\institution{Huawei Cloud Computing Technology Co., Ltd}\country{China}}
\author{Zhengxuan Zhang}\affiliation{\institution{HKUST (Guangzhou)}\city{Guangzhou}\country{China}}
\author{Zhuowen Liang}\affiliation{\institution{HKUST (Guangzhou)}\city{Guangzhou}\country{China}}
\author{Zechao Chen}\affiliation{\institution{HKUST (Guangzhou)}\city{Guangzhou}\country{China}}
\author{Xing Mou}\affiliation{\institution{HKUST (Guangzhou)}\city{Guangzhou}\country{China}}
\author{Yi Yang}\affiliation{\institution{Huawei Cloud Computing Technology Co., Ltd}\country{China}}
\author{Pei Shi}\affiliation{\institution{Huawei Cloud Computing Technology Co., Ltd}\country{China}}
\author{Bin Wen}\affiliation{\institution{Huawei Cloud Computing Technology Co., Ltd}\country{China}}
\author{Honghuai Xiong}\affiliation{\institution{Huawei Cloud Computing Technology Co., Ltd}\country{China}}
\author{Yuyu Luo}\authornote{Corresponding authors.}\affiliation{\institution{HKUST (Guangzhou)}\city{Guangzhou}\country{China}}
\author{Hui Xiong}\affiliation{\institution{HKUST (Guangzhou)}\city{Guangzhou}\country{China}}
\author{Nan Tang}\authornotemark[2]\affiliation{\institution{HKUST (Guangzhou)}\city{Guangzhou}\country{China}}
\renewcommand{\shortauthors}{Yin Wu et al.}

\setcopyright{none}
\acmDOI{}
\acmISBN{}



\begin{document}

\begin{abstract}
Cloud operators resolve incidents through \emph{cross-source investigations} over independently built CMDBs, alarm services, and metrics stores. On 298 investigations in Huawei Cloud, a standard ReAct agent answers only 41.6\% correctly and returns \emph{well-formed yet wrong} answers on 38.3\%. No single source records how entities correspond across systems, and queries built on wrong joins, misnamed indexes, or truncated pages still return valid responses without errors. Manuals and hand-built semantic layers are incomplete and costly to maintain, while unverified memories of past agent runs cannot distinguish a broken query from empty data. We present \sysname{}, a deployed cloud operations agent that achieves \emph{recursive self-improvement} by evolving an \emph{executable ontology} verified against live sources. Our key insight is that verified items serve as calibrated instruments for probing new candidates, expanding what the agent can learn as verified knowledge accumulates. \sysname{} answers queries via deterministic execution over verified items and abstains, naming missing items, rather than guessing. It admits an item only when a falsifiable \emph{probe} fails to refute it, restricts validity to the verified population, and selectively revalidates the items resting on a revised one. Across six rounds of production use in Huawei Cloud's management plane, \sysname{} raises held-out accuracy from 58.1\% to 83.9\% (versus 69.8\% for the strongest self-learning baseline) while cutting wrong answers from 24.5\% to 5.4\% ($7\times$ lower than ReAct). We release \sysname{} with a benchmark built on real production configuration data at \url{https://github.com/yinwu01/RIO}.
\end{abstract}

\makeatletter\g@addto@macro\@abstract{\pageonefloats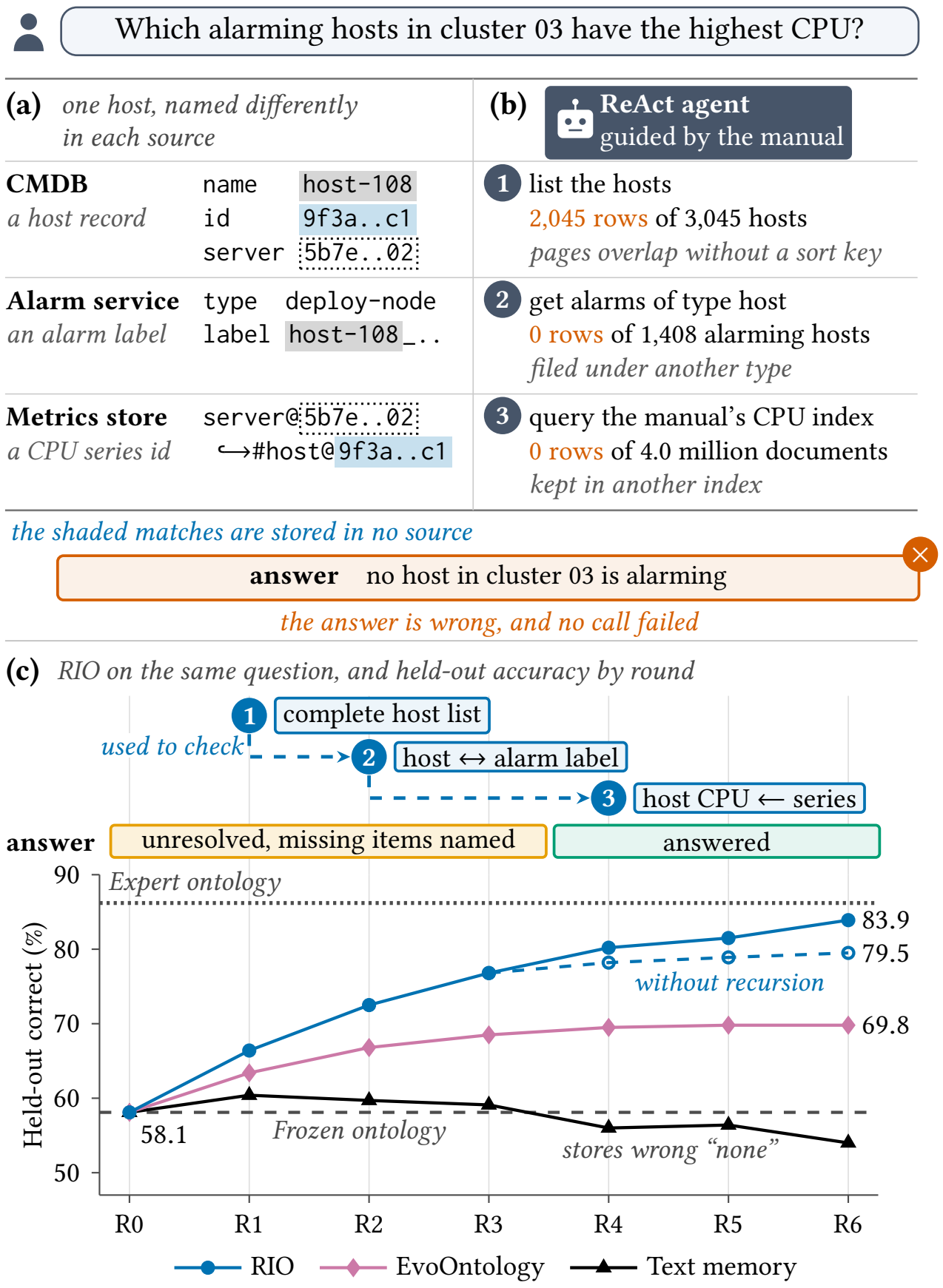
\begin{figure}[t]
  \centering\setlength{\abovecaptionskip}{3pt}
  \ifdefined\teaserhwid\else\newsavebox\teaserhwid\fi
\sbox\teaserhwid{\tikz[baseline=(n.base)]\node[draw=black, densely dotted, line width=0.55pt, inner sep=0.9pt,
  outer sep=0pt, font=\scriptsize\ttfamily] (n) {\vphantom{Ag}5b7e..02};}%
\definecolor{cS}{HTML}{475569}\definecolor{cSd}{HTML}{1E293B}\definecolor{cSl}{HTML}{F3F6FA}\definecolor{cSm}{HTML}{D9E2EC}
\tikzset{
  lab/.style={font=\footnotesize\bfseries, inner sep=0pt, anchor=north west},
  ptitle/.style={font=\scriptsize\itshape, text=black!72, inner sep=0pt, anchor=north west},
  badge/.style={circle, text=white, inner sep=0.6pt, font=\scriptsize\bfseries, minimum size=9pt},
  sep/.style={draw=cK!40, line width=0.3pt},
  stepn/.style={num, draw=none, fill=cS, text=white, anchor=center},
  rung/.style={rnum, anchor=center},
  item/.style={box, know, anchor=west, inner xsep=2pt, inner ysep=1.2pt, font=\scriptsize, rounded corners=1pt},
  person/.pic={\fill[cS] (0,3.1pt) circle (2.1pt);
    \fill[cS] (-3.8pt,-4.4pt) .. controls (-3.8pt,1.4pt) and (3.8pt,1.4pt) .. (3.8pt,-4.4pt) -- cycle;},
}
\begin{tikzpicture}
  \tikzset{
    robot/.pic={\draw[white, line width=0.6pt, rounded corners=1pt, fill=white] (-4.2pt,-3.6pt) rectangle (4.2pt,3pt);
      \fill[cS] (-1.8pt,0.3pt) circle (0.85pt); \fill[cS] (1.8pt,0.3pt) circle (0.85pt);
      \draw[cS, line width=0.5pt] (-1.7pt,-1.9pt) -- (1.7pt,-1.9pt);
      \draw[white, line width=0.5pt] (0,3pt) -- (0,5pt); \fill[white] (0,5.3pt) circle (0.8pt);},
    t/.style={anchor=base west, inner sep=0pt, font=\scriptsize},
    src/.style={t, font=\scriptsize\bfseries},
    desc/.style={t, font=\scriptsize\itshape, text=black!65},
    rule/.style={draw=cK!75, line width=0.5pt},
    lrule/.style={draw=cK!30, line width=0.3pt},
  }
  \pic at (6pt,-4.6pt) {person};
  \node[box, draw=cS, fill=cSl, rounded corners=4pt, anchor=north west, inner sep=2.4pt, minimum width=218pt,
    align=center] (q) at (14pt,2.4pt) {Which alarming hosts in cluster 03 have the highest CPU?};
  \def\xm{119pt}%
  \draw[rule] (0pt,-16pt) -- (232pt,-16pt);
  \node[lab, anchor=north west] at (0pt,-19pt) {(a)};
  \node[ptitle, align=left] at (14pt,-19.6pt) {one host, named differently\\ in each source};
  \node[lab, anchor=north west] at ($(\xm,-19pt)+(4pt,0)$) {(b)};
  \node[box, draw=none, fill=cS, text=white, anchor=north west, inner sep=2pt, font=\scriptsize, align=left]
    (ag) at ($(\xm,-17.6pt)+(18pt,0)$) {\hspace{12pt}\textbf{ReAct agent}\\ \hspace{12pt}guided by the manual};
  \pic at ($(ag.west)+(8pt,0pt)$) {robot};
  \draw[lrule] (0pt,-37pt) -- (232pt,-37pt);
  \def\xr{50pt}\def\xc{133pt}
  \node[src] at (0pt,-45pt) {CMDB};
  \node[desc] at (0pt,-53.6pt) {a host record};
  \node[t] at (\xr,-45pt) {\fcode{name\ \ \ \hl{black!16}{host-108}}};
  \node[t] at (\xr,-53.6pt) {\fcode{id\ \ \ \ \ \hl{cB!22}{9f3a..c1}}};
  \node[t] at (\xr,-62.2pt) {\fcode{server\ \usebox\teaserhwid}};
  \draw[lrule] (0pt,-66.6pt) -- (232pt,-66.6pt);
  \node[src] at (0pt,-74.6pt) {Alarm service};
  \node[desc] at (0pt,-83.2pt) {an alarm label};
  \node[t] at (\xr,-74.6pt) {\fcode{type\ \ deploy-node}};
  \node[t] at (\xr,-83.2pt) {\fcode{label\ \hl{black!16}{host-108}\_..}};
  \draw[lrule] (0pt,-96.2pt) -- (232pt,-96.2pt);
  \node[src] at (0pt,-104.2pt) {Metrics store};
  \node[desc] at (0pt,-112.8pt) {a CPU series id};
  \node[t] at (\xr,-104.2pt) {\fcode{server@\usebox\teaserhwid}};
  \node[t] at (\xr,-112.8pt) {\fcode{\ }{\scriptsize$\hookrightarrow$}\fcode{\#host@\hl{cB!22}{9f3a..c1}}};
  \draw[rule] (0pt,-125.8pt) -- (232pt,-125.8pt);
  \draw[lrule] (\xm,-16pt) -- (\xm,-125.8pt);
  \foreach \n/\y/\call/\ret/\held/\why in {
      1/-45/{list the hosts}/{2,045 rows}/{of 3,045 hosts}/{pages overlap without a sort key},
      2/-74.6/{get alarms of type host}/{0 rows}/{of 1,408 alarming hosts}/{filed under another type},
      3/-104.2/{query the manual's CPU index}/{0 rows}/{of 4.0 million documents}/{kept in another index}} {
    \node[stepn] at (126.5pt,\y pt+2.5pt) {\n};
    \node[t] at (\xc,\y pt) {\call};
    \node[t] at (\xc,\y pt-8.6pt) {{\color{cR}\ret} \held};
    \node[t, font=\scriptsize\itshape, text=black!65] at (\xc,\y pt-17.2pt) {\why};
  }
  \node[note, text=cB, anchor=north west] at (0pt,-127.2pt) {the shaded matches are stored in no source};
  \node[box, bad, anchor=north west, minimum width=219pt, inner sep=2.4pt, font=\scriptsize, align=center] (la)
    at (13pt,-137pt) {\textbf{answer}\quad no host in cluster 03 is alarming};
  \node[badge, fill=cR] at (la.north east) {$\times$};
  \node[note, text=cR, anchor=north] (ln) at ($(la.south)+(0,-1.2pt)$) {the answer is wrong, and no call failed};
  \draw[sep] (0pt,-159pt) -- (232pt,-159pt);
  \begin{scope}[yshift=-14pt]
      \def\PL{24pt}\def\DR{30.4615pt}%
      \node[lab] at (0pt,-149pt) {(c)};
      \node[ptitle] at (13pt,-149.6pt) {\sysname{} on the same question, and held-out accuracy by round};
      \foreach \r in {0,...,6} {\draw[black!13, line width=0.3pt] ({\PL+(\r+0.25)*\DR},-159pt) -- ({\PL+(\r+0.25)*\DR},-204.5pt);}
      \node[rung] (r1) at ({\PL+1.25*\DR},-164pt) {1};
      \node[item] at ($(r1.east)+(1.5pt,0)$) {complete host list};
      \node[rung] (r2) at ({\PL+2.25*\DR},-174.5pt) {2};
      \node[item] at ($(r2.east)+(1.5pt,0)$) {host $\leftrightarrow$ alarm label};
      \node[rung] (r3) at ({\PL+4.25*\DR},-185pt) {3};
      \node[item] at ($(r3.east)+(1.5pt,0)$) {host CPU $\leftarrow$ series};
      \draw[use] (r1.south) |- (r2.west) node[pos=0.25, left=0.5pt, note, text=cB, fill=white, inner sep=0.6pt] {used to check};
      \draw[use] (r2.south) |- (r3.west);
      \node[font=\scriptsize\bfseries, inner sep=0pt, anchor=base west] at (0pt,-198.4pt) {answer};
      \node[box, wait, anchor=west, inner sep=0pt, minimum height=8.2pt, minimum width={3.75*\DR-3.5pt}, font=\scriptsize, align=center, rounded corners=1pt]
        at (\PL+2.5pt,-196pt) {unresolved, missing items named};
      \node[box, good, anchor=west, inner sep=0pt, minimum height=8.2pt, minimum width={2.75*\DR-1pt}, font=\scriptsize, align=center, rounded corners=1pt]
        at ({\PL+3.75*\DR+1pt},-196pt) {answered};
      \pgfplotstableread[col sep=comma]{figure/data/growth_correct.csv}\teasergrowth
      \def\tGet#1#2#3{\pgfplotstablegetelem{#1}{#2}\of\teasergrowth\let#3\pgfplotsretval}
      \tGet{0}{frozen}\tFrozen \tGet{0}{expert}\tExpert
      \tGet{0}{ours}\tYa \tGet{1}{ours}\tYr \tGet{2}{ours}\tYb \tGet{3}{ours}\tYc \tGet{6}{ours}\tYe \tGet{6}{evo}\tYv \tGet{5}{h0}\tHd \tGet{6}{h0}\tHe \tGet{6}{text}\tYt
      \begin{axis}[at={(\PL,-204.5pt)}, anchor=north west, name=g,
        scale only axis, width=198pt, height=81.5pt,
        xmajorgrids, major grid style={black!13, line width=0.3pt},
        axis lines*=left, axis line style={cK, line width=0.4pt},
        tick style={cK, line width=0.4pt}, major tick length=2pt, tick align=outside,
        tick label style={font=\scriptsize, text=black},
        label style={font=\scriptsize, text=black},
        xmin=-0.25, xmax=6.25, xtick={0,...,6}, xticklabels={R0,R1,R2,R3,R4,R5,R6},
        ymin=47, ymax=90, ytick={50,60,...,90},
        ylabel={Held-out correct (\%)}, ylabel shift=-4pt, clip=false,
        every axis plot/.append style={line width=0.8pt},
        legend style={font=\scriptsize, draw=none, fill=none, inner sep=1pt, at={(0.5,-0.15)}, anchor=north},
        legend columns=-1, legend cell align=left, reverse legend,
        legend style={/tikz/every even column/.append style={column sep=4pt}}]
        \addplot[cK, densely dotted, line width=1pt, domain=-0.25:6.25, samples=2, forget plot] {\tExpert};
        \addplot[cK, dashed, domain=-0.25:6.25, samples=2, forget plot] {\tFrozen};
        \addplot[black, solid, mark=triangle*, mark size=1.6pt, mark options={solid, fill=black}] table[x=round, y=text] {\teasergrowth}; \addlegendentry{Text memory}
        \addplot[cP, solid, mark=diamond*, mark size=1.8pt, mark options={solid, fill=cP}] table[x=round, y=evo] {\teasergrowth}; \addlegendentry{EvoOntology}
        \addplot[cB, dashed, mark=o, mark size=1.4pt, mark options={solid, fill=white}, forget plot] table[x=round, y=h0] {\teasergrowth};
        \addplot[cB, solid, mark=*, mark size=1.4pt, mark options={solid, fill=cB}] table[x=round, y=ours] {\teasergrowth}; \addlegendentry{\sysname}
        \node[note, text=cB, anchor=north] at ($(axis cs:5,\tHd)+(0pt,-2.4pt)$) {without recursion};
        \node[note, anchor=south west] at ($(axis cs:-0.25,\tExpert)+(1pt,0.4pt)$) {Expert ontology};
        \node[note, anchor=north west] at ($(axis cs:1.15,\tFrozen)+(0pt,-0.6pt)$) {Frozen ontology};
        \node[note, anchor=north] at ($(axis cs:4.5,56.2)+(0pt,-1.6pt)$) {stores wrong ``none''};
        \node[font=\scriptsize, inner sep=1pt, anchor=north west] at ($(axis cs:0,\tYa)+(1.5pt,-2pt)$)
          {\pgfmathprintnumber[fixed, fixed zerofill, precision=1]{\tYa}};
        \node[font=\scriptsize, inner sep=1pt, anchor=west] at ($(axis cs:6,\tYe)+(2.2pt,0pt)$)
          {\pgfmathprintnumber[fixed, fixed zerofill, precision=1]{\tYe}};
        \node[font=\scriptsize, inner sep=1pt, anchor=west] at ($(axis cs:6,\tHe)+(2.2pt,0pt)$)
          {\pgfmathprintnumber[fixed, fixed zerofill, precision=1]{\tHe}};
        \node[font=\scriptsize, inner sep=1pt, anchor=west] at ($(axis cs:6,\tYv)+(2.2pt,0pt)$)
          {\pgfmathprintnumber[fixed, fixed zerofill, precision=1]{\tYv}};
      \end{axis}
  \end{scope}
\end{tikzpicture}%
  \caption{One investigation. (a)~One host in the three sources. (b)~Three calls of a manual-guided ReAct agent, with rows returned against rows held. (c)~Held-out accuracy by round, below the items \sysname{} verifies for the same question.}
  \Description{Three panels. At the top, the question which alarming hosts in cluster 03 have the highest CPU stands above a table with one row per source. The left half of the table, panel a, shows one host named differently in each source. The CMDB host record holds the name host-108, the id 9f3a..c1 and the server id 5b7e..02, the alarm service holds an alarm label under the type deploy-node that begins with host-108, and the metrics store holds a CPU series id that packs the server id and the host id into one string. Equal values are shaded alike, and a note says that the shaded matches are stored in no source. The right half, panel b, gives the numbered call of a ReAct agent guided by the manual to the source of the same row, each with the rows returned, the rows held and the cause. Listing the hosts returns 2,045 rows of 3,045 hosts because pages overlap without a sort key, asking for alarms of the host type returns 0 rows of 1,408 alarming hosts because they are filed under another type, and asking the manual's CPU index returns 0 rows of 4.0 million documents because they are kept in another index. Below the table, the answer that no host in cluster 03 is alarming is marked wrong, and a note says that no call failed. At the bottom, panel c shows RIO on the same question over rounds R0 to R6. Three numbered items stand at the rounds in which they are verified: the complete host list at round 1, the match of a host to its alarm label at round 2, and the binding of host CPU to its series at round 4, with dashed arrows labeled used to check from the first item to the second and from the second to the third. A strip below them gives the answer per round, unresolved with the missing items named from R0 to R3 and answered from R4 to R6. Below the strip, a line chart plots held-out accuracy over the same rounds for RIO, EvoOntology and Text memory, between the Frozen ontology and Expert ontology lines. RIO rises from 58.1 to 83.9 percent and EvoOntology ends at 69.8, RIO without recursion, drawn with open circles, branches off at round 3 and ends at 79.5, and Text memory, marked as storing a wrong none, falls below the Frozen ontology line.}
  \label{fig:teaser}
\end{figure}
}\makeatother
\maketitle

\section{Introduction}
\label{sec:intro}

Across large enterprises, operational data seldom lives behind a unified schema. Critical records are instead scattered across independently built services that expose read-only APIs, document indexes, and relational tables. In cloud infrastructure management, answering routine questions about physical hosts, active alarms, resource load, and virtual machine (VM) placement requires combining records from the configuration management database (CMDB), the alarm service, and the metrics store. Built at different times by separate teams, these systems identify the same entity under incompatible conventions. Cross-source question answering therefore hinges on knowing how records \emph{correspond}, including which identifiers denote the same resource, which metric series measures which entity, and which table connects two resource types. Classic pay-as-you-go integration~\cite{halevy2006dataspaces,madhavan2007paygo,jeffery2008paygo} establishes such mappings incrementally, yet production platforms evolve faster than engineers can maintain mappings by hand. Enterprise teams have consequently turned to \emph{data agents}~\cite{li2026dataagents,liu2026agentfirst} powered by large language models (LLMs) to synthesize cross-source queries on demand.

\stitle{Silent Failures in Production Investigations.}
We refer to an operational question over live infrastructure state as an \emph{investigation}, and call it \emph{cross-source} when answering requires multiple systems. During an incident, for example, an operator may ask, \emph{``Which of the alarming hosts in cluster~03 have the highest CPU, and which VMs run on them?''} Resolving this question requires matching CMDB host records against both the alarm service and the metrics store, each of which names hosts under its own convention (Figure~\ref{fig:teaser}(a)). In our Huawei Cloud deployment, manual three-source investigations took operators a median of 58~minutes, and incomplete answers carry steep operational cost: in one production incident, omitting two alarming hosts delayed recovery by 42~minutes. Giving a tool-using LLM agent~\cite{yao2023react} the service APIs and vendor manuals offers a natural path toward automation (Figure~\ref{fig:teaser}(b)). Across 298 production investigations in our evaluation, however, a standard ReAct agent answers only 41.6\% correctly and returns \emph{well-formed yet wrong} answers on 38.3\% (Table~\ref{tab:headline}), as the following trace illustrates.

\begin{example}
\label{ex:silent}
To answer the cluster~03 investigation, the ReAct agent issues three API calls.
(1)~It first pages through CMDB hosts, but because the endpoint paginates without a stable sort key, overlapping pages return only 2{,}045 of the 3{,}045 live host records.
(2)~It next queries alarms filed under the \texttt{host} type and receives 0~rows, because physical host alarms are logged under another object type where prefix matching uncovers 1{,}408 alarming hosts across the deployment.
(3)~It finally queries the CPU index pattern listed in the manual and receives 0~rows without error, even though the live host CPU index holds 4.0~million documents under an undocumented application name.
The agent concludes that no host in cluster~03 is alarming. \textbf{Every API call succeeded, no source raised an error, and the answer is wrong.}
\end{example}

\begin{table}[t]
  \caption{Accuracy and cost per answer on the 298 held-out investigations.}
  \label{tab:headline}
  \small
  \setlength{\tabcolsep}{3pt}
  \begin{tabular*}{\columnwidth}{@{}l@{\extracolsep{\fill}}*{4}{r}@{}}
    \toprule
    & Correct & Wrong & Model & Median \\
    & (\%) & (\%) & calls & latency (s) \\
    \midrule
    ReAct agent & 41.6 & 38.3 & 10.8 & 28.0 \\
    ReAct + ontology & 49.0 & 33.6 & 9.4 & 24.0 \\
    \addlinespace[2pt]
    Frozen ontology (before growth) & 58.1 & 24.5 & 2.3 & 6.8 \\
    \evoname{} (learning baseline) & 69.8 & 17.4 & 3.1 & 9.2 \\
    \textbf{\sysname{} after six rounds} & 83.9 & 5.4 & 2.6 & 7.4 \\
    Expert ontology (hand-built) & 86.2 & 6.4 & 2.4 & 7.1 \\
    \bottomrule
  \end{tabular*}
\end{table}

In Example~\ref{ex:silent}, calls~(2) and~(3) fail due to broken \emph{cross-source correspondences}, whereas call~(1) and the final negative conclusion fail due to \emph{unverified completeness}. Because every call returns a syntactically valid payload, the agent receives no error signal to trigger recovery.

\stitle{Why Current Paradigms Fall Short.}
Enterprise data agents today acquire missing domain semantics either from human-authored specifications or from logs of their own past executions. Both paradigms break down over operational interfaces that fail silently.

First, \emph{manuals and hand-built semantic layers} cannot keep pace with production evolution. Among 284 metric index names checked in our deployment, 81 follow the vendor manual's dataset naming convention, and not one exists in the live metrics store. Hand-building a semantic layer~\cite{sequeda2024kgrole,kim2026semanticlayer,pei2026umodel} to correct such discrepancies cost our engineers 96~hours, yet the resulting specification stays accurate only until a service team alters a schema, pagination cap, or naming convention.

Second, \emph{unverified agent memories and ontologies} cannot distinguish empty data from a broken query. Self-improving agents that distill text memories, skill libraries, or domain ontologies from prior trajectories~\cite{shinn2023reflexion,wang2024voyager,chong2026evoontology} treat error-free execution as evidence of correctness. Over operational interfaces, however, a wrong join key or mistyped index pattern returns zero rows indistinguishable from a true absence. An early prototype of our system cached 35 zero-row runs over misnamed indexes as confirmed empty facts, even though live sources held matching records for 18 of them. Unverified stores retain such errors indefinitely; even the strongest self-learning baseline in our study plateaus at 69.8\% accuracy (Table~\ref{tab:headline}).

\begin{figure}[t]
  \centering
  \begin{tikzpicture}
  \def\xAa{0}\def\xAb{2.42}
  \def\xch{2.52}
  \def\xBa{2.62}\def\xBb{5.37}
  \def\xCa{5.42}\def\xCb{8.32}
  \def\padx{2pt}\def\pady{1.6pt}
  \tikzset{
    lab/.style={font=\footnotesize\bfseries, inner sep=0pt},
    cell/.style={anchor=north west, inner xsep=\padx, inner ysep=\pady, align=left, font=\scriptsize,
      execute at begin node={\hyphenpenalty=10000\exhyphenpenalty=10000\rightskip=0pt plus 3em\relax\parfillskip=0pt plus 1fil\relax}},
    colA/.style={cell, text width=\xAb cm-\xAa cm-2*\padx},
    colB/.style={cell, text width=\xBb cm-\xBa cm-2*\padx},
    colC/.style={cell, text width=\xCb cm-\xCa cm-2*\padx},
    head/.style={anchor=south west, inner xsep=\padx, inner ysep=1.5pt, align=left, font=\scriptsize, text=cK},
    st/.style={state, minimum width=38pt, minimum height=12pt, inner sep=1.5pt, font=\scriptsize},
    rule/.style={draw=cK, fill=white, rounded corners=1pt, inner xsep=1.2pt, inner ysep=0.8pt, font=\scriptsize},
  }
  \def\badgegap{\hspace*{9.6pt}}
  \def\instr{\textit{checked with}\ }
  \def\refutes{\textcolor{cR}{\textbf{refutes if}}\ }
  \def\observed{\textcolor{cG}{\textbf{observed}}\ }
  \def\verified{\hspace*{\fill}\mbox{\textcolor{cG}{\checkmark\,\textbf{verified}}}}
  \node[head] at (\xAa,0) {\textbf{candidate item}\\ (claim, scope)\vphantom{(p}};
  \node[head] at (\xBa,0) {\textbf{probe}\\ a query that could refute it\vphantom{(p}};
  \node[head] (hc) at (\xCa,0) {\textbf{outcome}\\ \hspace*{19pt}used to check\vphantom{(p}};
  \draw[use] ($(hc.south west)+(\padx,5.7pt)$) -- ++(15pt,0);
  \def\proberow#1#2#3#4#5#6#7{%
    \node[colA] (c#1) at (\xAa,0 |- #2) {\badgegap#3};
    \node[rnum, anchor=west] at ($(c#1.north west)+(\padx-1pt,-\pady-3.6pt)$) {#1};
    \node[colB] (q#1) at (\xBa,0 |- #2) {#4};
    \node[colB, inner ysep=1pt] (i#1) at ($(q#1.south west)+(0,0.6pt)$) {#5};
    \node[colC] (f#1) at (\xCa,0 |- #2) {#6};
    \node[colC] (o#1) at ($(f#1.south west)+(0,-1.6pt)$) {#7\verified};
    \path let \p1=(c#1.south), \p2=(i#1.south), \p3=(o#1.south) in
      coordinate (b#1) at (0,{min(\y1,\y2,\y3)});
    \begin{scope}[on background layer]
      \draw[box, know] (\xAa,0 |- #2) rectangle (\xAb,0 |- b#1);
      \draw[box, ctx]  (\xBa,0 |- #2) rectangle (\xBb,0 |- b#1);
      \draw[box, draw=cR, line width=0.7pt] (\xCa,0 |- #2) rectangle (\xCb,0 |- f#1.south);
      \draw[box, draw=cG, line width=0.7pt] (o#1.north west) rectangle (\xCb,0 |- b#1);
    \end{scope}
  }
  \coordinate (t1) at (0,0);
  \proberow{1}{t1}
    {\textbf{fetch completely}\\ the hosts of cluster~03\\ \textit{scope} cluster~03}
    {\textbf{fetch} hosts of cluster~03, stable sort, page to the end, and \textbf{count}}
    {\instr\textcolor{cK}{the source alone}}
    {\refutes count $\neq$ rows, or a row repeats on a later~page}
    {\observed \mbox{45 = 45,} last\\ page reached}
  \coordinate (t2) at ($(b1)+(0,-0.14)$);
  \proberow{2}{t2}
    {\textbf{match identities}\\ host $\leftrightarrow$ alarm label (name prefix)\\
     host $\leftrightarrow$ metrics id (host segment)\\ \textit{scope} cluster~03}
    {\textbf{fetch} alarm labels and metrics ids, \textbf{join} every host by the rule, and \textbf{count} matches}
    {\instr\textcolor{cB}{the complete host list (1)}}
    {\refutes a label claimed by two hosts, or a host with two packed ids}
    {\observed no label claimed twice, one packed id per host}
  \coordinate (t3) at ($(b2)+(0,-0.14)$);
  \proberow{3}{t3}
    {\textbf{bind a metric}\\ host CPU $\leftarrow$ window average of the unfamiliar index, by packed id\\
     \textit{scope} x86 hosts}
    {\textbf{fetch} the index's CPU series by each host's packed id, and \textbf{aggregate} the window average}
    {\instr\textcolor{cB}{the matched hosts (2)}}
    {\refutes a host without a series, or a series keyed to a VM}
    {\observed a series for every matched host, none keyed to a VM}
  \draw[use] ($(\xAb,0 |- b1)+(0,0.2)$) -| (\xch,0 |- {$(i2.north)+(0,-5pt)$}) -- (\xBa,0 |- {$(i2.north)+(0,-5pt)$});
  \draw[use] ($(\xAb,0 |- b2)+(0,0.2)$) -| (\xch,0 |- {$(i3.north)+(0,-5pt)$}) -- (\xBa,0 |- {$(i3.north)+(0,-5pt)$});

\end{tikzpicture}%
  \caption{Probes that admit the items missing in Example~\ref{ex:silent}. Each row gives a candidate item, its probe, the refuting outcome, and the observed outcome. Dashed arrows mark an item verified in one row and used in the next.}
  \Description{A table of three rows under the column heads candidate item, probe, and outcome. Row 1 is the candidate to fetch the hosts of cluster 03 completely, probed by fetching the hosts with a stable sort, paging to the end and counting, checked with the source alone; it would be refuted if the count differed from the rows or a row repeated on a later page, and 45 equals 45 was observed with the last page reached, so it is verified. Row 2 is the candidate that matches a host to its alarm label by name prefix and to its metrics id by host segment, probed by joining every host by the rule and counting matches, checked with the complete host list of row 1; it would be refuted by a label claimed by two hosts or a host with two packed ids, and no label was claimed twice and every host had one packed id, so it is verified. Row 3 is the candidate that binds host CPU to the window average of the unfamiliar index by packed id, probed by fetching the CPU series of each matched host, checked with the matched hosts of row 2; it would be refuted by a host without a series or a series keyed to a VM, and every matched host had a series with none keyed to a VM, so it is verified. Dashed arrows lead from each verified item to the probe of the next row.}
  \label{fig:idea}
\end{figure}
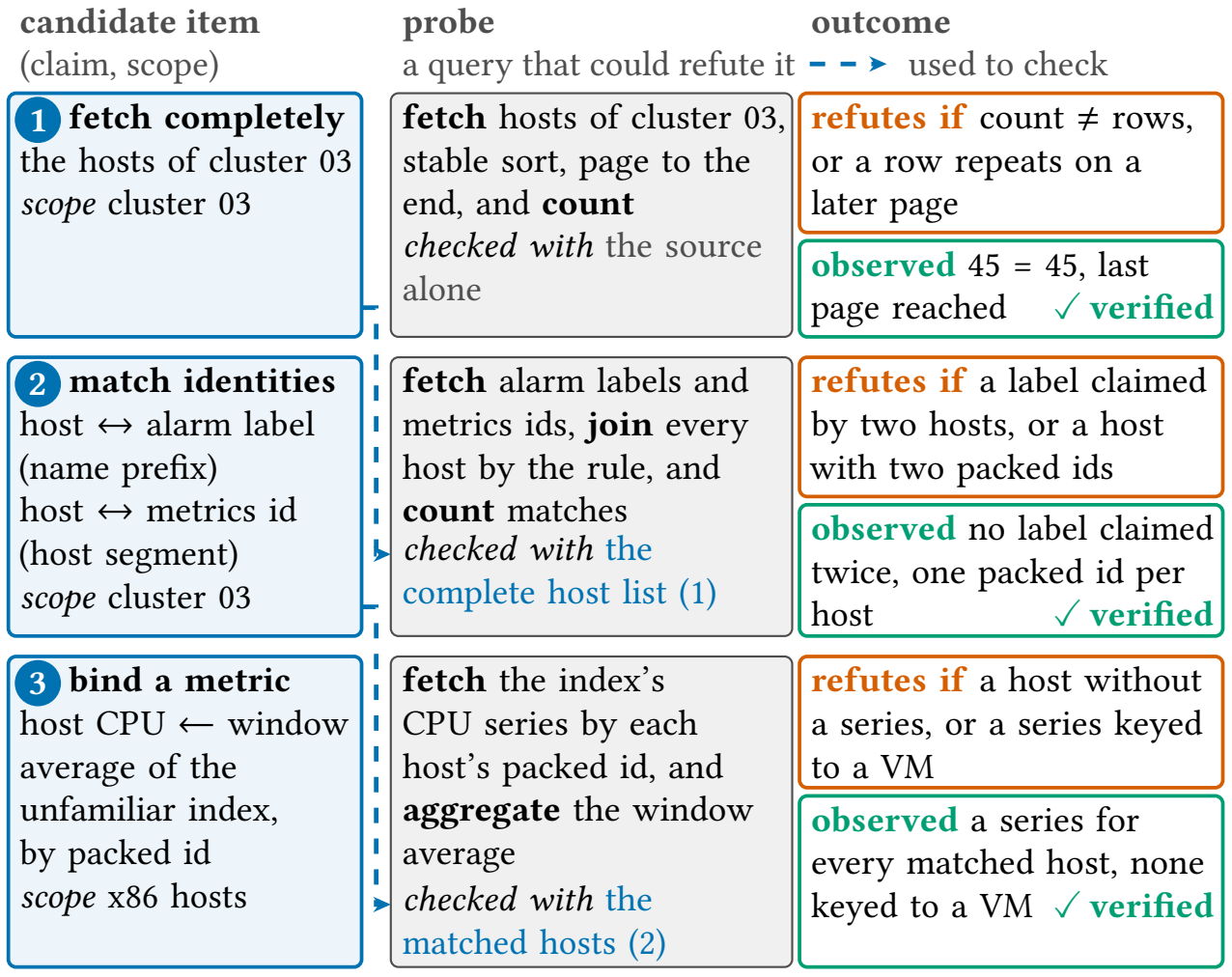

\stitle{Vision and Approach.}
For enterprise data agents to be dependable, the semantic layer can neither remain a static human artifact nor degrade into an unverified log of agent runs; it must operate as a live, self-verifying database artifact grounded in the underlying data. We realize this vision in \textbf{\sysname{}}, an operations agent that discovers and maintains cross-source knowledge in a \underline{r}ecursively \underline{i}mproving \underline{o}ntology. Unlike ontology-evolving agents that rely on downstream task validation~\cite{chong2026evoontology}, \sysname{} requires every candidate fact to pass empirical testing against live operational records.

Following classic instance-based schema matching~\cite{rahm2001schemamatching}, a cross-source correspondence makes a factual claim about source instances and can therefore be tested by a falsifying query, which we call a \emph{probe}. For instance, a rule matching CMDB hosts to alarm labels is falsified if two distinct hosts claim the same label. Running that probe meaningfully, however, requires a host list already known to be complete, since missing rows can hide collisions. Once complete host retrieval and host-to-alarm linkage are verified, a single probe over those known entities can decide whether an undocumented CPU index holding 4.0~million records measures physical hosts or VMs (Figure~\ref{fig:idea}). \textbf{Verified items thus act as calibrated instruments for testing unverified candidates.} As verified knowledge accumulates, the space of testable hypotheses expands, enabling \emph{recursive self-improvement}~\cite{schmidhuber2007godel,zhu2026rsiagent} at the knowledge layer without modifying model weights.

We represent this evolving semantic layer as an \textbf{executable ontology} spanning five \emph{item} kinds: CMDB relationships, cross-source identities, metric bindings, completeness assertions, and scoped absences. Each item pairs the deterministic operation that retrieves its records with the verified scope and upstream items on which its verification rests.

\stitle{Key Technical Challenges.}
Building a self-verifying semantic layer over read-only operational APIs requires solving three data management challenges under silent failures.

\etitle{C1}{Silent cross-source semantic gaps.}
Independent services assign distinct keys, names, and types to the same entity. When an LLM generates ad hoc queries, it bridges missing schema mappings~\cite{rahm2001schemamatching,poggi2008linking} with plausible guesses that execute without error yet return wrong records. The \emph{solver} in \sysname{} therefore uses \emph{hybrid execution}: the LLM maps user intent onto a query plan assembled exclusively from verified ontology items, and a deterministic runtime executes the plan. Whenever a plan lacks a verified item for the target population, the solver abstains and reports the investigation as unresolved alongside the missing item. Even prior to multi-round learning, hybrid execution cuts wrong answers from 38.3\% (ReAct) to 24.5\% and lifts accuracy to 58.1\%.

\etitle{C2}{Silent incompleteness.}
Over APIs that drop pages, cap result counts, or silently ignore unmatched wildcards, an empty or partial response proves nothing, and verification probes face the same hazard. Negative answers are sound only where a local closed-world assumption holds~\cite{reiter1978closedworld,fan2010relative}, yet operational services expose no completeness metadata. The \emph{improver} in \sysname{} therefore admits a candidate only when a falsifiable probe built from verified instruments attempts and fails to refute it, starting from single-source fetch completeness. Similarly, an empty result enters the ontology as a \emph{verified absence} only after search completeness is certified. Verifying correspondences demands complete entity sets, while certifying completeness across systems depends on valid correspondences; this mutual dependency between \Cn{1} and \Cn{2} drives stratified, recursive learning.

\etitle{C3}{Scoped validity under source drift.}
A probe certifies a claim only over the population it inspects, yet production data drifts and later investigations touch broader scopes. In our deployment, a host-prefix rule for alarm labels passed verification inside a single cluster yet failed at regional scale by attributing alarms from \mbox{\texttt{host-1080}} to \mbox{\texttt{host-108}}, which called into question the 14 downstream items resting on it. Following conditional dependencies~\cite{fan2008cfd} and provenance-guided view maintenance~\cite{gupta1993dred}, every item in \sysname{} records both its verified \emph{scope} and its \emph{justification} lineage. Whenever source drift or scope expansion refutes an item, \emph{selective revalidation} suspends and re-probes only the items derived from it.

\stitle{Production Deployment and Impact.}
We deployed \sysname{} in the management plane of Huawei Cloud across six operational rounds (Figure~\ref{fig:teaser}(c), Table~\ref{tab:headline}). On 298 held-out production investigations, \sysname{} raises accuracy from 58.1\% at Round~0 to \textbf{83.9\%} at Round~6, more than doubling ReAct (41.6\%) and surpassing the strongest self-learning baseline (69.8\%) by $14.1$~points. Silent wrong answers fall from 24.5\% to \textbf{5.4\%} ($7\times$ lower than ReAct's 38.3\%), while \sysname{} catches cross-cluster naming collisions and repairs dependent knowledge without human intervention.

\stitle{Contributions.}
We make four contributions.
(1)~We quantify silent failure modes in cross-source cloud investigations through field measurements (Section~\ref{sec:setting}) and release a public benchmark grounded in a real production CMDB snapshot (Section~\ref{sec:eval-setup}).
(2)~We formulate an executable ontology tracking probe evidence, validity scopes, and justification lineage, alongside instrument-guided probing and selective revalidation to evolve it over live sources (Sections~\ref{sec:ontology-items}, \ref{sec:evolution-admission}, and~\ref{sec:maintenance-revalidation}).
(3)~We design and implement \sysname{}, pairing a hybrid-execution solver that surfaces typed knowledge gaps with an autonomous improver that acquires and repairs ontology items across operational rounds (Sections~\ref{sec:ontology} to~\ref{sec:maintenance}).
(4)~We evaluate \sysname{} over six rounds of live use in Huawei Cloud (Section~\ref{sec:eval}) and distill architectural lessons for enterprise data agents (Section~\ref{sec:experience}).

\section{Preliminaries}
\label{sec:setting}

\subsection{Data Sources and Workload}
\label{sec:sources}

Our production cloud management plane spans three independently operated data systems. Regions contain clusters of physical hosts, each running VMs with attached storage volumes and network ports. The CMDB stores inventory records and topology tables such as VM-to-host placement; the alarm service records fault events tagged with the object type and label of the reporting entity; and the metrics store holds time-series telemetry. In our deployment, the metrics store is an Elasticsearch cluster with one index per internal application and series keyed by object identifiers.

Our evaluation workload comprises 298 real investigations from Huawei Cloud operators: 155 are cross-source (98 spanning two sources and 57 all three), while 143 are single-source queries over relationships or full-type inventories where broken foreign keys and dropped pages still corrupt outputs. Among all 298 investigations, 214 compute over an entire resource set (105 counts or aggregates, 85 full enumerations, 16 top-$k$ rankings, and 8 negations). Because dropping or falsely including even one qualifying resource invalidates a set-valued answer, silent row loss yields incorrect answers rather than harmless approximations.

\begin{figure*}[t]
  \centering
  \begin{tikzpicture}[
    mstep/.style={draw=cK, fill=white, rounded corners=5pt, line width=0.8pt, inner sep=2.4pt, align=flush left, font=\scriptsize},
    dstep/.style={draw=cK, fill=black!6, rounded corners=0.6pt, inner sep=2.2pt, align=flush left, font=\scriptsize},
    lane/.style={draw=black!28, rounded corners=4pt},
    lanetitle/.style={font=\scriptsize\bfseries, anchor=north west, inner sep=2.5pt},
    item/.style={draw=cB!60, fill=white, rounded corners=1pt, inner sep=1.7pt, font=\scriptsize, anchor=north west, text width=4.86cm},
    pill/.style={rounded corners=5pt, inner sep=1.2pt, minimum height=0.34cm, minimum width=1.46cm, font=\scriptsize},
    src/.style={store, minimum width=0.92cm, minimum height=0.48cm},
    key/.style={font=\scriptsize, anchor=west, inner sep=1pt, text height=4.9pt, text depth=1.4pt},
  ]
  \def\itemrow#1#2#3{\begin{tabular}{@{}p{2.60cm}@{\hspace{0.06cm}}p{1.02cm}@{\hspace{0.06cm}}l@{}}\raggedright #1 & \raggedright #2 & #3\end{tabular}}
  \def\ver{\textcolor{cG}{\checkmark\,verified}}
  \def\top{5.16}   %

  \draw[lane] (0.00,0.40) rectangle (5.88,\top);
  \node[lanetitle] at (0.00,\top) {Solver \textmd{\textit{answers today's investigation}}};
  \node[box, rounded corners=4pt, anchor=north west, font=\scriptsize, align=flush left, text width=5.64cm-5.6pt] (q) at (0.12,\top-0.36)
    {Which of the alarming hosts in cluster 03 have\\ the highest CPU, and which VMs run on them?};
  \node[mstep, text width=5.64cm-4.8pt-0.8pt, anchor=north west] (m) at ($(q.south west)+(0,-0.24)$)
    {\textbf{model}\ \ \textsc{Parse} interprets the question, \textsc{Select}\\ chooses a query plan assembled from the ontology};
  \draw[->] (q.south) -- (m.north);
  \foreach \n/\y/\t in {f/2.41/{\textbf{fetch}\ \ alarming hosts of cluster 03},
                       h/1.85/{\textbf{hop}\ \ runs on $\rightarrow$ VMs},
                       g/1.29/{\textbf{aggregate}\ \ host CPU, top-$k$},
                       a/0.73/{\textbf{answer}\ \ unresolved, no host CPU binding}}
    \node[dstep, minimum width=4.46cm, minimum height=0.40cm] (\n) at (3.53,\y) {\t};
  \node[dstep, wait, line width=0.5pt, minimum width=4.46cm, minimum height=0.40cm] at (a) {\textbf{answer}\ \ unresolved, no host CPU binding};
  \coordinate (wr) at ($(f.north west)+(0.40,0)$);
  \draw[->] (wr |- m.south) -- (wr) node[midway, right=1pt, note] {chosen};
  \node[font=\scriptsize\bfseries, anchor=south east, inner sep=1pt] at ($(f.north east)+(0,0.03)$) {query plan};
  \draw[->] (f) -- (h);
  \draw[->] (h) -- (g);
  \draw[->] (g) -- (a);
  \node[src] (s1) at (0.60,2.41) {Alarms};
  \node[src] (s2) at (0.60,1.85) {CMDB};
  \node[src] (s3) at (0.60,1.29) {Metrics};
  \draw[->] (f.west) -- (s1.east);
  \draw[->] ($(f.west)+(0,-0.08)$) -- ($(s2.east)+(0,0.09)$);
  \draw[->] (h.west) -- (s2.east);
  \draw[->] (g.west) -- (s3.east);

  \node[know, rounded corners=1.5pt, minimum width=5.30cm, minimum height=3.88cm, anchor=north west, inner sep=0pt] (ont) at (6.10,\top-0.38) {};
  \node[anchor=south west, fill=cB, text=white, font=\scriptsize\bfseries, inner xsep=3.5pt, inner ysep=2pt,
        minimum width=5.30cm, text width=5.05cm, align=left, outer sep=0pt] at (ont.north west) {Executable ontology};
  \node[font=\scriptsize\bfseries, text=cB, anchor=base west, inner sep=0pt] at ($(ont.north west)+(0.21,-0.23)$) {claim};
  \node[font=\scriptsize\bfseries, text=cB, anchor=base west, inner sep=0pt] at ($(ont.north west)+(2.89,-0.23)$) {scope};
  \node[font=\scriptsize\bfseries, text=cB, anchor=base west, inner sep=0pt] at ($(ont.north west)+(3.97,-0.23)$) {status};
  \node[item] (r1) at ($(ont.north west)+(0.12,-0.32)$) {\itemrow{VM runs on host}{all hosts}{\ver}};
  \node[item] (r2) at ($(r1.south west)+(0,-0.09)$) {\itemrow{hosts fetched completely}{cluster 03}{\ver}};
  \node[item] (r3) at ($(r2.south west)+(0,-0.09)$) {\itemrow{host $\leftrightarrow$ alarm label\newline by name prefix}{cluster 03}{\ver}};
  \node[item, dashed, draw=cB, line width=0.8pt] (r4) at ($(r3.south west)+(0,-0.09)$) {\itemrow{host CPU $\leftarrow$ series\newline by packed id}{x86 hosts}{\textit{proposed}}};
  \node[item, wait, line width=0.5pt] (r5) at ($(r4.south west)+(0,-0.09)$) {\itemrow{volume $\leftrightarrow$ metrics id}{volumes}{unresolved}};
  \node[note, anchor=south] at ($(ont.south)+(0,0.06)$) {every item is tied to the operation that fetches it};
  \draw[->] (ont.west |- m) -- (m.east);

  \draw[lane] (11.62,0.40) rectangle (17.50,\top);
  \node[lanetitle] at (11.62,\top) {Improver \textmd{\textit{grows the ontology}}};
  \node[dstep, minimum width=5.64cm, minimum height=0.40cm] (gap) at (14.56,0.73)
    {\textbf{gap}\ \ no host CPU binding, the manual's index has 0 rows};
  \node[mstep, anchor=west] (cm) at (11.74,2.04) {\textbf{model}\ \ proposes\\ candidate items};
  \node[item, dashed, draw=cB, line width=0.8pt, text width=3.02cm, anchor=east, align=flush left] (cand) at (17.38,2.04)
    {host CPU $\leftarrow$ series, packed id\\ \textit{status} proposed};
  \draw[->] (gap.north -| cm) -- (cm.south);
  \draw[->] (cm.east) -- (cand.west);
  \node[dstep, text width=2.20cm, minimum height=1.42cm, anchor=west] (pr) at (13.75,3.92)
    {\textbf{probes}\\ look up the\\ matched hosts in\\ the candidate index;\\ count rows};
  \draw[->] (cand.north -| pr) -- (pr.south);
  \node[pill, good]  (o1) at (12.50,4.53) {\checkmark\ verified};
  \node[pill, wait]  (o2) at (12.50,4.13) {unresolved};
  \node[pill, bad]   (o3) at (12.50,3.73) {$\times$\ refuted};
  \draw ($(o1.east)+(0.05,0)$) -- ++(0.09,0) |- ($(o3.east)+(0.05,0)$);
  \draw[->] (pr.west |- o2) -- ($(o2.east)+(0.14,0)$);
  \draw ($(o1.west)+(-0.05,0)$) -- ++(-0.09,0) |- ($(o3.west)+(-0.05,0)$);
  \draw[->] ($(o2.west)+(-0.14,0)$) -- (ont.east |- o2);
  \node[src] (t1) at (16.90,4.50) {Alarms};
  \node[src] (t2) at (16.90,3.92) {CMDB};
  \node[src] (t3) at (16.90,3.34) {Metrics};
  \draw[->] (pr.east |- t1) -- (t1.west);
  \draw[->] (pr.east |- t2) -- (t2.west);
  \draw[->] (pr.east |- t3) -- (t3.west);

  \draw[->] (a.east) -- (gap.west |- a) node[pos=0.5, below=0pt, note] {execution log, the request and row count of every step};
  \draw[cB, line width=0.75pt] ($(r1.north east)+(0.05,0)$) -- ++(0.08,0) |- ($(r3.south east)+(0.05,0)$);
  \coordinate (vmid) at ($(r1.north east)+(0.13,0)$);
  \draw[use, line width=1.1pt] (vmid |- 0,3.26) -- (pr.west |- 0,3.26)
    node[pos=0.56, below=1pt, note, text=cB, align=center] {verified items\\ used as instruments};

  \begin{scope}[shift={(0.10,0.12)}, sample/.style={minimum width=0.48cm, minimum height=0.26cm, inner sep=0pt, rounded corners=3.2pt}]
    \node[mstep, sample] (k) at (0.24,0) {};
    \node[key] at ($(k.east)+(0.08,0)$) {model call};
    \node[dstep, sample, rounded corners=0.6pt] (k) at (2.60,0) {};
    \node[key] at ($(k.east)+(0.08,0)$) {deterministic step};
    \node[pill, good, sample, minimum height=0.28cm, font=\scriptsize] (k) at (5.90,0) {\checkmark};
    \node[key] at ($(k.east)+(0.08,0)$) {verified};
    \node[pill, wait, sample, minimum height=0.28cm] (k) at (7.95,0) {};
    \node[key] at ($(k.east)+(0.08,0)$) {unresolved};
    \node[pill, bad, sample, minimum height=0.28cm, font=\scriptsize] (k) at (10.25,0) {$\times$};
    \node[key] at ($(k.east)+(0.08,0)$) {refuted};
    \node[item, dashed, draw=cB, line width=0.8pt, text width=, anchor=center, sample, rounded corners=1pt] (k) at (12.20,0) {};
    \node[key] at ($(k.east)+(0.08,0)$) {proposed item};
    \draw[use, line width=1.1pt] (14.90,0) -- (15.62,0);
    \node[key] at (15.70,0) {used to check};
  \end{scope}
\end{tikzpicture}%
  \caption{Architecture of \sysname{} on the running investigation, before the host CPU binding is admitted. The solver (left) and the improver (right) share the executable ontology (center).}
  \Description{A three-lane diagram. Left lane, the solver: the question of the running investigation, a model call that interprets it (Parse) and chooses one of the query plans assembled from the ontology (Select), and four deterministic steps, fetch, hop, aggregate and answer, that query the alarm service, the CMDB and the metrics store and end in an answer that is unresolved for lack of a host CPU binding. Center, the executable ontology: five items listed with claim, scope and status, three verified, one proposed and one unresolved, and an arrow to the solver's model call. Right lane, the improver: a gap or conflict taken from the solver's execution log, the index in the manual returns 0 rows; a model call that proposes candidate items; a dashed blue candidate item, host CPU is in another index, status proposed; probes that look up hosts already matched in the candidate index and count rows against the same three sources; and three outcomes, verified, unresolved and refuted, written back into the ontology. A dashed blue arrow runs from the verified items of the ontology to the probes, labeled verified items used as instruments. A one-row legend names model call, deterministic step, verified, unresolved, refuted, proposed item and used to check.}
  \label{fig:architecture}
\end{figure*}
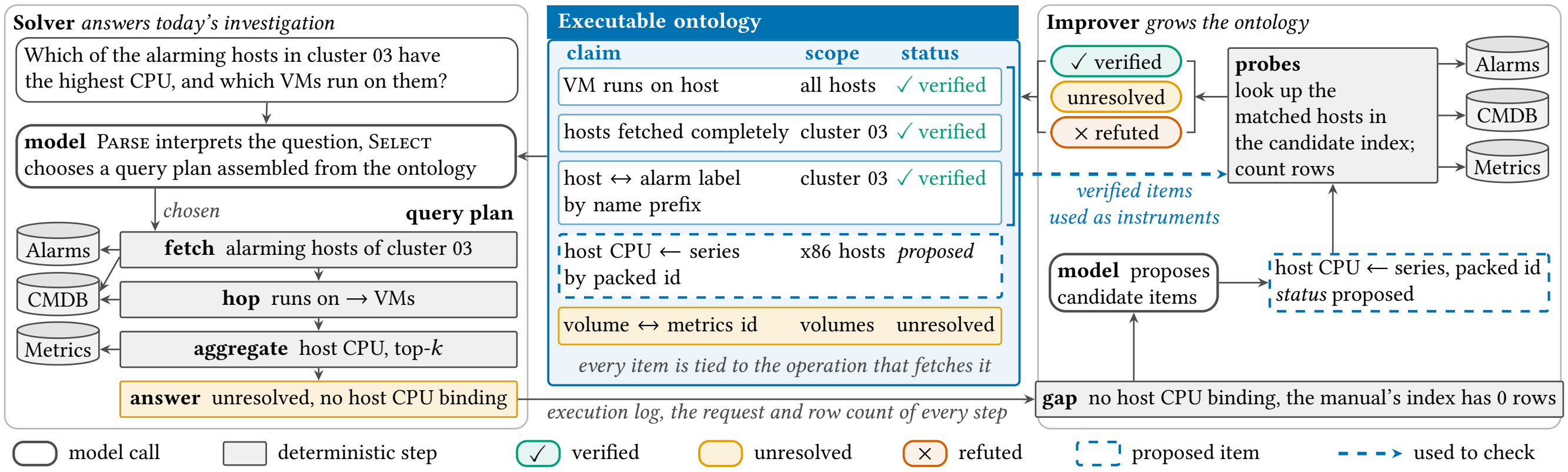

\subsection{Field Observations}
\label{sec:observations}

Five empirical observations from our production environment shape the design of \sysname{}.

\stitle{One Host, Three Identities.} A single physical server appears simultaneously as a logical host entry and a hardware record in the CMDB, as deployment-node alarm labels prefixed with its host name, and as a telemetry key concatenating both CMDB identifiers into one packed string (Figure~\ref{fig:teaser}(a)).

\stitle{Documentation That Is Partly Wrong.} Across 527 documented CMDB relationships, live records omit the documented foreign-key attribute in 52 cases. Likewise, the 81 missing metric index names of Section~\ref{sec:intro} follow dataset names in vendor manuals, whereas the production Elasticsearch cluster names indexes after applications.

\stitle{Interfaces That Fail Quietly.} Vendor manuals specify the host CPU index as a wildcard pattern, yet querying a wildcard matching zero live indexes returns an empty response without error (Figure~\ref{fig:teaser}(b)). Paginating CMDB endpoints without an explicit unique sort key yields overlapping pages and silently drops roughly one-third of the records in our deployment. Similarly, the alarm history API caps both returned records and reported total hits at 20{,}000, masking truncation over multi-day windows.

\stitle{Correspondences Left Unrecorded.} Although the prefix convention linking the 1{,}408 alarming hosts had been worked out during an earlier incident, that mapping appeared in no document at the time and went unused in subsequent investigations.

\stitle{Expert Knowledge That Goes Stale.} When the operations team drafted reference solution paths for all 298 investigations, 96 required correction upon review, evidence that even expert-written specifications drift from the live system.

\subsection{Problem Statement}
\label{sec:problem}

Given read-only query interfaces over the CMDB, the alarm service, and the metrics store, an \emph{investigation} is a natural-language question about cloud infrastructure whose ground-truth answer is determined by live source records.

\stitle{Semantics of an Answer.} Computing a sound answer requires six operational decisions: establishing (1)~the target \emph{population} of resources, such as all cluster~03 hosts raising an alarm in the target window, (2)~the \emph{identity joins} matching entities across systems, (3)~the \emph{topology path} reaching related entities, (4)~the \emph{binding} associating each requested metric or alarm with its entities, (5)~the \emph{time window} and \emph{aggregation} function, and (6)~per-entity \emph{coverage}, separating population members with matched telemetry from those without records. Because a silent failure in any decision corrupts set-valued outputs without raising an exception, a trustworthy agent must either ground all six in verified correspondences and completeness assertions or abstain with an \emph{unresolved} status naming the missing knowledge.

\stitle{Online Learning Problem.} Investigations arrive in rounds $k \geq 1$ over read-only APIs and imperfect documentation. In round~$k$, the agent answers investigations using only knowledge verified through round~$k-1$, while issuing bounded background probes to expand knowledge for round~$k+1$. Admitted claims must be tested against live data and applied strictly within their verified scopes, claims resting on a revised fact must be revalidated, and both source load and human confirmations must stay within fixed budgets.

\section{The \sysname{} Framework}
\label{sec:ontology}

\sysname{} comprises a query-answering \emph{solver}, a background \emph{improver}, and the \emph{executable ontology} shared between them (Figure~\ref{fig:architecture}). The solver answers investigations by compiling and executing deterministic plans composed exclusively of verified ontology items, recording every API request and row count in an \emph{execution log}. The improver inspects this log for \emph{gaps} (where a plan lacked a required item or needed a broader scope) and \emph{conflicts} (where live observations contradicted an existing item or manual entry), resolving both via falsifiable probes against live sources. Because the solver appends only to the execution log while only the improver mutates the ontology, a plausible end-to-end answer never introduces an unverified guess into the ontology.

\sysname{} operates in rounds starting from an initial ontology R0, and the six production rounds of our deployment yield R1 through R6. During round~$k$, the solver serves live traffic against R$(k-1)$ while the improver mines the resulting logs to construct R$k$. Accumulated verified items benefit both components: the solver answers investigations on which it previously abstained, and the improver reuses verified items as instruments (the dashed path in Figure~\ref{fig:architecture}) to test candidates that could not be probed in earlier rounds (Section~\ref{sec:evolution-instruments}).

\subsection{Executable Ontology}
\label{sec:ontology-items}

Because silent failures arise at individual fetches, joins, and aggregations, \sysname{} decomposes domain semantics into five kinds of fine-grained, executable \emph{items}. Three address cross-source semantic gaps (\Cn{1}): \emph{relationships} specify intra-CMDB foreign keys and link tables (e.g., connecting VMs to hosts via the placement table); \emph{identities} specify cross-source entity linkage (e.g., parsing a host's CMDB key from the \texttt{host@} segment of a packed telemetry identifier); and \emph{bindings} map metrics to index names, field paths, and windowed aggregations (e.g., computing host CPU utilization from packed-identifier series). Because cross-source probes and negative answers are sound only over verified populations, two further kinds capture local closed-world guarantees (\Cn{2}): \emph{completeness} items certify exhaustive retrieval of a base or derived entity population (e.g., retrieving all cluster~03 hosts via a deterministic sort key, final-page termination, and server-count parity, or materializing all alarming hosts in that cluster), while \emph{absences} certify zero matching records over a time window following an exhaustive search (e.g., confirming that host-112 raised no alarms over 30 days).

\begin{definition}[Executable ontology]
\label{def:ontology}
An ontology \emph{item} is a tuple $o = \langle \mathit{kind}, \allowbreak \mathit{claim}, \allowbreak \mathit{op}, \allowbreak \mathit{scope}, \allowbreak \mathit{evidence}, \allowbreak \mathit{just}, \allowbreak \mathit{status} \rangle$. Here $\mathit{kind}$ denotes one of the five item kinds, $\mathit{claim}$ states a formal assertion over source records, and $\mathit{op}$ encapsulates the executable runtime primitive retrieving what $\mathit{claim}$ describes; $\mathit{scope}$ bounds the entity population, sources, and time window over which $\mathit{claim}$ holds; $\mathit{evidence}$ stores the deciding probe definitions, issued requests, observed row counts, cache keys, and refutation criteria; $\mathit{just}$ records the upstream verified items $I$ and explicit source assumptions relied upon by those probes; and $\mathit{status} \in \{\text{proposed}, \text{verified}, \text{unresolved}, \text{refuted}\}$. An \emph{executable ontology} \ontstate\ is a collection of items, and a query plan may invoke $o \in \ontstate$ only if $\mathit{status}(o) = \text{verified}$ and the query target falls within $\mathit{scope}(o)$.
\end{definition}

Every candidate enters \ontstate\ as \emph{proposed}. Once its deciding probe executes, the item becomes \emph{verified} if the probe completes without triggering its refutation condition, \emph{refuted} if that condition is observed, or \emph{unresolved} if source limits prevent a conclusive check. After testing host-to-alarm linkage in cluster~03, for instance, \ontstate\ stores a verified $\text{identity}$ item whose $\mathit{claim}$ maps each host to deployment-node labels prefixed by its name, whose $\mathit{scope}$ is cluster~03, and whose $\mathit{just}$ cites that cluster's verified complete host fetch.

Items are executable because $\mathit{op}$ binds each claim to runtime code. Solver query plans compose four step types: \emph{fetch} retrieves CMDB entity sets or alarm streams; \emph{hop} traverses CMDB relationship tables; \emph{aggregate} evaluates windowed rollups over metric series keyed by upstream identifiers; and \emph{answer} formats the final projection. Every item's $\mathit{op}$ instantiates one of the first three step types, and the improver runs probes on the same runtime engine, so items are verified on the exact execution path that answers queries.

To bootstrap R0, \sysname{} extracts candidate items from vendor manuals, operator glossaries, and the operations team's solution paths. Statements enter as \emph{proposed} and are probed in topological order, from single-source base items needing no instruments ($\mathit{just} = \emptyset$) upward as upstream instruments pass. In our deployment run (Section~\ref{sec:eval-setup}), only 112 documented statements pass live verification to form R0; refuted manual claims enter Round~1 as conflicts, while statements awaiting instruments remain proposed.

\subsection{Solver for Query Answering}
\label{sec:ontology-solver}

The solver separates intent parsing from data retrieval via \emph{hybrid execution}: LLMs map informal operator questions onto domain concepts well, whereas paginated fetches, string-packed joins, and set-level coverage checks require deterministic code. For each investigation, the solver invokes the LLM in at most three bounded stages: \textsc{Parse}, \textsc{Select}, and \textsc{Repair}.

\textsc{Parse} translates the question into a typed query frame (subject resource type, filter qualifiers, target metric, time window, and ranking objective) over a vocabulary generated from \ontstate{}, so that every emitted symbol resolves to an ontology concept. Deterministic graph search over verified relationships then synthesizes up to three candidate plans connecting the referenced entity types. \textsc{Select} picks one and binds its filter parameters, subject to a compiler check that every step is backed by a verified item covering the target scope and that no user qualifier is dropped.

\begin{figure}[t]
  \centering
  \begin{tikzpicture}[
    mstep/.style={draw=cK, fill=white, rounded corners=5pt, line width=0.8pt, inner sep=2pt, align=flush left, font=\scriptsize},
    dstep/.style={draw=cK, fill=black!6, rounded corners=0.6pt, inner sep=1.9pt, align=flush left, font=\scriptsize,
                  text width=5.10cm-3.8pt, anchor=north west},
    ev/.style={draw=cK, fill=white, rounded corners=0.6pt},
    evtext/.style={font=\scriptsize\ttfamily, align=flush left, inner sep=1.9pt, anchor=west, text width=3.10cm-3.8pt},
    head/.style={font=\scriptsize\bfseries, inner sep=1pt},
  ]
  \def\chip#1{{\setlength{\fboxsep}{0.7pt}\setlength{\fboxrule}{0.5pt}\fcolorbox{cB}{cB!7}{\textcolor{cB}{\itshape item}\ #1}}}
  \def\pill#1#2{{\setlength{\fboxsep}{0.7pt}\setlength{\fboxrule}{0.6pt}\fcolorbox{#1}{#1!14}{#2}}}
  \def\src#1{\textit{\textcolor{black!65}{#1}}}
  \def\ok{\textcolor{cG}{$\checkmark$}}
  \def\dt{\,\textperiodcentered\,}
  \def\xe{5.30}   %
  \def\xr{8.40}   %
  \def\gap{0.155} %

  \node[mstep, minimum width=5.10cm, anchor=north west] (m) at (0,0)
    {\textbf{model calls}\ \ \textsc{Parse} and \textsc{Select}};

  \node[dstep] (f) at ($(m.south west)+(0,-0.34)$)
    {\textbf{fetch}\ \ hosts of cluster 03,\hfill\src{CMDB, alarm service}\\
     keep those with an alarm in the window\\
     \chip{hosts of cluster 03 (complete)}\\
     \chip{host $\leftrightarrow$ alarm label}};
  \node[dstep] (h) at ($(f.south west)+(0,-\gap)$)
    {\textbf{hop}\ \ runs on $\rightarrow$ their VMs\hfill\src{CMDB}\\
     \chip{VM runs on host}};
  \node[dstep] (g) at ($(h.south west)+(0,-\gap)$)
    {\textbf{aggregate}\ \ host CPU, top-$k$\hfill\src{metrics store}\\
     window average by packed id\\
     \chip{host CPU $\leftarrow$ series by packed id}};
  \node[dstep] (a) at ($(g.south west)+(0,-\gap)$)
    {\textbf{answer}\ \ \fcode{host-108 92\%, host-115 88\%}\\
     \phantom{\textbf{answer}\ \ }\fcode{vm-17, vm-03 on host-108}};
  \coordinate (cx) at ($(f.north west)+(0.45,0)$);
  \draw[->] (cx |- m.south) -- (cx) node[midway, right=1pt, note] {chosen};
  \draw[->] (f) -- (h);
  \draw[->] (h) -- (g);
  \draw[->] (g) -- (a);

  \node[head, anchor=base east] at ($(f.north east)+(0,3.1pt)$) {query plan};
  \node[head, anchor=base west] at ($(\xe,0 |- f.north)+(0,3.1pt)$) {log entries};

  \foreach \n/\t in {f/{2 requests\dt 45 rows\\ sort id\dt last page \ok\\ count 45 = rows \ok\\ alarms 2 of 45 hosts},
                    h/{1 request\dt 9 rows},
                    g/{1 request\dt 2 series},
                    a/{covers 2 of 45 hosts\\ alarming\dt 9 VMs}} {
    \draw[ev] (\xe,0 |- \n.north) rectangle (\xr,0 |- \n.south);
    \node[evtext] at (\xe,0 |- \n) {\t};
    \draw[->] (\n.east) -- (\xe,0 |- \n);
  }

  \node[box, bad, rounded corners=0.6pt, anchor=north west, text width=8.40cm-4.4pt-0.7pt, inner sep=2.2pt, font=\scriptsize]
    (x) at ($(a.south west)+(0,-0.20)$)
    {\textcolor{cR}{$\times$}\ \textbf{typed failure}\ \ empty result at aggregate, 0 series for 3 hosts\\
     $\rightarrow$\ \ answer \pill{cA}{unresolved}, missing the host CPU binding for ARM hosts};
\end{tikzpicture}%
  \caption{Query plan of the running investigation once the host CPU binding is verified. Each step lists its items and log entries; red marks a typed failure from another run.}
  \Description{A vertical chain of four gray query-plan steps (fetch, hop, aggregate, answer) below the model calls, each tagged with the ontology items it uses and paired on the right with the log entries it records, above a red box in which a typed failure leaves the answer unresolved and names the missing item.}
  \label{fig:program}
\end{figure}
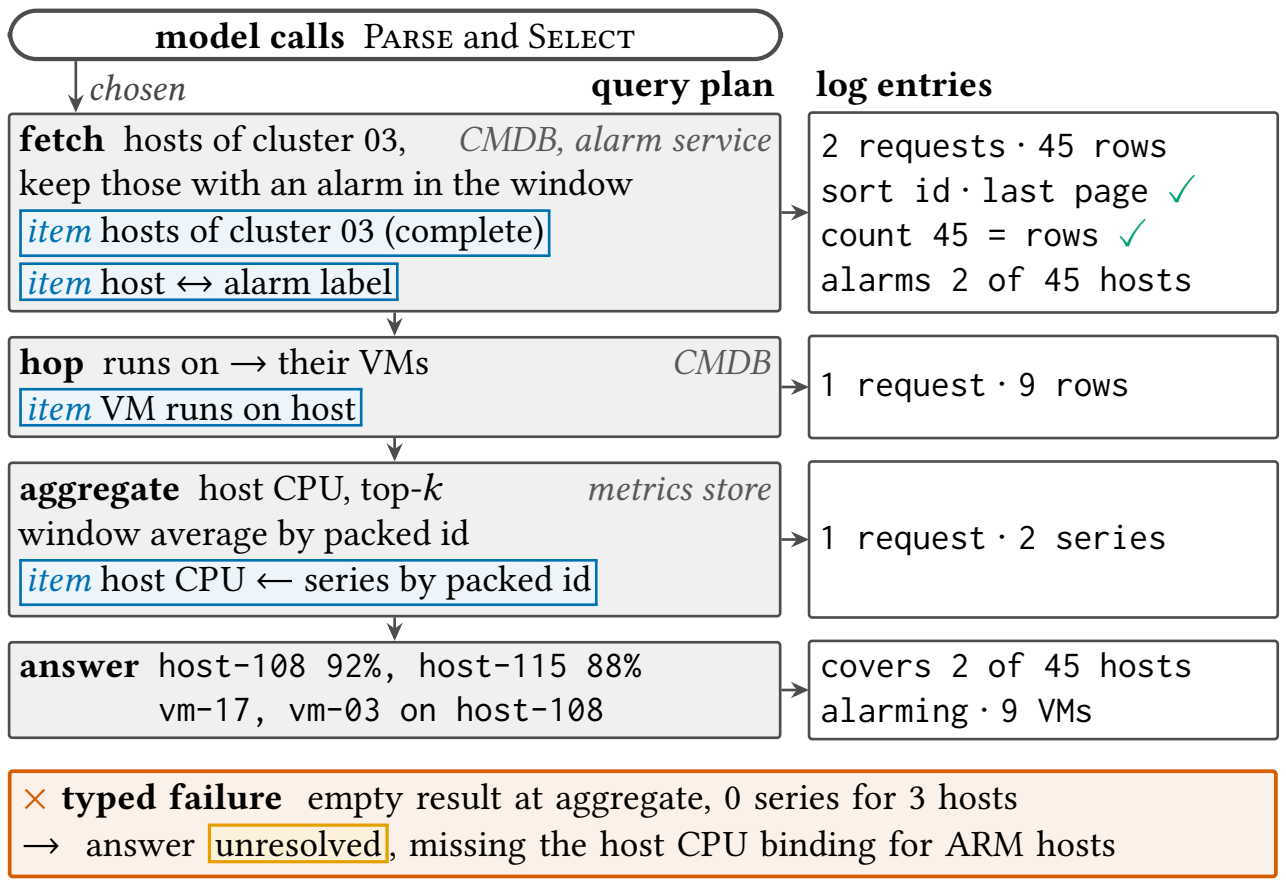

Figure~\ref{fig:program} illustrates how a compiled plan covers all six decisions of Section~\ref{sec:problem}: its initial fetch establishes the complete population, identity items align records across systems, hop traverses the CMDB placement path, aggregate applies the windowed metric binding, and runtime tracing audits per-entity coverage.

When a step encounters a runtime anomaly, the engine logs a typed diagnostic (empty result, unmatched cross-source key, missing attribute, or saturated row cap), allowing \textsc{Repair} to substitute an alternative verified item such as a fallback telemetry index. When no verified item covers the required population, the solver returns \emph{unresolved} and logs a gap naming the needed item kind and endpoint types, as in the red branch of Figure~\ref{fig:program}, where ARM hosts fall outside the verified x86 scope of the host CPU binding. Likewise, the solver reports ``none'' for an empty output only when \ontstate{} holds a verified absence for that population and window.

\section{Agent Self-Improvement}
\label{sec:evolution}

Within each round's source-request budget, the improver expands \ontstate\ in three stages: synthesizing candidates from documentation and solver logs (Section~\ref{sec:evolution-candidates}), subjecting them to falsifiable live probes (Section~\ref{sec:evolution-admission}), and chaining newly verified items as instruments for higher-stratum probes (Section~\ref{sec:evolution-instruments}). Whereas EvoOntology~\cite{chong2026evoontology} accepts edits that raise accuracy on a labeled validation set, live operations offer no ground-truth labels at runtime; \sysname{} therefore gates every admission on instance-level probes designed to refute false claims.

\subsection{Candidate Generation}
\label{sec:evolution-candidates}

Every candidate pairs a proposed item with a probe capable of refuting it. Each item kind has a fixed probe template setting query structure and refutation criteria; the LLM supplies only $\mathit{kind}$, $\mathit{claim}$, and $\mathit{scope}$, so it cannot write weak, self-confirming checks. Candidates originate from three channels.

\emph{Execution gaps} arise from unresolved solver traces. At R0, the cluster~03 investigation abstains and logs a missing host CPU binding because the manual's wildcard matches zero indexes. Inspecting the metrics catalog and field mappings, the LLM proposes binding host CPU to an application-named index with CPU utilization fields, though catalog metadata alone cannot tell whether those series measure hosts or VMs.

\emph{Log conflicts} arise when live outputs contradict an existing item or documented statement. Because a discrepancy alone does not identify which assumption failed, the improver generates competing candidates. When the documented CPU wildcard returned empty during R0 bootstrap, one candidate asserts that the documented index is absent (tested by exact catalog lookup), whereas its rival asserts that cluster~03 hosts emitted no CPU data in the window (a scoped absence tested by exhaustive sliced search).

\emph{Deferred documentation} covers manual statements that could not be tested during R0 bootstrap while their instruments remained unverified. Vendor manuals, for example, state that physical host alarms file under the \texttt{host} alarm type. Once complete host retrieval for cluster~03 is verified, probing that type against the complete list yields zero matches and refutes the claim, whereas substring inspection surfaces deployment-node labels prefixed with those host names. The improver then proposes an identity item (the \emph{alarm rule}) matching each host to deployment-node labels that begin with its host name.

To spend each round's shared budget of model calls and source requests where operational impact is highest, the improver ranks execution gaps by how many unresolved investigations requested them, followed by log conflicts ordered by how many traces touched them, and finally deferred documentation. Lower-priority candidates exceeding the current budget remain proposed for subsequent rounds.

\subsection{Probe-Based Admission}
\label{sec:evolution-admission}

Three admission rules govern whether a probed candidate becomes verified, refuted, or unresolved.

\stitle{Rule 1. Admit only via a probe that could have refuted the claim.} Every probe template fixes its falsification condition prior to query execution, and a candidate becomes \emph{verified} only if the retrieved records had the opportunity to trigger that condition and did not; error-free execution or non-empty output alone proves nothing. Figure~\ref{fig:idea} shows the refutation checks for fetch completeness, cross-source identities, and metric bindings on the running example. More generally, a metric binding is refuted when series metadata contradicts known CMDB attributes of matched entities, and a CMDB relationship is refuted when foreign keys fail to resolve against a verified complete fetch of the target type or violate declared cardinality constraints. Identity probes test linkage across the full retained history; whether a linked entity raised events within a query window is left to the absence check of Rule~2.

\stitle{Rule 2. Admit negative claims only after certifying search completeness.} Negative assertions such as ``host-112 raised no alarm in the window'' enter \ontstate\ strictly as verified absences, providing a local closed-world guarantee~\cite{reiter1978closedworld} over a bounded scope. The absence probe blocks all three causes of false empty results observed in production: it prevents silent wildcard misses by resolving stores and entities under exact verified identifiers, prevents broken join keys by querying through a verified upstream identity (such as host-112's deployment-node labels), and defeats silent row caps by partitioning the window into half-open slices and recursively bisecting any slice whose count hits the cap until every slice returns fewer rows than the cap.

\begin{proposition}[Soundness of sliced absence probing]
\label{prop:negative}
Let $Q_K(S, \phi, W)$ denote a query over source $S$, filter predicate $\phi$, and time window $W$ whose returned rows and reported hit counts are both capped at $K > 0$. Suppose that (1)~source $S$ resolves under an exact verified identifier, (2)~predicate $\phi$ is generated by a verified identity capturing all records of entity $x$ in $S$, (3)~half-open intervals $W_1, \dots, W_m$ partition $W$ with $|Q_K(S, \phi, W_i)| < K$ for all $i$, and (4)~no record of $x$ falling in $W$ is inserted or purged while the slices are read. Then $\bigcup_{i=1}^m Q_K(S, \phi, W_i) = \emptyset$ implies that $S$ holds no record of $x$ in $W$.
\end{proposition}

The probe enforces conditions~(1) through~(3) at runtime and relies on retention policies for condition~(4). Thus, the rival candidate claiming that cluster~03 hosts emitted no CPU telemetry fails condition~(1) on the nonexistent manual index and is refuted once the true host CPU binding is verified. If bisection reaches the minimum timestamp resolution $\Delta t_{\min}$ while counts remain at $K$, as during severe alarm storms, the probe marks the item \emph{unresolved} under Rule~3 rather than storing a potentially false absence. Because $\mathit{just}$ links every verified absence to the identity used in condition~(2), revising that identity automatically suspends dependent absences.

\stitle{Rule 3. Restrict validity to the probed scope and isolate unverified residuals.} By default, a verified item's $\mathit{scope}$ covers only the entity population exercised by its probe; testing the alarm rule on cluster~03 therefore admits it for cluster~03 alone. Widening scope requires a source-level invariant recorded as an explicit \emph{assumption} in $\mathit{just}$. Once the host CPU binding passes verification on cluster~03 hosts, for example, its scope generalizes to x86 hosts region-wide because the telemetry index schema declares x86 physical servers as its sole emitter class, leaving ARM hosts outside its scope.

When a probe succeeds on a subset $s$ of a candidate's proposed scope, \sysname{} admits a verified item scoped to $s$ and spawns an \emph{unresolved} residual item for $\mathit{scope} \setminus s$, such as quiet hosts with no historical alarms whose label convention remains unobservable. When retention limits, permission boundaries, or API caps block testing altogether, the candidate itself becomes \emph{unresolved}. These residuals are escalated to operators as targeted questions (Section~\ref{sec:eval-deployment}) and return to proposed once a missing instrument is verified or an operator confirms a scope assumption. To bound API load, \sysname{} caches probe responses keyed by query parameters, window, and source snapshot version, recording cache keys in $\mathit{evidence}$ as data provenance~\cite{buneman2001provenance} for revalidation.

\subsection{Recursive Probing}
\label{sec:evolution-instruments}

Falsifiable probes require verified instruments, including complete entity sets, cross-source identities, and reference attributes. Although correspondences (\Cn{1}) and completeness (\Cn{2}) depend on one another, \sysname{} breaks this cycle by bootstrapping items across three strata of the $\mathit{just}$ DAG. Stratum~(1) comprises \emph{single-source base items} ($\mathit{just} = \emptyset$), such as exact index existence and single-table pagination completeness, verified using one service's keys and hit counts. Stratum~(2) comprises \emph{cross-source structural items}, such as identities and CMDB relationships, whose probes require complete populations from Stratum~(1) lest key collisions or dangling references hide on unread pages. Stratum~(3) comprises \emph{semantic bindings and scoped absences}, whose probes combine complete populations with verified identities to distinguish host series from VM series or certify empty windows. Items within a stratum may also build on one another, yielding justification chains deeper than three hops.

Figure~\ref{fig:idea} traces this bootstrap on our running example: complete host pagination for cluster~03 (row~1) unlocks the identity probes for alarm prefix matching and packed telemetry keys (row~2), and the complete host list together with both identities unlocks the CPU binding probe (row~3), confirming that the candidate index measures physical hosts. Because lower-stratum items unlock blocked probes above them, verified coverage compounds across rounds (Section~\ref{sec:eval-growth}).

\begin{algorithm}[t]
\caption{One round of ontology evolution}
\label{alg:evolve}
\KwIn{ontology \ontstate, execution log \evstate, round request budget $B$}
add new candidates from \evstate\ to \ontstate\ as \text{proposed} and rank \text{proposed} items by impact\nllabel{alg:evolve:propose}\;
\While{$B > 0$}{
  $c \gets \bot$\;
  \ForEach{$x \in \ontstate$ with $\mathit{status}(x) = \text{proposed}$, in rank order}{
    $I \gets$ instruments required by the probe template of $\mathit{kind}(x)$\;
    \lIf{any item in $I$ is not verified in \ontstate\nllabel{alg:evolve:wait}}{\textbf{continue}}
    set $c \gets x$ and \textbf{break}\;
  }
  \lIf{$c = \bot$}{\textbf{break}}
  $p \gets$ probe of $\mathit{kind}(c)$ for $\mathit{scope}(c)$, instantiated with $I$\;
  $r \gets$ run $p$ against budget $B$ and log $r$ in \evstate\;
  \lIf{$B$ ran out before $p$ reached an outcome\nllabel{alg:evolve:budget}}{\textbf{break}}
  $\mathit{evidence}(c) \gets$ $p$ and $r$, with the cache keys of $r$\;
  \lIf{$r$ exhibits the refuting outcome of $p$\nllabel{alg:evolve:refute}}{$\mathit{status}(c) \gets \text{refuted}$}
  \uElseIf{$r$ and $\mathit{assumptions}(p)$ cover $s \subseteq \mathit{scope}(c)$ with $s \neq \emptyset$}{
    \lIf{$\mathit{scope}(c) \setminus s \neq \emptyset$}{add an \text{unresolved} item for $\mathit{scope}(c) \setminus s$ to \ontstate}
    set $\mathit{scope}(c) \gets s$ and $\mathit{status}(c) \gets \text{verified}$\;
    $\mathit{just}(c) \gets I \cup \mathit{assumptions}(p)$\nllabel{alg:evolve:just}\;
  }
  \lElse{$\mathit{status}(c) \gets \text{unresolved}$\nllabel{alg:evolve:unres}}
  \lIf{$c$ revises or refutes a verified item $v \in \ontstate$\nllabel{alg:evolve:revise}}{run selective revalidation on $v$}
}
publish \ontstate\ to the solver\nllabel{alg:evolve:publish}\;
\end{algorithm}

Algorithm~\ref{alg:evolve} summarizes one round. The LLM is called only to propose candidates (line~\ref{alg:evolve:propose}). Each iteration picks the highest-ranked proposed item whose instruments $I$ are already verified, skipping items with unverified prerequisites (line~\ref{alg:evolve:wait}) so base items verified early in a round can unlock higher-stratum candidates within the same round. If $B$ is exhausted mid-probe (line~\ref{alg:evolve:budget}), the loop halts and that candidate remains proposed for the next round. Lines~\ref{alg:evolve:refute} through~\ref{alg:evolve:unres} enforce Rules~1 to~3. Newly verified items are published atomically at round end (line~\ref{alg:evolve:publish}), whereas refuting or narrowing an existing verified item triggers selective revalidation immediately (line~\ref{alg:evolve:revise}).

\section{Agent Self-Correction}
\label{sec:maintenance}

Because each verified item rests on the instruments used in its probe, refuting or narrowing an upstream item undermines the evidence for every item tested with it. Revisions arise from two triggers: either a live source alters its schema or naming so runtime observations contradict a verified item within its scope, or an investigation requests an item over a broader population where an expanded probe falsifies it. In either case, \sysname{} suspends and re-probes only the items whose justification depends on the revised item while the solver continues serving unrelated traffic.

\subsection{Justification Tracking}

\begin{figure}[t]
\centering
\def\subcap#1{{\fontsize{8}{9.6}\selectfont #1\par}}
\begin{tikzpicture}
  \tikzset{
    card/.style={box, know, anchor=north west, inner sep=2.2pt, font=\scriptsize, align=flush left},
  }
  \def\iid#1{{\setlength{\fboxsep}{1pt}\colorbox{cB}{\textcolor{white}{\scriptsize\bfseries\vphantom{Ag}#1}}}}
  \def\untouched{\textcolor{cK}{\itshape untouched}\ \textcolor{cG}{\checkmark}}
  \def\reex{\hl{cA!38}{re-probed}\,$\rightarrow$\,}
  \def\rowgap{10.5pt}
  \def\cs{\vphantom{(g}}   %
  \node[card, text width=101.6pt] (i4) at (0pt,0pt)
    {\iid{I4}\hfill\reex\textcolor{cR}{$\times$\,\textbf{refuted}}\\
     alarming hosts of cluster 03\\ = \{108, 115, \textcolor{cR}{119}\}\\
     \textcolor{cR}{\itshape 119 came from host-1190's alarms}\cs};
  \node[card, text width=109.6pt] (i3) at (122pt,0pt)
    {\iid{I3}\hfill\reex\textcolor{cG}{\checkmark\,\textbf{verified}}\\
     host CPU\\ $\leftarrow$ series fetched by packed id\cs};
  \node[card, draw=cR, line width=1.05pt, text width=139.6pt] (i2) at ($(0pt,0 |- i4.south)+(12pt,-\rowgap)$)
    {\iid{I2}\ host $\leftrightarrow$ alarm label (name prefix)\hfill\textcolor{cR}{\textbf{revised}}\vphantom{$\checkmark$}\\
     \textcolor{cR}{\itshape narrowed to the host name followed by `{\upshape\fcode{\_}}'}\\
     \textcolor{cR}{\itshape it had also claimed host-1080's alarms}\cs};
  \node[card, text width=63.6pt] (i2p) at (168pt,0 |- i2.north)
    {\iid{I2\smash{$'$}}\hfill\untouched\\ host $\leftrightarrow$ metrics id\\ (packed string)\cs};
  \node[card, text width=67.6pt] (i1) at ($(0pt,0 |- i2.south)+(0,-\rowgap)$)
    {\iid{I1}\hfill\untouched\\ hosts of cluster 03,\\ fetched completely\cs};
  \node[card, text width=67.6pt] (u1) at (82pt,0 |- i1.north)
    {\iid{U1}\hfill\untouched\\ VMs of a host\\ (CMDB only)\cs};
  \node[card, text width=67.6pt] (u2) at (164pt,0 |- i1.north)
    {\iid{U2}\hfill\untouched\\ volume $\rightarrow$ VM\\ \mbox{}\cs};
  \draw[use] (6pt,0 |- i1.north) -- (6pt,0 |- i4.south);
  \draw[use] (40pt,0 |- i1.north) -- (40pt,0 |- i2.south);
  \draw[use] (64pt,0 |- i1.north) -- ++(0,0.5*\rowgap) -| (i2p.south);   %
  \draw[use, line width=1.2pt] (40pt,0 |- i2.north) -- (40pt,0 |- i4.south);
  \draw[use, line width=1.2pt] (139pt,0 |- i2.north) -- (139pt,0 |- i3.south);
  \draw[use] (i2p.north) -- (i2p.north |- i3.south);
  \begin{scope}[every node/.style={font=\scriptsize, inner sep=0pt, anchor=west}]
    \node (l1) at ($(0pt,0 |- i1.south)+(0,-8.5pt)$) {\textcolor{cG}{\checkmark}\ verified};
    \node (l2) at ($(l1.east)+(14pt,0)$) {\hl{cA!38}{re-probed} (suspended until decided)};
    \draw[use] ($(l2.east)+(14pt,0)$) -- ++(15pt,0) node[right=2pt, text=black] {used to check};
  \end{scope}
\end{tikzpicture}%
\par\nointerlineskip\vspace{2pt}
\subcap{(a) Justifications followed after the alarm rule is narrowed}
\vspace{3pt}
\providecolor{cBr}{HTML}{8C564B}
\pgfplotsset{
  res/.style={scale only axis, axis lines*=left, axis line style={cK, line width=0.4pt},
    tick style={cK, line width=0.4pt}, major tick length=2pt, tick align=outside,
    tick label style={font=\scriptsize, text=black, inner sep=1.5pt},
    label style={font=\footnotesize, text=black, inner sep=1pt},
    xlabel shift=0pt, ylabel shift=0pt, enlargelimits=false, clip=false,
    legend style={font=\footnotesize, draw=none, fill=none, inner sep=0pt, outer sep=0pt,
      nodes={inner sep=1.5pt}},
    legend cell align=left, every axis plot/.append style={line width=0.8pt}},
  /tikz/value/.style={font=\scriptsize, text=black, inner sep=1pt, /pgf/number format/fixed,
    /pgf/number format/fixed zerofill, /pgf/number format/precision=1, /pgf/number format/1000 sep={}},
  /tikz/count/.style={value, /pgf/number format/fixed zerofill=false, /pgf/number format/precision=0,
    /pgf/number format/1000 sep={\mathord{,}}},
  /tikz/plain/.style={value, /pgf/number format/fixed zerofill=false, /pgf/number format/precision=1},
  /tikz/sub/.style={font=\footnotesize, text=black, inner sep=0pt, anchor=north},
  m-ours/.style={cB, solid, mark=*, mark size=1.4pt, mark options={solid, fill=cB}},
  m-frozen/.style={cK, dashed, mark=none},
  m-expert/.style={cK, densely dotted, mark=none, line width=1pt},
  m-text/.style={black, solid, mark=triangle*, mark size=1.8pt, mark options={solid, fill=black}},
  m-skill/.style={cBr, solid, mark=square*, mark size=1.2pt, mark options={solid, fill=cBr}},
  m-evo/.style={cP, solid, mark=diamond*, mark size=1.8pt, mark options={solid, fill=cP}},
  m-react/.style={black, solid, mark=x, mark size=1.8pt},
  m-ablation/.style={cB, dashed, mark=o, mark size=1.4pt, mark options={solid, fill=white}},
  m-ablation2/.style={cB, densely dotted, mark=triangle, mark size=1.7pt, mark options={solid, fill=white}},
  b-ours/.style={fill=cB, draw=cB, line width=0.4pt},
  b-ours-open/.style={fill=white, draw=cB, line width=0.6pt},
  b-reuse/.style={fill=cB!50, draw=cB!80!black, densely dotted, line width=0.8pt},
  b-reuse-open/.style={fill=white, draw=cB, densely dotted, line width=0.7pt},
  b-ablation/.style={fill=cB!30, draw=cB, densely dashed, line width=0.6pt},
  b-ablation-open/.style={fill=white, draw=cB, densely dashed, line width=0.6pt},
  b-skill/.style={fill=cBr, draw=cBr!80!black, line width=0.4pt},
  b-skill-open/.style={fill=white, draw=cBr, line width=0.6pt},
  b-evo/.style={fill=cP, draw=cP!80!black, line width=0.4pt},
  b-evo-open/.style={fill=white, draw=cP, line width=0.6pt},
  b-frozen/.style={fill=cK!30, draw=cK, line width=0.4pt},
  b-open/.style={fill=white, draw=cK, line width=0.4pt},
}
\pgfplotstableread[col sep=comma]{figure/data/maintenance.csv}\maint
\pgfplotstablegetelem{0}{affected}\of\maint\let\affected\pgfplotsretval
\begin{tikzpicture}
\begin{axis}[res, name=pa, xbar, bar width=5.8pt, width=54pt, height=33pt,
  ymin=-0.55, ymax=3.55, ytick={0,...,3}, y dir=reverse, yticklabels={{Ignore},{Revalidate all},{Call-based},{Selective revalidation}},
  yticklabel style={font=\scriptsize}, ytick style={draw=none}, xmin=0, xmax=100, xtick={0,50,100},
  every node near coord/.append style={value}]
\addplot[b-open, bar shift=0pt, restrict y to domain=0:0, nodes near coords] table[x=correct_after, y=strategy] {\maint};
\addplot[b-frozen, bar shift=0pt, restrict y to domain=1:1, nodes near coords] table[x=correct_after, y=strategy] {\maint};
\addplot[b-ablation, bar shift=0pt, restrict y to domain=2:2, nodes near coords] table[x=correct_after, y=strategy] {\maint};
\addplot[b-ours, bar shift=0pt, restrict y to domain=3:3, nodes near coords] table[x=correct_after, y=strategy] {\maint};
\node[plain, anchor=east] at ([xshift=36pt]axis cs:100,0) {\pgfplotstablegetelem{0}{missed}\of\maint\pgfmathprintnumber{\pgfplotsretval}};
\node[plain, anchor=east] at ([xshift=36pt]axis cs:100,1) {\pgfplotstablegetelem{1}{missed}\of\maint\pgfmathprintnumber{\pgfplotsretval}};
\node[plain, anchor=east] at ([xshift=36pt]axis cs:100,2) {\pgfplotstablegetelem{2}{missed}\of\maint\pgfmathprintnumber{\pgfplotsretval}};
\node[plain, anchor=east] at ([xshift=36pt]axis cs:100,3) {\pgfplotstablegetelem{3}{missed}\of\maint\pgfmathprintnumber{\pgfplotsretval}};
\node[value, anchor=base] at ([yshift=3pt]rel axis cs:0.5,1) {Correct after (\%)};
\node[value, anchor=base east] at ([xshift=36pt, yshift=3pt]rel axis cs:1,1) {Missed};
\end{axis}
\begin{axis}[res, name=pb, at={(pa.south east)}, anchor=south west, xshift=44pt, xbar,
  bar width=5.8pt, width=66pt, height=33pt, ymin=-0.55, ymax=3.55, ytick=\empty,
  y dir=reverse, xmode=log, log basis x=10, xmin=1, xmax=1000, log ticks with fixed point,
  every node near coord/.append style={plain, anchor=west}]
\draw[cK, densely dashed, line width=0.5pt] (axis cs:\affected,-0.55) -- (axis cs:\affected,1.45);
\draw[cK, densely dashed, line width=0.5pt] (axis cs:\affected,2.45) -- (axis cs:\affected,3.45);
\node[plain, anchor=west, text=cK, font=\scriptsize\itshape, xshift=1pt] at (axis cs:\affected,0)
  {\pgfmathprintnumber{\affected} affected};
\addplot[b-frozen, bar shift=0pt, restrict y to domain=1:1, nodes near coords, point meta=explicit] table[x=reexamined, y=strategy, meta=reexamined] {\maint};
\addplot[b-ablation, bar shift=0pt, restrict y to domain=2:2, nodes near coords, point meta=explicit] table[x=reexamined, y=strategy, meta=reexamined] {\maint};
\addplot[b-ours, bar shift=0pt, restrict y to domain=3:3, nodes near coords, point meta=explicit] table[x=reexamined, y=strategy, meta=reexamined] {\maint};
\node[plain, anchor=west] at (axis cs:1,0) {\pgfplotstablegetelem{0}{reexamined}\of\maint\pgfmathprintnumber{\pgfplotsretval}};
\node[value, anchor=base] at ([yshift=3pt]rel axis cs:0.5,1) {Re-probed (log scale)};
\end{axis}
\end{tikzpicture}\par\nointerlineskip\vspace{2pt}
\subcap{(b) Maintenance strategies, mean over 12 revision events}
\caption{Maintenance after a revision. (a)~Justifications followed after the alarm rule is narrowed.
  (b)~Accuracy, missed items, and re-probed items per strategy on \mbox{P-controlled}.}
\Description{Top: seven ontology items in three rows. Bottom row: I1, hosts of cluster 03 fetched
  completely; U1, VMs of a host from the CMDB only; U2, volume to VM. Middle row: I2, host to
  alarm label by name prefix, outlined in red and marked revised: the rule was narrowed to the host
  name followed by an underscore because it had also claimed host-1080's alarms; I2 prime, host to
  metrics identifier as a packed string. Top row: I3, the host CPU binding, series fetched by packed
  id; I4, the alarming hosts of cluster 03 are 108, 115 and 119. Dashed arrows run from I1 to I2,
  I2 prime and I4, from I2 to I3 and I4, and from I2 prime to I3; the two that leave I2 are thick.
  I3 and I4 are marked re-probed; I3 passes its re-probe and I4 is refuted because 119 came from
  host-1190's alarms. I1, I2 prime, U1 and U2 are marked untouched. Bottom: two horizontal bar charts
  sharing four rows, one per maintenance strategy: ignore, revalidate all, call-based and selective
  revalidation. Left: correct percentage after a revision event, followed by the number of affected
  items missed. Right: items re-probed per event on a log scale, with a dashed line at the number
  of affected items.}
\label{fig:revalidation}
\end{figure}
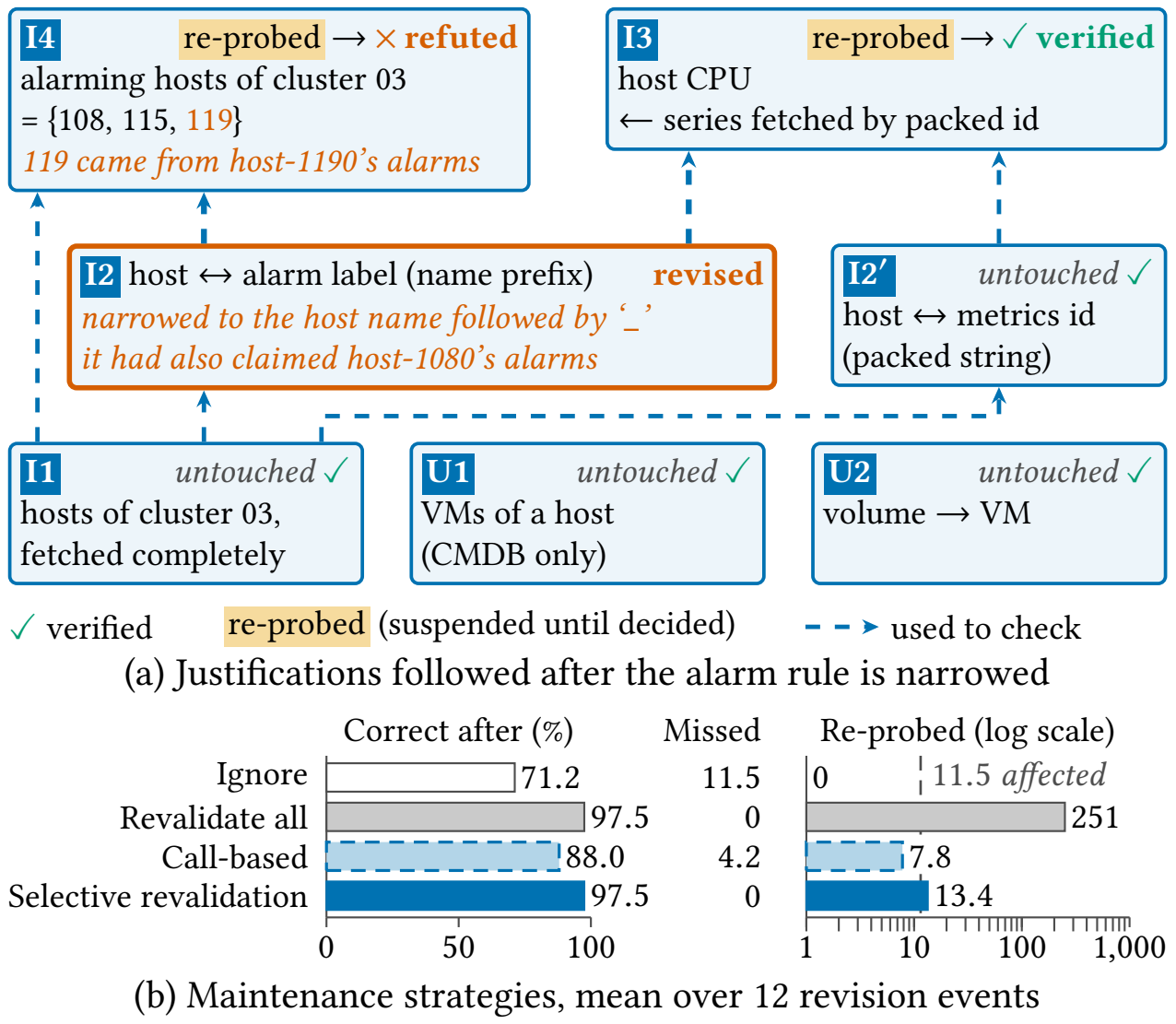

In Figure~\ref{fig:revalidation}(a), incoming edges to each node denote its probe-time justification $\mathit{just}$: the host CPU binding rests on both cross-source identities of Figure~\ref{fig:idea}, while the derived completeness item ``alarming hosts of cluster~03'' (I4) rests on the complete cluster~03 host fetch and the alarm rule. Probe-time justification records dependencies that query plans never expose. Because I4 materializes and filters alarms using the label set matched when I4 was verified, plans invoking I4 never call the alarm rule at query time, so a system tracking only plan-level calls would keep serving corrupted sets after the rule changes.

\ontstate{} therefore maintains an inverted justification index \(\mathcal{J}\), updated on every admission, that maps every verified item to its direct \emph{dependents}, namely the items whose \(\mathit{just}\) references it.

\begin{table*}[t]
  \caption{Results on the 298 held-out I-cloud investigations, with learning methods at R6. Bold marks the best value per column and model, excluding Unresolved; a dash means unmeasured.}
  \label{tab:overall}
  \small
  \setlength{\tabcolsep}{4pt}
  \begin{tabular*}{\textwidth}{@{}l@{\extracolsep{\fill}}rrr@{\hskip 20pt}rrr@{\hskip 20pt}rrrr@{}}
    \toprule
    & \multicolumn{3}{c@{\hskip 20pt}}{Outcome (298 investigations)}
      & \multicolumn{3}{c@{\hskip 20pt}}{Correct (\%) by sources spanned}
      & \multicolumn{4}{c}{Cost per investigation} \\
    \cmidrule(r{20pt}){2-4}\cmidrule(r{20pt}){5-7}\cmidrule{8-11}
    Method & \begin{tabular}[b]{@{}r@{}}Correct\\(\%)\end{tabular} & \begin{tabular}[b]{@{}r@{}}Wrong\\(\%)\end{tabular} & \begin{tabular}[b]{@{}r@{}}Unresolved\\(\%)\end{tabular} & \begin{tabular}[b]{@{}r@{}}1 source\\(143)\end{tabular} & \begin{tabular}[b]{@{}r@{}}2 sources\\(98)\end{tabular} & \begin{tabular}[b]{@{}r@{}}3 sources\\(57)\end{tabular} & \begin{tabular}[b]{@{}r@{}}Model\\calls\end{tabular} & \begin{tabular}[b]{@{}r@{}}Source\\requests\end{tabular} & \begin{tabular}[b]{@{}r@{}}p50\\(s)\end{tabular} & \begin{tabular}[b]{@{}r@{}}p90\\(s)\end{tabular} \\
    \midrule
    \multicolumn{11}{@{}l}{\textit{GLM-5.1}} \\
    ReAct agent & 41.6 & 38.3 & 20.1 & 58.7 & 33.7 & 12.3 & 10.8 & 31 & 28.0 & 96 \\
    ReAct + ontology & 49.0 & 33.6 & 17.4 & 67.1 & 40.8 & 17.5 & 9.4 & 29 & 24.0 & 85 \\
    Frozen ontology & 58.1 & 24.5 & 17.4 & 74.8 & 52.0 & 26.3 & \textbf{2.3} & 19 & \textbf{6.8} & 88 \\
    Expert ontology & \textbf{86.2} & 6.4 & 7.4 & \textbf{95.1} & \textbf{85.7} & \textbf{64.9} & 2.4 & 22 & 7.1 & \textbf{74} \\
    Text memory & 54.0 & 31.9 & 14.1 & 72.7 & 45.9 & 21.1 & 2.9 & \textbf{18} & 8.1 & 90 \\
    Skill library & 66.4 & 20.1 & 13.4 & 83.2 & 59.2 & 36.8 & 3.4 & 24 & 9.6 & 102 \\
    \evoname{} & 69.8 & 17.4 & 12.8 & 85.3 & 64.3 & 40.4 & 3.1 & 26 & 9.2 & 95 \\
    \sysname{} & 83.9 & \textbf{5.4} & 10.7 & 93.0 & 82.7 & 63.2 & 2.6 & 27 & 7.4 & 79 \\
    \sysname{}, no confirmations & 80.9 & 6.0 & 13.1 & 91.6 & 78.6 & 57.9 & 2.6 & 27 & 7.4 & 79 \\
    \midrule
    \multicolumn{11}{@{}l}{\textit{Qwen3.7-Plus}} \\
    ReAct agent & 38.9 & 40.3 & 20.8 & 55.9 & 30.6 & 10.5 & 11.2 & -- & 31.0 & -- \\
    Frozen ontology & 55.4 & 26.5 & 18.1 & 72.7 & 48.0 & 24.6 & \textbf{2.3} & -- & \textbf{7.3} & -- \\
    \sysname{} & \textbf{80.5} & \textbf{6.7} & 12.8 & \textbf{90.9} & \textbf{77.6} & \textbf{59.6} & 2.7 & -- & 7.9 & -- \\
    \bottomrule
  \end{tabular*}
\end{table*}

\subsection{Selective Revalidation}
\label{sec:maintenance-revalidation}

Whenever an item \(r\) is refuted or revised into \(r'\), \sysname{} executes \textbf{selective revalidation} within the active round and request budget. It first suspends every item reachable from \(r\) in \(\mathcal{J}\) by resetting its status to \text{proposed}, so concurrent investigations touching those items abstain as \text{unresolved} rather than return stale answers. It then re-probes suspended items in topological justification order with \(r'\) substituted for \(r\) under the admission rules of Section~\ref{sec:evolution-admission}. Any dependent whose probe requires a refuted or still-suspended instrument, or exceeds the round budget \(B\), stays suspended for a subsequent round, while a refuted dependent still needed by investigations returns to the improver. Finally, \sysname{} publishes \(r'\) and all updated statuses atomically so the solver never mixes \(r'\) with downstream items verified under \(r\). Because probe outcomes depend solely on live source state and the instruments recorded in \(\mathit{just}\), traversing \(\mathcal{J}\) captures every item that revising \(r\) can invalidate.

Figure~\ref{fig:revalidation}(a) illustrates selective revalidation in production. In Round~2, \sysname{} verified the alarm rule ``the alarm label starts with the host name'' on cluster~03, where no two hosts competed for a label. In Round~5, a regional investigation triggered a region-wide probe against the complete regional host inventory, uncovering collisions between labels of \mbox{host-1080} and \mbox{host-108}. The improver narrowed the rule to ``the host name followed by \texttt{\_}'' and invoked selective revalidation: the host CPU binding passed its rebuilt probe unchanged, whereas I4 (\{\mbox{host-108}, \mbox{host-115}, \mbox{host-119}\}) failed verification and was recomputed without \mbox{host-119}, which had been included via alarms from \mbox{host-1190} outside cluster~03. Revalidation then propagated to their dependents (Section~\ref{sec:eval-maintenance}).

\section{Evaluation}
\label{sec:eval}

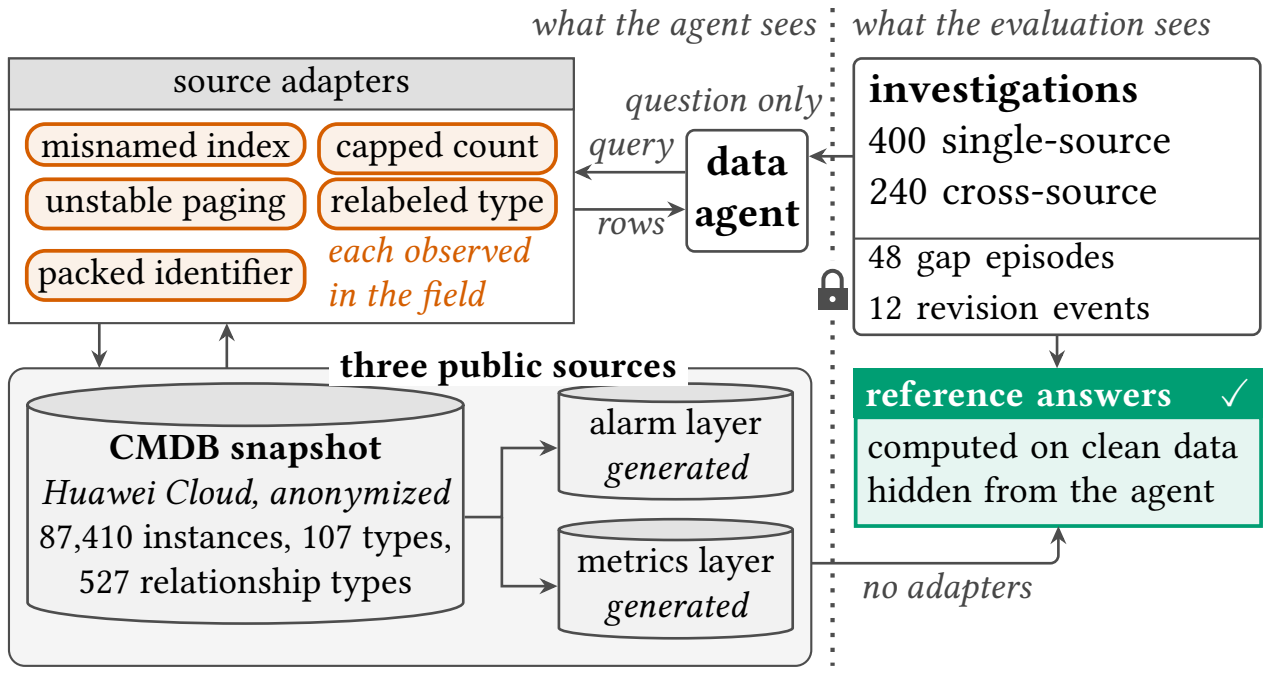
\begin{figure}[t]
  \centering
  \begin{tikzpicture}[
    chip/.style={bad, rounded corners=3.5pt, inner xsep=1.8pt, inner ysep=1.4pt, font=\scriptsize, align=center,
      anchor=north west},
    chipL/.style={chip, minimum width=52.3pt},
    chipR/.style={chip, minimum width=44.6pt},
    lock/.pic={
      \fill[white] (-0.1,-0.17) rectangle (0.1,0.17);
      \draw[cK, line width=0.75pt] (-0.055,0) -- (-0.055,0.06) arc[start angle=180, end angle=0, radius=0.055] -- (0.055,0);
      \fill[cK] (-0.09,-0.12) rectangle (0.09,0.012);
      \fill[white] (0,-0.055) circle (0.018);
    }]
  \def\xd{155pt}     %
  \def\xr{159pt}     %
  \def\xe{236pt}     %
  \def\yu{-9.5pt}    %

  \node[chipL] (b1) at (3pt,\yu-12pt) {misnamed index};
  \node[chipR] (b2) at ($(b1.north east)+(2pt,0)$) {capped count};
  \node[chipL] (b3) at ($(b1.south west)+(0,-2pt)$) {unstable paging};
  \node[chipR] (b4) at ($(b3.north east)+(2pt,0)$) {relabeled type};
  \node[chipL] (b5) at ($(b3.south west)+(0,-3.5pt)$) {packed identifier};
  \node[font=\scriptsize\itshape, text=cR, align=left, anchor=west, inner sep=0pt] at ($(b5.east)+(3.5pt,0)$)
    {\fontsize{7}{7.7}\selectfont each observed\\ in the field};
  \coordinate (adse) at ($(b2.east |- b5.south)+(3pt,-4pt)$);   %
  \begin{scope}[on background layer]
    \draw[cK, fill=white] (0pt,\yu) rectangle (adse);
    \draw[cK, fill=black!12] (0pt,\yu) rectangle (adse |- 0,\yu-9.6pt);
  \end{scope}
  \node[font=\scriptsize, inner sep=0pt] at ($(0pt,\yu-4.8pt)!0.5!(adse |- 0,\yu-4.8pt)$) {source adapters};
  \coordinate (adm) at ($(adse |- 0,\yu)!0.5!(adse)$);          %

  \node[box, anchor=west, align=center, inner xsep=1.4pt, font=\footnotesize\bfseries] (ag) at ($(adm)+(21pt,0)$) {data\\ agent};
  \draw[->] ($(ag.west)+(0,3.5pt)$) -- ($(adm)+(0,3.5pt)$) node[midway, above=0.3pt, note] {query};
  \draw[<-] ($(ag.west)+(0,-3.5pt)$) -- ($(adm)+(0,-3.5pt)$) node[midway, below=0.3pt, note] {rows};

  \path let \p1=(adse) in
    node[box, anchor=north west, text width=\xe-\xr-5.6pt-0.5pt, minimum height=\yu-\y1, outer sep=0pt] (inv) at (\xr,\yu)
    {\textbf{investigations}\\ 400 single-source\\ 240 cross-source\\[2.6pt]
     {\scriptsize 48 gap episodes}\\ {\scriptsize 12 revision events}};
  \draw[line width=0.4pt] ($(inv.north west)+(0,-33.9pt)$) -- ($(inv.north east)+(0,-33.9pt)$);
  \draw[->] (\xr,0 |- {$(ag.east)+(0,6.5pt)$}) -- ($(ag.east)+(0,6.5pt)$);
  \node[note, anchor=south east, inner sep=0pt] at ($(\xd,0 |- ag.north)+(-2pt,1.5pt)$) {question only};

  \coordinate (ft) at ($(0pt,0 |- adse)+(0,-8.5pt)$);           %
  \coordinate (fb) at ($(ft)+(151pt,-56pt)$);                   %
  \begin{scope}[on background layer]
    \draw[cK, fill=black!4, rounded corners=3pt] (ft) rectangle (fb);
  \end{scope}
  \node[store, aspect=0.1, minimum width=82pt, minimum height=0pt] (cmdb) at ($(ft)+(44.5pt,-28pt)$)
    {\textbf{CMDB snapshot}\\ {\itshape Huawei Cloud, anonymized}\\ 87,410 instances, 107 types,\\
     527 relationship types};
  \node[store, aspect=0.1, minimum width=44pt, minimum height=0pt] (alm) at ($(ft)+(125.5pt,-15pt)$)
    {alarm layer\\ {\itshape generated}};
  \node[store, aspect=0.1, minimum width=44pt, minimum height=0pt] (met) at ($(ft)+(125.5pt,-41pt)$)
    {metrics layer\\ {\itshape generated}};
  \draw[->] (cmdb.east) -- ++(7pt,0) coordinate (fk) |- (alm.west);
  \draw[->] (fk) |- (met.west);
  \node[font=\scriptsize\bfseries, fill=white, inner xsep=2pt, inner ysep=0pt, anchor=west] at ($(ft)+(60pt,0)$)
    {three public sources};
  \draw[->] (17pt,0 |- adse) -- (17pt,0 |- ft);
  \draw[<-] (41pt,0 |- adse) -- (41pt,0 |- ft);

  \node[anchor=north west, fill=cG, text=white, font=\scriptsize\bfseries, inner xsep=2.2pt, inner ysep=2pt,
        outer sep=0pt, text width=\xe-\xr-4.4pt, align=left] (refh) at (\xr,0 |- ft) {reference answers\hfill\checkmark};
  \node[box, good, rounded corners=0pt, anchor=north west, inner xsep=2.2pt, text width=\xe-\xr-4.4pt-0.7pt, outer sep=0pt,
        font=\scriptsize] (ref) at ($(refh.south west)+(0.35pt,0)$) {computed on clean data\\ hidden from the agent};
  \draw[->] (inv.south) -- (inv.south |- refh.north);
  \draw[->, rounded corners=1.5pt] ($(fb |- ref.south)+(0,-7pt)$) -| (ref.south);
  \node[note, anchor=north west, inner sep=0pt] at ($(\xr,0 |- ref.south)+(1pt,-8.5pt)$) {no adapters};

  \draw[dotted, line width=0.8pt] (\xd,0pt) -- (\xd,0 |- fb);
  \pic[scale=1.1] at ($(\xd,0 |- ag.south)+(0,-7pt)$) {lock};
  \node[note, anchor=north east, inner sep=0pt] at ($(\xd,0pt)+(-3pt,0)$) {what the agent sees};
  \node[note, anchor=north west, inner sep=0pt] at ($(\xd,0pt)+(3pt,0)$) {what the evaluation sees};
\end{tikzpicture}%
  \caption{The public workloads. P-controlled adds two generated layers to the CMDB snapshot of P-real, and adapters between the agent and the sources inject five failure modes observed in the field.}
  \Description{Top left, under the note what the agent sees: a box of source adapters holding five red chips, misnamed index, capped count, unstable paging, relabeled type and packed identifier, each observed in the field; beside it a data agent that sends queries to the adapters and receives rows. Bottom left, joined to the adapters by a pair of arrows: a frame labeled three public sources with three cylinders, a CMDB snapshot (Huawei Cloud, anonymized; 87,410 instances, 107 types, 527 relationship types) and an alarm layer and a metrics layer, each marked as generated from it. A vertical dotted line with a padlock separates this from the right side, under the note what the evaluation sees: a box of investigations, 400 single-source and 240 cross-source, with 48 gap episodes and 12 revision events, from which an arrow labeled question only crosses the line to the agent; below it a green box of reference answers, computed on clean data and hidden from the agent, fed from the investigations and, by an arrow labeled no adapters, directly from the three sources.}
  \label{fig:benchmark}
\end{figure}

\subsection{Experimental Setup}
\label{sec:eval-setup}

\stitle{Workloads.}
Table~\ref{tab:workloads} summarizes our three workloads. \emph{I-cloud} is the live production workload of Section~\ref{sec:setting}, evaluated with GLM-5.1 by default and with Qwen3.7-Plus. \emph{P-real} is an anonymized production CMDB snapshot that we release publicly. \emph{P-controlled} (Figure~\ref{fig:benchmark}) pairs this snapshot with synthetic alarm and telemetry stores behind adapters injecting five silent failure modes observed in production, spanning 48 knowledge-gap episodes (correspondences absent from R0) and 12 revision events (source changes with known affected items). We release \sysname{}, both public workloads with reference queries, and the failure-injecting adapters; P-controlled's item-level ground truth supports the ablations in Section~\ref{sec:eval-admission}.

\stitle{Evaluation Protocol.}
To prevent leakage on I-cloud, we partition its 86 question families (shared query structure, distinct entity bindings) into two disjoint folds. In each \emph{fold run}, R0 is bootstrapped from the manuals, glossaries, and solution paths of one fold's families only, and each method evolves its knowledge store over that fold's investigation stream while all solution paths, investigations, operator confirmations, execution logs, and cached probes of the other fold remain held out. Evaluating each fold's learned state on the opposite fold covers all 298 investigations. A continuous \emph{deployment run} over the unsplit production stream provides round-by-round admission traces, the Round~5 revision case, and live telemetry. Each checkpoint from R0 to R6 is replayed three times against a frozen end-of-R6 snapshot, and we report medians (replays differ by at most 1.3 points). P-real and P-controlled follow the same two-fold, six-round protocol; P-controlled uses DeepSeek-V4 by default, averaging three random seeds. We report family-clustered paired McNemar tests and 95\% bootstrap confidence intervals over question families.

\begin{table}[t]
  \caption{The three workloads and the research questions they address.}
  \label{tab:workloads}
  \small
  \setlength{\tabcolsep}{2pt}
  \begin{tabular}{@{}l@{\hskip 6pt}p{45pt}p{60.5pt}p{46pt}p{31pt}@{}}
    \toprule
    & Sources & Investigations & Models & Measures \\
    \midrule
    I-cloud & \raggedright CMDB, alarm service, metrics store & \raggedright 298 in 86 families; 143~/~98~/~57 by sources spanned & \raggedright \mbox{GLM-5.1}, \mbox{Qwen3.7-Plus} & \raggedright Q1--Q3, Q5--Q7 \tabularnewline
    \addlinespace[2pt]
    P-real & \raggedright public CMDB & \raggedright 400, single-source & \raggedright four (Table~\ref{tab:public}) & \raggedright Q1 \tabularnewline
    \addlinespace[2pt]
    P-controlled & \raggedright P-real, two generated layers & \raggedright 240 cross-source; 48~gap episodes, 12~revision events & \raggedright \mbox{DeepSeek-V4}; all four in Section~\ref{sec:eval-transfer} & \raggedright Q1, Q3--Q6 \tabularnewline
    \bottomrule
  \end{tabular}
\end{table}

\stitle{Ground-Truth Adjudication.}
An independent engineer outside the research team implemented reference queries for all 298 I-cloud investigations from the reviewed solution paths (Section~\ref{sec:observations}) and raw hardware inventories. A second engineer independently coded 60 sampled investigations, matching on 57; the two engineers then adjudicated the 3 discrepancies alongside 8 edge cases that the second engineer flagged during a blind review of all 298 solution paths. Ground truth was frozen before system predictions were unblinded. An output is \emph{correct} only when both its entity set and metric values match the reference query exactly, \emph{wrong} when a returned answer differs, and \emph{unresolved} when the system abstains.

\begin{figure*}[t]
\centering
\providecolor{cBr}{HTML}{8C564B}
\pgfplotsset{
  res/.style={scale only axis, axis lines*=left, axis line style={cK, line width=0.4pt},
    tick style={cK, line width=0.4pt}, major tick length=2pt, tick align=outside,
    tick label style={font=\scriptsize, text=black, inner sep=1.5pt},
    label style={font=\footnotesize, text=black, inner sep=1pt},
    xlabel shift=0pt, ylabel shift=0pt, enlargelimits=false, clip=false,
    legend style={font=\footnotesize, draw=none, fill=none, inner sep=0pt, outer sep=0pt,
      nodes={inner sep=1.5pt}},
    legend cell align=left, every axis plot/.append style={line width=0.8pt}},
  /tikz/value/.style={font=\scriptsize, text=black, inner sep=1pt, /pgf/number format/fixed,
    /pgf/number format/fixed zerofill, /pgf/number format/precision=1, /pgf/number format/1000 sep={}},
  /tikz/count/.style={value, /pgf/number format/fixed zerofill=false, /pgf/number format/precision=0,
    /pgf/number format/1000 sep={\mathord{,}}},
  /tikz/plain/.style={value, /pgf/number format/fixed zerofill=false, /pgf/number format/precision=1},
  /tikz/sub/.style={font=\footnotesize, text=black, inner sep=0pt, anchor=north},
  m-ours/.style={cB, solid, mark=*, mark size=1.4pt, mark options={solid, fill=cB}},
  m-frozen/.style={cK, dashed, mark=none},
  m-expert/.style={cK, densely dotted, mark=none, line width=1pt},
  m-text/.style={black, solid, mark=triangle*, mark size=1.8pt, mark options={solid, fill=black}},
  m-skill/.style={cBr, solid, mark=square*, mark size=1.2pt, mark options={solid, fill=cBr}},
  m-evo/.style={cP, solid, mark=diamond*, mark size=1.8pt, mark options={solid, fill=cP}},
  m-react/.style={black, solid, mark=x, mark size=1.8pt},
  m-ablation/.style={cB, dashed, mark=o, mark size=1.4pt, mark options={solid, fill=white}},
  m-ablation2/.style={cB, densely dotted, mark=triangle, mark size=1.7pt, mark options={solid, fill=white}},
  b-ours/.style={fill=cB, draw=cB, line width=0.4pt},
  b-ours-open/.style={fill=white, draw=cB, line width=0.6pt},
  b-reuse/.style={fill=cB!50, draw=cB!80!black, densely dotted, line width=0.8pt},
  b-reuse-open/.style={fill=white, draw=cB, densely dotted, line width=0.7pt},
  b-ablation/.style={fill=cB!30, draw=cB, densely dashed, line width=0.6pt},
  b-ablation-open/.style={fill=white, draw=cB, densely dashed, line width=0.6pt},
  b-skill/.style={fill=cBr, draw=cBr!80!black, line width=0.4pt},
  b-skill-open/.style={fill=white, draw=cBr, line width=0.6pt},
  b-evo/.style={fill=cP, draw=cP!80!black, line width=0.4pt},
  b-evo-open/.style={fill=white, draw=cP, line width=0.6pt},
  b-frozen/.style={fill=cK!30, draw=cK, line width=0.4pt},
  b-open/.style={fill=white, draw=cK, line width=0.4pt},
}
\pgfplotsset{conf/.style={black, solid, line width=0.7pt, mark=*, mark size=1.3pt,
  mark options={solid, fill=white, draw=black, line width=0.6pt}}}
\pgfplotstableread[col sep=comma]{figure/data/growth_correct.csv}\growthcorrect
\pgfplotstableread[col sep=comma]{figure/data/growth_wrong.csv}\growthwrong
\pgfplotstableread[col sep=comma]{figure/data/timeline.csv}\timeline
\pgfplotstablegetelem{0}{frozen}\of\growthcorrect\let\frozenval\pgfplotsretval
\pgfplotstablegetelem{0}{expert}\of\growthcorrect\let\expertval\pgfplotsretval
\pgfplotstablegetelem{0}{ours_cost}\of\growthcorrect\let\oursxa\pgfplotsretval
\pgfplotstablegetelem{0}{ours}\of\growthcorrect\let\oursya\pgfplotsretval
\pgfplotstablegetelem{6}{ours_cost}\of\growthcorrect\let\oursxb\pgfplotsretval
\pgfplotstablegetelem{6}{ours}\of\growthcorrect\let\oursyb\pgfplotsretval
\begin{tikzpicture}
\begin{axis}[res, name=pa, width=140pt, height=62pt,
  xmin=0, xmax=8, xtick distance=2, ymin=50, ymax=90, ytick distance=10,
  xlabel={Cumulative model calls (thousands)}, ylabel={Correct (\%)},
  legend to name=growthlegend, legend columns=-1, reverse legend,
  legend style={/tikz/every even column/.append style={column sep=7pt}}]
\addplot[m-expert, domain=0:8, samples=2] {\expertval}; \addlegendentry{Expert ontology}
\addplot[m-frozen, domain=0:8, samples=2] {\frozenval}; \addlegendentry{Frozen ontology}
\addplot[m-text] table[x=text_cost, y=text] {\growthcorrect}; \addlegendentry{Text memory}
\addplot[m-skill] table[x=skill_cost, y=skill] {\growthcorrect}; \addlegendentry{Skill library}
\addplot[m-evo] table[x=evo_cost, y=evo] {\growthcorrect}; \addlegendentry{\evoname{}}
\addplot[m-ours] table[x=ours_cost, y=ours] {\growthcorrect}; \addlegendentry{\sysname{}}
\node[value, anchor=north west, text=cB] at (axis cs:\oursxa,\oursya) {R0};
\node[value, anchor=north west, text=cB, xshift=1pt] at (axis cs:\oursxb,\oursyb) {R6};
\end{axis}
\begin{axis}[res, name=pb, at={(pa.south east)}, anchor=south west, xshift=35pt, width=102pt,
  height=62pt, xmin=-0.3, xmax=6.3, xtick={0,...,6}, xticklabel={R\pgfmathprintnumber[fixed, precision=0]{\tick}},
  ymin=0, ymax=40, ytick distance=10, xlabel={Round}, ylabel={Wrong (\%)}]
\addplot[m-text] table[x=round, y=text] {\growthwrong};
\addplot[m-skill] table[x=round, y=skill] {\growthwrong};
\addplot[m-evo] table[x=round, y=evo] {\growthwrong};
\addplot[m-ours] table[x=round, y=ours] {\growthwrong};
\end{axis}
\begin{axis}[res, name=pc, at={(pb.south east)}, anchor=south west, xshift=33pt, width=172pt,
  height=62pt, ybar stacked, bar width=15pt, xmin=0.4, xmax=6.6, xtick={1,...,6},
  xticklabel={R\pgfmathprintnumber[fixed, precision=0]{\tick}}, ymin=0, ymax=54, ytick distance=10, xlabel={Round}, ylabel={Count per round},
  legend columns=2, legend image code/.code={\draw[#1] (0pt,-2.4pt) rectangle (7.5pt,3pt);},
  legend style={at={(1.0,1.0)}, anchor=north east, font=\scriptsize,
    /tikz/every even column/.append style={column sep=4pt}}]
\addplot[fill=cB, draw=cB!70!black, line width=0.3pt] table[x=round, y=identities] {\timeline}; \addlegendentry{identities}
\addplot[fill=cB!50, draw=cB!70!black, line width=0.3pt] table[x=round, y=relationships] {\timeline}; \addlegendentry{relationships}
\addplot[fill=cB!18, draw=cB!70!black, line width=0.3pt] table[x=round, y=bindings] {\timeline}; \addlegendentry{bindings}
\addplot[fill=cK!55, draw=cK, line width=0.3pt] table[x=round, y=completeness] {\timeline}; \addlegendentry{completeness}
\addplot[fill=white, draw=cK, line width=0.3pt] table[x=round, y=negatives] {\timeline}; \addlegendentry{absences}
\addlegendimage{legend image code/.code={\draw[black, line width=0.7pt] (0pt,0.3pt) -- (7.5pt,0.3pt);
  \draw[black, fill=white, line width=0.6pt] (3.75pt,0.3pt) circle[radius=1.3pt];}}
\addlegendentry{confirmation requests}
\end{axis}
\begin{axis}[res, at={(pc.south west)}, anchor=south west, width=172pt, height=62pt, hide axis,
  xmin=0.4, xmax=6.6, ymin=0, ymax=54]
\addplot[white, line width=1.9pt, mark=none] table[x=round, y=confirmations_sent] {\timeline};
\addplot[conf] table[x=round, y=confirmations_sent] {\timeline};
\end{axis}
\node[anchor=south, inner sep=0pt] at ($(pa.north west)!0.5!(pc.north east)+(0,4pt)$)
  {\pgfplotslegendfromname{growthlegend}};
\coordinate (cap) at ($(pa.outer south)+(0,-2pt)$);
\node[sub] at (pa.south |- cap) {(a) Held-out accuracy against cost};
\node[sub] at (pb.south |- cap) {(b) Held-out wrong answers};
\node[sub] at (pc.south |- cap) {(c) Items admitted in the deployment run};
\end{tikzpicture}
\caption{Growth over six rounds. (a)~Held-out accuracy against cumulative model calls. (b)~Held-out wrong answers. (c)~Items admitted per round by kind in the deployment run, with the confirmation requests sent.}
\Description{Three panels side by side under one legend row. Left: held-out correct percentage against cumulative
  model calls, one line per learning method with one point per round, between a dashed line for Frozen ontology and a dotted line for Expert ontology. Middle: wrong percentage per round for the same
  methods. Right: stacked bars for rounds R1 to R6 of items admitted by kind (identities, relationships,
  bindings, completeness, absences), with a line for the confirmation requests sent per round.}
\label{fig:growth}
\end{figure*}
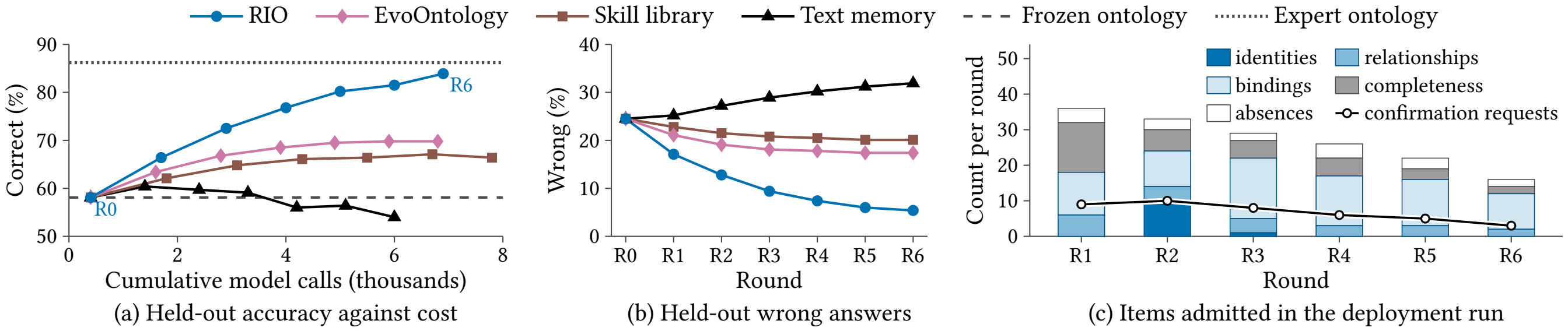

\stitle{Baselines.}
We compare \sysname\ against five non-learning baselines and three self-learning agents. Among non-learning baselines, \emph{ReAct agent}~\cite{yao2023react} gives the LLM the source APIs and vendor manuals; \emph{ReAct + ontology} adds read access to the fold's R0; and \emph{Frozen ontology} runs \sysname{}'s solver with \ontstate{} locked at R0. As a human-curated upper bound representing manual semantic layers, \emph{Expert ontology} runs \sysname{}'s solver over an ontology completed by domain engineers familiar with the question families and then frozen. On P-real, which fits inside a single relational engine, \emph{NL2SQL} applies DAIL-SQL prompting~\cite{gao2024dailsql} over the schema.

Among self-learning baselines, \emph{Text memory} retrieves natural-language reflections distilled from prior runs~\cite{shinn2023reflexion,ouyang2026reasoningbank,zhang2026ace}; \emph{Skill library} retrieves reusable query programs gated by Voyager-style execution self-checks~\cite{wang2024voyager}; and \emph{\evoname}~\cite{chong2026evoontology}, adapted to our APIs, gates ontology patches on paired validation scores over operator-confirmed investigations in the learning fold. All three start from R0 with their own improver and receive identical manuals, investigation streams, API tools, and probe primitives, each under the same budget of 41 operator confirmations in total and per-round ceilings of 1.8\,k model calls and 28\,k source requests.

\subsection{Overall Comparison (Q1)}
\label{sec:eval-overall}

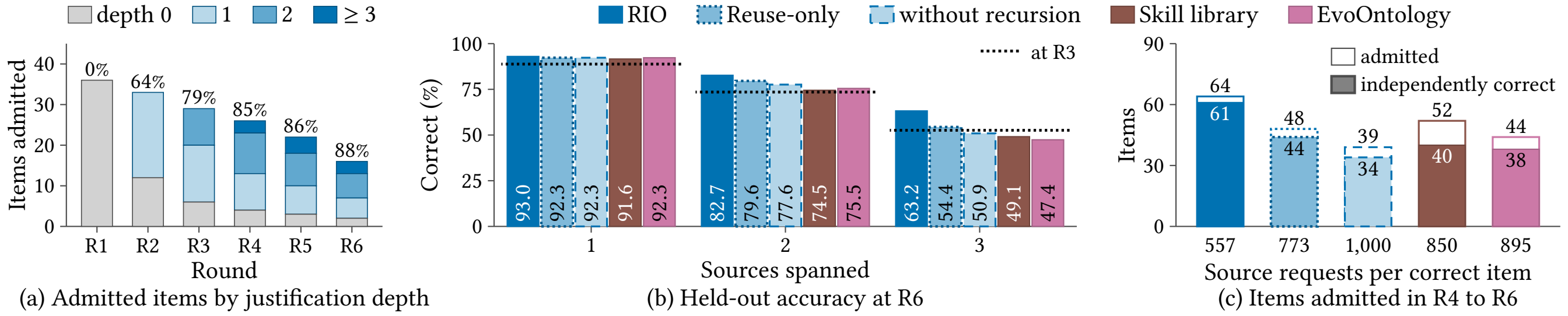
\begin{figure*}[t]
\centering
\providecolor{cBr}{HTML}{8C564B}
\pgfplotsset{
  res/.style={scale only axis, axis lines*=left, axis line style={cK, line width=0.4pt},
    tick style={cK, line width=0.4pt}, major tick length=2pt, tick align=outside,
    tick label style={font=\scriptsize, text=black, inner sep=1.5pt},
    label style={font=\footnotesize, text=black, inner sep=1pt},
    xlabel shift=0pt, ylabel shift=0pt, enlargelimits=false, clip=false,
    legend style={font=\footnotesize, draw=none, fill=none, inner sep=0pt, outer sep=0pt,
      nodes={inner sep=1.5pt}},
    legend cell align=left, every axis plot/.append style={line width=0.8pt}},
  /tikz/value/.style={font=\scriptsize, text=black, inner sep=1pt, /pgf/number format/fixed,
    /pgf/number format/fixed zerofill, /pgf/number format/precision=1, /pgf/number format/1000 sep={}},
  /tikz/count/.style={value, /pgf/number format/fixed zerofill=false, /pgf/number format/precision=0,
    /pgf/number format/1000 sep={\mathord{,}}},
  /tikz/plain/.style={value, /pgf/number format/fixed zerofill=false, /pgf/number format/precision=1},
  /tikz/sub/.style={font=\footnotesize, text=black, inner sep=0pt, anchor=north},
  m-ours/.style={cB, solid, mark=*, mark size=1.4pt, mark options={solid, fill=cB}},
  m-frozen/.style={cK, dashed, mark=none},
  m-expert/.style={cK, densely dotted, mark=none, line width=1pt},
  m-text/.style={black, solid, mark=triangle*, mark size=1.8pt, mark options={solid, fill=black}},
  m-skill/.style={cBr, solid, mark=square*, mark size=1.2pt, mark options={solid, fill=cBr}},
  m-evo/.style={cP, solid, mark=diamond*, mark size=1.8pt, mark options={solid, fill=cP}},
  m-react/.style={black, solid, mark=x, mark size=1.8pt},
  m-ablation/.style={cB, dashed, mark=o, mark size=1.4pt, mark options={solid, fill=white}},
  m-ablation2/.style={cB, densely dotted, mark=triangle, mark size=1.7pt, mark options={solid, fill=white}},
  b-ours/.style={fill=cB, draw=cB, line width=0.4pt},
  b-ours-open/.style={fill=white, draw=cB, line width=0.6pt},
  b-reuse/.style={fill=cB!50, draw=cB!80!black, densely dotted, line width=0.8pt},
  b-reuse-open/.style={fill=white, draw=cB, densely dotted, line width=0.7pt},
  b-ablation/.style={fill=cB!30, draw=cB, densely dashed, line width=0.6pt},
  b-ablation-open/.style={fill=white, draw=cB, densely dashed, line width=0.6pt},
  b-skill/.style={fill=cBr, draw=cBr!80!black, line width=0.4pt},
  b-skill-open/.style={fill=white, draw=cBr, line width=0.6pt},
  b-evo/.style={fill=cP, draw=cP!80!black, line width=0.4pt},
  b-evo-open/.style={fill=white, draw=cP, line width=0.6pt},
  b-frozen/.style={fill=cK!30, draw=cK, line width=0.4pt},
  b-open/.style={fill=white, draw=cK, line width=0.4pt},
}
\pgfplotsset{/tikz/fork/.style={black, densely dotted, line width=0.9pt}}
\pgfplotstableread[col sep=comma]{figure/data/depth.csv}\depth
\pgfplotstableread[col sep=comma]{figure/data/recursion_span.csv}\recspan
\pgfplotstableread[col sep=comma]{figure/data/recursion_counts.csv}\reccounts
\begin{tikzpicture}
\begin{axis}[res, name=pa, width=102pt, height=59pt, ybar stacked, bar width=10pt,
  xmin=0.4, xmax=6.6, xtick={1,...,6}, xticklabel={R\pgfmathprintnumber[fixed, precision=0]{\tick}}, ymin=0, ymax=45, ytick distance=10,
  xlabel={Round}, ylabel={Items admitted}, legend to name=depthlegend, legend columns=-1, legend image code/.code={\draw[#1] (0pt,-2.4pt) rectangle (7.5pt,3pt);},
  legend style={/tikz/every even column/.append style={column sep=5pt}}]
\addplot[fill=cK!25, draw=cK, line width=0.3pt] table[x=round, y=depth0] {\depth}; \addlegendentry{depth 0}
\addplot[fill=cB!28, draw=cB!70!black, line width=0.3pt] table[x=round, y=depth1] {\depth}; \addlegendentry{1}
\addplot[fill=cB!62, draw=cB!70!black, line width=0.3pt] table[x=round, y=depth2] {\depth}; \addlegendentry{2}
\addplot[fill=cB, draw=cB!70!black, line width=0.3pt] table[x=round, y=depth3plus] {\depth};
\addlegendentry{$\geq$\,3}
\end{axis}
\begin{axis}[res, at={(pa.south west)}, anchor=south west, width=102pt, height=59pt, hide axis,
  xmin=0.4, xmax=6.6, ymin=0, ymax=45]
\addplot[only marks, mark=none, point meta=explicit,
  nodes near coords={\pgfmathprintnumber[fixed, precision=0]{\pgfplotspointmeta}\%},
  every node near coord/.append style={value, anchor=south}] table[x=round, y=total, meta=share] {\depth};
\end{axis}
\begin{axis}[res, name=pb, at={(pa.south east)}, anchor=south west, xshift=36pt, width=188pt,
  height=59pt, ybar, bar width=10.2pt, xmin=0.5, xmax=3.5, xtick={1,2,3}, ymin=0, ymax=100,
  ytick distance=25, xlabel={Sources spanned}, ylabel={Correct (\%)},
  legend to name=armlegend, legend columns=-1, legend image code/.code={\draw[#1] (0pt,-2.4pt) rectangle (7.5pt,3pt);},
  legend style={/tikz/every even column/.append style={column sep=8pt}}]
\addplot[b-ours, bar shift=-22.00pt] table[x=span, y=hplus] {\recspan}; \addlegendentry{\sysname{}}
\addplot[b-reuse, bar shift=-11.00pt] table[x=span, y=hreuse] {\recspan}; \addlegendentry{Reuse-only}
\addplot[b-ablation, bar shift=0.00pt] table[x=span, y=hzero] {\recspan}; \addlegendentry{without recursion}
\addplot[b-skill, bar shift=11.00pt] table[x=span, y=splus] {\recspan}; \addlegendentry{Skill library}
\addplot[b-evo, bar shift=22.00pt] table[x=span, y=eplus] {\recspan}; \addlegendentry{\evoname{}}
\addplot[draw=none, fill=none, bar shift=-22.00pt, point meta=explicit, nodes near coords, every node near coord/.append style={value, rotate=90, anchor=west, text=white}] table[x=span, y=zero, meta=hplus] {\recspan};
\addplot[draw=none, fill=none, bar shift=-11.00pt, point meta=explicit, nodes near coords, every node near coord/.append style={value, rotate=90, anchor=west, text=black}] table[x=span, y=zero, meta=hreuse] {\recspan};
\addplot[draw=none, fill=none, bar shift=0.00pt, point meta=explicit, nodes near coords, every node near coord/.append style={value, rotate=90, anchor=west, text=black}] table[x=span, y=zero, meta=hzero] {\recspan};
\addplot[draw=none, fill=none, bar shift=11.00pt, point meta=explicit, nodes near coords, every node near coord/.append style={value, rotate=90, anchor=west, text=white}] table[x=span, y=zero, meta=splus] {\recspan};
\addplot[draw=none, fill=none, bar shift=22.00pt, point meta=explicit, nodes near coords, every node near coord/.append style={value, rotate=90, anchor=west, text=black}] table[x=span, y=zero, meta=eplus] {\recspan};
\node[value, anchor=north east, inner sep=0pt] at (rel axis cs:1,1)
  {\hbox to 13.3pt{\leaders\hbox to 1.9pt{\rule[2pt]{0.9pt}{0.9pt}\hss}\hfill}\ \,at R3};
\end{axis}
\begin{axis}[res, at={(pb.south west)}, anchor=south west, width=188pt, height=59pt, hide axis,
  xmin=0.5, xmax=3.5, ymin=0, ymax=100]
\addplot[only marks, mark=-, mark size=29.0pt, mark options={fork}] table[x=span, y=fork] {\recspan};
\end{axis}
\begin{axis}[res, name=pc, at={(pb.south east)}, anchor=south west, xshift=32pt, width=124pt,
  height=59pt, ybar, bar width=15pt, xmin=0.4, xmax=5.6, xtick={1,...,5},
  xtick style={draw=none},
  xticklabel={\pgfplotstablegetelem{\ticknum}{requests_per_correct}\of\reccounts
    \pgfmathprintnumber[fixed, precision=0, 1000 sep={\mathord{,}}]{\pgfplotsretval}},
  ymin=0, ymax=90, ytick distance=30, xlabel={Source requests per correct item}, ylabel={Items},
  every node near coord/.append style={count},
  legend style={at={(1.0,1.0)}, anchor=north east, font=\scriptsize}, legend image code/.code={\draw[#1] (0pt,-2.4pt) rectangle (7.5pt,3pt);}]
\addlegendimage{b-open}\addlegendentry{admitted}
\addlegendimage{fill=cK!70, draw=cK}\addlegendentry{independently correct}
\addplot[b-ours-open, bar shift=0pt, restrict x to domain=1:1, nodes near coords] table[x=arm, y=admitted] {\reccounts};
\addplot[b-ours, bar shift=0pt, restrict x to domain=1:1, nodes near coords, every node near coord/.append style={anchor=north, text=white}] table[x=arm, y=correct] {\reccounts};
\addplot[b-reuse-open, bar shift=0pt, restrict x to domain=2:2, nodes near coords] table[x=arm, y=admitted] {\reccounts};
\addplot[b-reuse, bar shift=0pt, restrict x to domain=2:2, nodes near coords, every node near coord/.append style={anchor=north, text=black}] table[x=arm, y=correct] {\reccounts};
\addplot[b-ablation-open, bar shift=0pt, restrict x to domain=3:3, nodes near coords] table[x=arm, y=admitted] {\reccounts};
\addplot[b-ablation, bar shift=0pt, restrict x to domain=3:3, nodes near coords, every node near coord/.append style={anchor=north, text=black}] table[x=arm, y=correct] {\reccounts};
\addplot[b-skill-open, bar shift=0pt, restrict x to domain=4:4, nodes near coords] table[x=arm, y=admitted] {\reccounts};
\addplot[b-skill, bar shift=0pt, restrict x to domain=4:4, nodes near coords, every node near coord/.append style={anchor=north, text=white}] table[x=arm, y=correct] {\reccounts};
\addplot[b-evo-open, bar shift=0pt, restrict x to domain=5:5, nodes near coords] table[x=arm, y=admitted] {\reccounts};
\addplot[b-evo, bar shift=0pt, restrict x to domain=5:5, nodes near coords, every node near coord/.append style={anchor=north, text=black}] table[x=arm, y=correct] {\reccounts};
\end{axis}
\node[anchor=south, inner sep=0pt] at ($(pa.north)+(0,4pt)$) {\pgfplotslegendfromname{depthlegend}};
\node[anchor=south, inner sep=0pt] at ($(pb.north west)!0.5!(pc.north east)+(0,4pt)$)
  {\pgfplotslegendfromname{armlegend}};
\coordinate (cap) at ($(pa.outer south)+(0,-2pt)$);
\node[sub] at (pa.south |- cap) {(a) Admitted items by justification depth};
\node[sub] at (pb.south |- cap) {(b) Held-out accuracy at R6};
\node[sub] at (pc.south |- cap) {(c) Items admitted in R4 to R6};
\end{tikzpicture}
\caption{Contribution of recursion. (a)~Items admitted per round by justification depth, with the share that used an
  earlier-round item above each bar. (b)~Held-out accuracy at R6 by sources spanned, for \sysname{} and four
  improvers branched from its R3. (c)~Items admitted in R4 to R6; the filled part passed the correctness audit.}
\Description{Three panels side by side. Left: stacked bars for rounds R1 to R6 of items admitted by
  justification depth zero, one, two and three or more, with the share of items that needed an item admitted in an
  earlier round printed above each bar. Middle: correct percentage for one, two and three sources, one bar per improver: the full system, Reuse-only, without recursion, Skill library and the adapted EvoOntology, with a dotted
  line at the value at R3. Right: for the same improvers, a bar of items admitted with the independently correct
  part filled, and the source requests per correct item written under each bar.}
\label{fig:recursion}
\end{figure*}

Table~\ref{tab:overall} presents end-to-end results on I-cloud. At R6, \sysname\ answers 83.9\% of held-out investigations correctly, compared with 58.1\% for Frozen ontology and 41.6\% for the ReAct agent. Before any learning, Frozen ontology gains $16.5$~points over ReAct using roughly one-fifth as many LLM calls; over half of this gain stems from hybrid execution over verified items, as placing R0 in the prompt (ReAct + ontology) reaches only 49.0\%. Ontology evolution adds $25.8$~more points and closes 92\% of the gap to Expert ontology (86.2\%); with zero human confirmations, \sysname\ still reaches 80.9\%. Whereas Expert ontology required 96~engineer-hours of manual schema mapping, \sysname\ needed 12.5~hours of human effort (document collection, confirmations, and reviewing refuted items) after 38~person-days of one-time framework engineering.

Ontology learning also cuts silent wrong answers from 24.5\% at R0 to 5.4\% at R6, below even Expert ontology (6.4\%), while \sysname\ abstains on the other 10.7\% whenever required items are unverified. Gains are largest where implicit correspondences dominate: on the 57 three-source investigations, accuracy more than doubles from 26.3\% to 63.2\% (36 solved, 95\% CI [50.7, 75.7]), while single-source accuracy rises from 74.8\% to 93.0\%.

\begin{table}[t]
  \caption{Accuracy (\%) on the 400 single-source investigations of P-real, with \sysname\ at R6 and the best
    per model in bold.}
  \label{tab:public}
  \small
  \begin{tabular*}{\columnwidth}{@{}l@{\extracolsep{\fill}}*{4}{r}@{}}
    \toprule
    Model & \begin{tabular}[b]{@{}r@{}}ReAct\\agent\end{tabular} & NL2SQL & \begin{tabular}[b]{@{}r@{}}Frozen\\ontology\end{tabular} & \sysname{} \\
    \midrule
    DeepSeek-V4 & 63.5 & 72.3 & 81.0 & \textbf{94.8} \\
    GLM-5.1 & 60.3 & 69.5 & 79.5 & \textbf{93.5} \\
    Qwen3.7-Plus & 57.8 & 66.8 & 78.3 & \textbf{92.0} \\
    Claude Sonnet 4.6 & 66.0 & 74.0 & 82.3 & \textbf{95.3} \\
    \bottomrule
  \end{tabular*}
\end{table}

These trends hold across models and public workloads. With Qwen3.7-Plus on I-cloud, accuracy climbs from 55.4\% at R0 to 80.5\% at R6. On P-real, all four tested LLMs preserve the ranking of \sysname, Frozen ontology, NL2SQL, and ReAct (Table~\ref{tab:public}). On P-controlled, \sysname\ reaches 71.3\%, approaching Expert ontology (75.0\%) and outperforming \evoname\ (58.8\%), Skill library (55.4\%), Frozen ontology (47.1\%), and Text memory (45.0\%).

\subsection{Evaluation on Self-Improvement (Q2, Q3)}
\label{sec:eval-growth}

\stitle{Improvement Trajectory over Rounds (Q2).}
Held-out accuracy rises every round, most steeply through R4 (Figure~\ref{fig:growth}(a)), reaching 72.5\% at R2, 80.2\% at R4, and 83.9\% at R6 (95\% CI [79.7, 88.1]). At R6, \sysname\ solves 58 investigations missed by \evoname\ while missing only 16 that \evoname\ solves (\(p<0.001\)). Under the same per-round budget, Skill library and \evoname\ improve mainly in R1 and R2 before leveling off at 66.4\% and 69.8\%; their wrong-answer rates remain at 20.1\% and 17.4\% (Figure~\ref{fig:growth}(b)) because admitted errors persist in their stores. Text memory degrades from 60.4\% in R1 to 54.0\% in R6, with 29 of its 41 newly broken answers caused by retrieving memorized false ``none'' conclusions.

Between R0 and R6, \sysname\ newly solved 101 investigations and regressed on 24 ($p<0.001$), converting 55 of R0's 73 wrong answers and 46 of R0's 52 unresolved outputs into correct answers while retaining 149 of R0's 173 correct ones. Among the 24 regressions, 18 became unresolved after an item they used was narrowed or suspended, 4 became wrong through an overly wide scope, and 2 through a faulty identity.

Deployment admission logs (Figure~\ref{fig:growth}(c)) follow the strata of Section~\ref{sec:evolution-instruments}: completeness assertions lead R1 admissions, identities peak in R2, and metric bindings dominate from R3 onward once complete entity lists and verified identities serve as instruments. Operator confirmations drop after R2 to 3 requests in R6 even as verified items grow from 112 at R0 to 274 at R6, alongside 38 unresolved and 19 refuted items.

\stitle{Isolating Recursive Instrument Reuse (Q3).}\label{sec:eval-recursion}
We define the justification depth of a post-R0 item as $0$ if its probe used only R0 items, and $1$ plus the maximum depth of its instruments otherwise. In the deployment run (Figure~\ref{fig:recursion}(a)), 64\% of R2 admissions and 86\% of R4 to R6 admissions (55 of 64) relied on instruments learned in earlier rounds. Specifically, the complete host inventory verified in R1 powered 23 probes admitting 9 identities in R2, which in turn served in 61 metric-binding probes across R3 and R4.

To isolate recursive chaining from simply running three additional rounds, we fork each fold run at R3 into five improver variants under identical solver and budget settings. \emph{Reuse-only} can use R3 items and cached probes as instruments but cannot chain items verified after R3, whereas \emph{\sysname\ without recursion} probes every candidate without using admitted items as instruments; Skill library and \evoname\ likewise fork from the R3 checkpoint, giving them a stronger start than in Table~\ref{tab:overall}.

By R6, full \sysname\ reaches 83.9\% versus 79.5\% without recursion (Figure~\ref{fig:teaser}(c)). The gap widens on three-source investigations (Figure~\ref{fig:recursion}(b)), where \sysname\ solves 36 of 57 versus 29 without recursion (a $12.3$-point drop) and 31 (54.4\%) for Reuse-only; reusing R3 instruments accounts for 2 of the 7 extra solutions and chaining post-R3 instruments accounts for the remaining 5. Probing efficiency explains this gap (Figure~\ref{fig:recursion}(c)): when we audit admitted items against hardware exports and telemetry catalogs (averaging admission counts across both fold runs), \sysname\ issues 557 source requests per correct item learned between R4 and R6, versus 773 for Reuse-only and 1{,}000 ($1.8\times$ as many) without recursion. Meanwhile, \sysname\ without recursion, Skill library, and \evoname\ all finish R6 below R3's 30 solved three-source investigations (52.6\%) while admitting more faulty items (5, 12, and 6 versus 3 for \sysname), and a single faulty identity or binding corrupts every multi-hop plan invoking it. On P-controlled, \sysname\ closes 43 of 48 injected gaps, ahead of Reuse-only (35), \evoname\ (33), Skill library (31), and \sysname\ without recursion (29).

\begin{figure}[t]
\centering
\providecolor{cBr}{HTML}{8C564B}
\pgfplotsset{
  res/.style={scale only axis, axis lines*=left, axis line style={cK, line width=0.4pt},
    tick style={cK, line width=0.4pt}, major tick length=2pt, tick align=outside,
    tick label style={font=\scriptsize, text=black, inner sep=1.5pt},
    label style={font=\footnotesize, text=black, inner sep=1pt},
    xlabel shift=0pt, ylabel shift=0pt, enlargelimits=false, clip=false,
    legend style={font=\footnotesize, draw=none, fill=none, inner sep=0pt, outer sep=0pt,
      nodes={inner sep=1.5pt}},
    legend cell align=left, every axis plot/.append style={line width=0.8pt}},
  /tikz/value/.style={font=\scriptsize, text=black, inner sep=1pt, /pgf/number format/fixed,
    /pgf/number format/fixed zerofill, /pgf/number format/precision=1, /pgf/number format/1000 sep={}},
  /tikz/count/.style={value, /pgf/number format/fixed zerofill=false, /pgf/number format/precision=0,
    /pgf/number format/1000 sep={\mathord{,}}},
  /tikz/plain/.style={value, /pgf/number format/fixed zerofill=false, /pgf/number format/precision=1},
  /tikz/sub/.style={font=\footnotesize, text=black, inner sep=0pt, anchor=north},
  m-ours/.style={cB, solid, mark=*, mark size=1.4pt, mark options={solid, fill=cB}},
  m-frozen/.style={cK, dashed, mark=none},
  m-expert/.style={cK, densely dotted, mark=none, line width=1pt},
  m-text/.style={black, solid, mark=triangle*, mark size=1.8pt, mark options={solid, fill=black}},
  m-skill/.style={cBr, solid, mark=square*, mark size=1.2pt, mark options={solid, fill=cBr}},
  m-evo/.style={cP, solid, mark=diamond*, mark size=1.8pt, mark options={solid, fill=cP}},
  m-react/.style={black, solid, mark=x, mark size=1.8pt},
  m-ablation/.style={cB, dashed, mark=o, mark size=1.4pt, mark options={solid, fill=white}},
  m-ablation2/.style={cB, densely dotted, mark=triangle, mark size=1.7pt, mark options={solid, fill=white}},
  b-ours/.style={fill=cB, draw=cB, line width=0.4pt},
  b-ours-open/.style={fill=white, draw=cB, line width=0.6pt},
  b-reuse/.style={fill=cB!50, draw=cB!80!black, densely dotted, line width=0.8pt},
  b-reuse-open/.style={fill=white, draw=cB, densely dotted, line width=0.7pt},
  b-ablation/.style={fill=cB!30, draw=cB, densely dashed, line width=0.6pt},
  b-ablation-open/.style={fill=white, draw=cB, densely dashed, line width=0.6pt},
  b-skill/.style={fill=cBr, draw=cBr!80!black, line width=0.4pt},
  b-skill-open/.style={fill=white, draw=cBr, line width=0.6pt},
  b-evo/.style={fill=cP, draw=cP!80!black, line width=0.4pt},
  b-evo-open/.style={fill=white, draw=cP, line width=0.6pt},
  b-frozen/.style={fill=cK!30, draw=cK, line width=0.4pt},
  b-open/.style={fill=white, draw=cK, line width=0.4pt},
}
\pgfplotstableread[col sep=comma]{figure/data/admission_wrong.csv}\wrongitems
\pgfplotstableread[col sep=comma]{figure/data/admission_negatives.csv}\negatives
\begin{tikzpicture}
\begin{axis}[res, name=pa, width=80pt, height=55pt, xmin=0.75, xmax=6.25,
  xtick={1,...,6}, xticklabel={R\pgfmathprintnumber[fixed, precision=0]{\tick}}, ymin=0, ymax=30, ytick distance=10,
  xlabel={Round}, ylabel={Wrong items (\%)}, legend to name=admissionrules, legend columns=-1,
  legend image code/.code={\draw[#1, mark repeat=2, mark phase=2] plot coordinates {(0pt,0pt) (6pt,0pt) (12pt,0pt)};},
  legend style={font=\scriptsize, /tikz/every even column/.append style={column sep=4pt}}]
\addplot[m-ablation2] table[x=round, y=direct] {\wrongitems}; \addlegendentry{without probes}
\addplot[m-ablation] table[x=round, y=noscope] {\wrongitems}; \addlegendentry{without scope}
\addplot[m-ours] table[x=round, y=probe] {\wrongitems}; \addlegendentry{\sysname}
\end{axis}
\begin{axis}[res, name=pb, at={(pa.south east)}, anchor=south west, xshift=36pt, width=100pt,
  height=55pt, ybar, bar width=11pt, xmin=0.5, xmax=3.5, xtick={1,2,3},
  xticklabels={{wrong\\``none''}, {wrong\\answers}, {requests per\\absence}},
  xticklabel style={align=center, font=\scriptsize, inner sep=1pt},
  ymode=log, log origin=infty, ymin=0.5, ymax=300, log ticks with fixed point,
  ylabel={Count (log scale)}, every node near coord/.append style={value},
  legend to name=admissionnegatives, legend columns=-1, legend image code/.code={\draw[#1] (0pt,-2.4pt) rectangle (7.5pt,3pt);},
  legend style={font=\scriptsize, /tikz/every even column/.append style={column sep=5pt}}]
\addplot[b-ablation, bar shift=-6pt, nodes near coords={\pgfplotspointmeta}, point meta=explicit symbolic] table[x=measure, y=accept, meta=accept_label] {\negatives}; \addlegendentry{accepted}
\addplot[b-ours, bar shift=6pt, nodes near coords={\pgfplotspointmeta}, point meta=explicit symbolic] table[x=measure, y=earned, meta=earned_label] {\negatives}; \addlegendentry{verified}
\end{axis}
\node[anchor=south west, inner sep=0pt] at ($(pa.outer west |- pa.north)+(0,4pt)$)
  {\pgfplotslegendfromname{admissionrules}};
\node[anchor=south east, inner sep=0pt] at ($(pb.north east)+(0,4pt)$)
  {\pgfplotslegendfromname{admissionnegatives}};
\coordinate (cap) at ($(pb.outer south)+(0,-2pt)$);
\node[sub] at (pa.south |- cap) {(a) Wrong items in the ontology};
\node[sub] at (pb.south |- cap) {(b) Absences};
\end{tikzpicture}
\caption{Effect of probe-based admission on P-controlled. (a)~Share of wrong items in the ontology per round.
  (b)~Absences accepted on an empty result against verified absences.}
\Description{Two panels side by side, each under its own legend row. Left: three lines over rounds R1 to
  R6, the share of wrong items when candidates are recorded with no probe, admitted on a probe without
  scope, and admitted on a probe with scope. Right: on a log scale, bar pairs for absences accepted on an empty result and for absences admitted after a complete search, counting wrong none items, later wrong answers, and requests per absence.}
\label{fig:admission}
\end{figure}
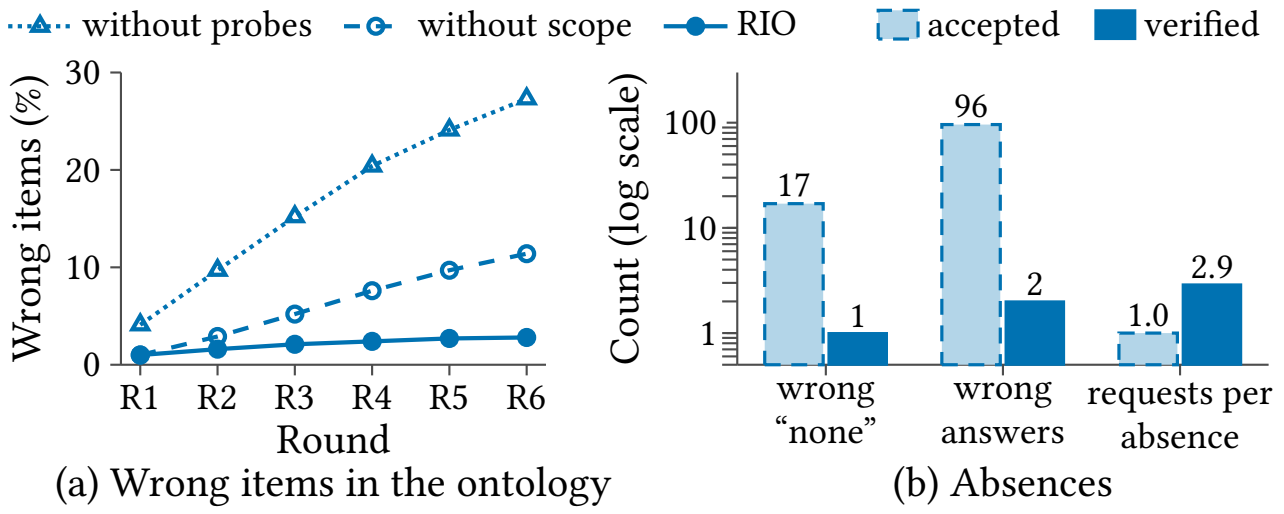

\subsection{Evaluation on Probe-Based Admission (Q4)}
\label{sec:eval-admission}

Because recursive probing builds on prior admissions, a weak gate compounds errors. Over identical candidate streams on P-controlled (Figure~\ref{fig:admission}(a)), \sysname\ holds erroneous items to 2.8\% at R6. Accepting plausible candidates without live probes (\sysname\ without probes) raises the wrong-item rate to 27.3\%, while probing without restricting items to tested populations (\sysname\ without scope) leaves 11.4\% wrong when cluster-local rules fail globally. In both ablations, error rates climb faster than in \sysname\ from R2 onward as later admissions build upon faulty upstream items.

Verified absences are equally critical because one false ``none'' corrupts multiple downstream answers (Figure~\ref{fig:admission}(b)). P-controlled injects 40 candidate absence claims, half genuinely empty and half false empties. Accepting zero-row results at face value (\sysname\ without verified absences) admits 17 of the 20 false empties by R6, corrupting 96 of 1{,}440 downstream answers. Sliced absence probing (Proposition~\ref{prop:negative}) admits just 1 erroneous absence (affecting 2 answers) and leaves 6 ambiguous cases unresolved, at 2.9 source requests per check versus 1.0; that lone error arose when live alarm labels were renamed mid-window so condition~(2) held only for historical labels, and the next revision refuted it.

Finally, injecting an unmodeled time-zone skew into P-controlled metric timestamps affected 18 investigations. Because probes could not certify window coverage, \sysname\ abstained on 14 cases, answered 3 correctly, and returned 1 wrong answer, compared with 2 unresolved, 7 correct, and 9 wrong for Skill library.

\subsection{Evaluation on Self-Correction (Q5)}
\label{sec:eval-maintenance}

We evaluate selective revalidation under both triggers of Section~\ref{sec:maintenance}. Across the 12 revision events of P-controlled (Figure~\ref{fig:revalidation}(b)), where \ontstate{} holds 251 verified items and each event compromises 11.5 items on average, selective revalidation identifies every compromised item and restores accuracy on the 138 affected investigations to 97.5\%. This matches re-probing the entire ontology ($0.0$-point paired difference, 95\% CI [\(-0.9\), 0.9]) while testing only 13.4 items and issuing 268 source requests per event, nearly $19\times$ fewer than full revalidation (251 items, 5{,}020 requests). Call-based maintenance, tracking only runtime plan calls, misses 4.2 compromised items per event, while static Expert ontology drops from 92.0\% to 61.3\% after the events.

During the live Round~5 scope collision (Section~\ref{sec:maintenance-revalidation}), selective revalidation suspended and re-probed 14 dependent items (11 re-verified, 3 refuted) with 100\% recall against a manual dependency audit. On the 57 three-source investigations, accuracy with the deployment ontology stood at 56.1\% before the collision, dipped to 40.4\% during the 38-minute re-probing window while suspended items abstained, and rose to 59.6\% under the narrowed rule.

\subsection{Transferability across Models (Q6)}
\label{sec:eval-transfer}

Because items encode verified source properties rather than model-specific prompt heuristics, an ontology grown by one LLM serves another nearly as well as that model's own. On three-source I-cloud investigations, Qwen3.7-Plus paired with the R6 ontology grown by GLM-5.1 achieves 61.4\%, matching Qwen3.7-Plus with its own R6 ontology (59.6\%) and more than doubling its R0 score (24.6\%); in the reverse direction, GLM-5.1 achieves 57.9\% with the Qwen3.7-Plus ontology versus 63.2\% with its own. Across all four models of Table~\ref{tab:public} on P-controlled, using another model's ontology scores just 1.6~points lower on average (95\% paired CI [\(-2.4\), \(-0.9\)]).

\subsection{Deployment Cost and Operator Time (Q7)}
\label{sec:eval-deployment}

\stitle{Production Footprint.}
\sysname\ served 9 operators in Huawei Cloud from July~14 to September~26, 2026, handling 1{,}120 live investigations over six rounds. Bootstrapping R0 with GLM-5.1 required 0.4\,k LLM calls, 3\,k source requests, and 2~engineer-hours to gather manuals; subsequent rounds averaged 1.1\,k LLM calls, 19\,k source requests, and 2.6\,hours of wall-clock time. Serving roughly 187 investigations per round consumed 0.49\,k LLM calls and 5\,k source requests (95th-percentile latency 118\,s at R6), with the remainder spent on background probing. Per investigation, \sysname\ spends 2.6 LLM calls on answering and 3.2 on self-improvement (3.6\,k improver calls overall), fewer in total than ReAct spends on answering alone (Table~\ref{tab:overall}). Background probing declined from 19\,k requests in R1 to 10\,k in R6, and one round's traffic represents roughly 0.3\% of the sources' daily request volume.

\stitle{Operator Productivity.}
In a paired timing study of 60 live investigations stratified across one, two, and three sources, \sysname\ reduced median operator time to a verified answer from 12, 31, and 58~minutes by hand to 3, 6, and 11~minutes, including trace verification. Operators completed 97\% of investigations within one hour with \sysname\ versus 70\% by hand. On the 9 of 60 cases where \sysname\ returned unresolved, naming the missing item enabled operators to finish manually in a median of 14~minutes. Across the deployment, 41 confirmation prompts yielded 32 verified items.

\section{Production Case Study and Lessons}
\label{sec:experience}

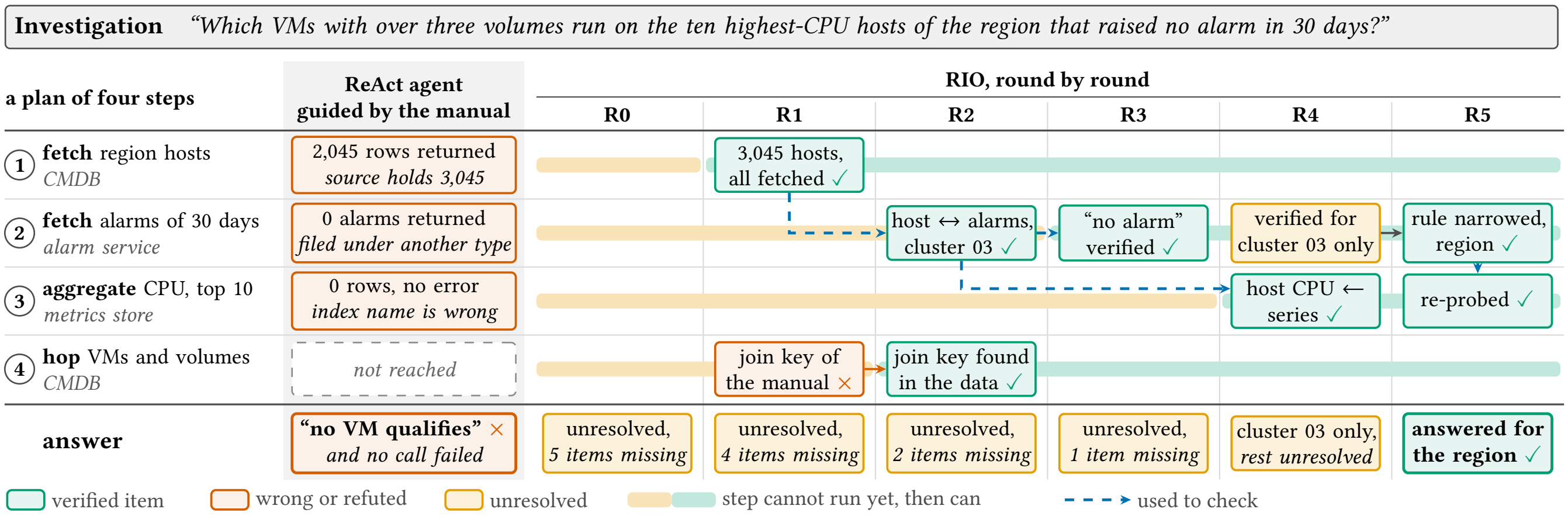
\begin{figure*}[t]
  \centering
  \begin{tikzpicture}[x=1cm,y=1cm]
  \def\xL{3.16}\def\xM{5.96}\def\cw{1.948}\def\xR{17.65}
  \def\ya{-1.07}\def\yb{-1.84}\def\yc{-2.61}\def\yd{-3.38}\def\ye{-4.22}
  \tikzset{
    it/.style={box, font=\scriptsize, align=center, text width=1.58cm, inner xsep=1.4pt, inner ysep=2pt, minimum height=0.60cm},
    man/.style={box, bad, font=\scriptsize, align=center, text width=2.42cm, inner xsep=1.6pt, inner ysep=2pt, minimum height=0.60cm},
    lab/.style={anchor=west, align=left, font=\scriptsize, inner sep=0pt, text width=2.7cm},
    hd/.style={font=\scriptsize\bfseries, inner sep=0pt},
    sub/.style={font=\scriptsize\itshape, text=black!70, inner sep=0pt},
    barw/.style={fill=cA!28, draw=none, rounded corners=1.6pt},
    barg/.style={fill=cG!24, draw=none, rounded corners=1.6pt},
  }
  \def\ok{\textcolor{cG}{\checkmark}}
  \def\no{\textcolor{cR}{$\times$}}
  \foreach \i in {0,...,5} {\coordinate (c\i) at ({\xM+(\i+0.5)*\cw},0);}
  \node[box, ctx, anchor=south west, text width=17.36cm, inner sep=3pt, font=\footnotesize] (q) at (0,0.24)
    {\textbf{Investigation}\quad\emph{``Which VMs with over three volumes run on the ten highest-CPU hosts of the region that raised no alarm in 30 days?''}};
  \fill[black!5] (\xL,0.10) rectangle (\xM-0.08,-4.63);
  \foreach \i in {1,...,5} {\draw[black!14, line width=0.4pt] ({\xM+\i*\cw},-0.36) -- ({\xM+\i*\cw},-4.63);}
  \node[hd, align=center] at ({(\xL+\xM-0.08)/2},-0.33) {ReAct agent\\ guided by the manual};
  \node[hd] at ({(\xM+\xR)/2},-0.12) {\sysname{}, round by round};
  \draw[cK, line width=0.4pt] (\xM+0.06,-0.30) -- (\xR-0.04,-0.30);
  \foreach \i/\t in {0/R0,1/R1,2/R2,3/R3,4/R4,5/R5} {\node[hd] at ($(c\i)+(0,-0.50)$) {\t};}
  \node[hd, anchor=west] at (0,-0.33) {a plan of four steps};
  \draw[cK, line width=0.6pt] (0,-0.68) -- (\xR,-0.68);
  \foreach \y in {-1.455,-2.225,-2.995} {\draw[black!14, line width=0.4pt] (0,\y) -- (\xR,\y);}
  \draw[cK, line width=0.6pt] (0,-3.78) -- (\xR,-3.78);
  \foreach \k/\y/\op/\what/\src in {1/\ya/fetch/region hosts/CMDB, 2/\yb/fetch/{alarms of 30 days}/alarm service,
      3/\yc/aggregate/{CPU, top 10}/metrics store, 4/\yd/hop/VMs and volumes/CMDB} {
    \node[num] (n\k) at (0.17,\y) {\k};
    \node[lab] at (0.42,\y) {\textbf{\op}\ \what\\ {\itshape\color{black!65}\src}};
  }
  \node[lab, font=\footnotesize\bfseries] at (0.42,\ye) {answer};
  \node[man] at ({(\xL+\xM-0.08)/2},\ya) {2,045 rows returned\\ {\itshape source holds 3,045}};
  \node[man] at ({(\xL+\xM-0.08)/2},\yb) {0 alarms returned\\ {\itshape filed under another type}};
  \node[man] at ({(\xL+\xM-0.08)/2},\yc) {0 rows, no error\\ {\itshape index name is wrong}};
  \node[box, dashed, draw=black!45, font=\scriptsize\itshape, text=black!60, align=center, text width=2.42cm, minimum height=0.60cm, inner xsep=1.6pt, inner ysep=2pt]
    at ({(\xL+\xM-0.08)/2},\yd) {not reached};
  \node[man, line width=0.9pt] at ({(\xL+\xM-0.08)/2},\ye) {\textbf{``no VM qualifies''}\ \no\\ {\itshape and no call failed}};
  \foreach \y/\n in {\ya/1,\yb/3,\yc/4,\yd/2} {
    \path[barw] (\xM+0.06,\y-0.085) rectangle ({\xM+\n*\cw-0.03},\y+0.085);
    \path[barg] ({\xM+\n*\cw+0.03},\y-0.085) rectangle (\xR-0.04,\y+0.085);
  }
  \node[it, good] (fetch) at ($(c1)+(0,\ya)$) {3,045 hosts,\\ all fetched\ \ok};
  \node[it, good] (id)    at ($(c2)+(0,\yb)$) {host $\leftrightarrow$ alarms,\\ cluster~03\ \ok};
  \node[it, good] (neg)   at ($(c3)+(0,\yb)$) {``no alarm''\\ verified\ \ok};
  \node[it, good] (bind)  at ($(c4)+(0,\yc)$) {host CPU $\leftarrow$\\ series\ \ok};
  \node[it, bad]  (key0)  at ($(c1)+(0,\yd)$) {join key of\\ the manual\ \no};
  \node[it, good] (key)   at ($(c2)+(0,\yd)$) {join key found\\ in the data\ \ok};
  \node[it, wait] (wide)  at ($(c4)+(0,\yb)$) {verified for\\ cluster~03 only};
  \node[it, good] (rev)   at ($(c5)+(0,\yb)$) {rule narrowed,\\ region\ \ok};
  \node[it, good] (rep)   at ($(c5)+(0,\yc)$) {re-probed\ \ok};
  \draw[use] (fetch.south) |- (id.west);
  \draw[use] (id.east) -- (neg.west);
  \draw[use] (id.south) |- ($(bind.west)+(0,0.14)$);
  \draw[use] (rev.south) -- (rep.north);
  \draw[->, cR, line width=0.7pt] (key0.east) -- (key.west);
  \draw[->, cK, line width=0.7pt] (wide.east) -- (rev.west);
  \foreach \i/\t in {0/5 items missing,1/4 items missing,2/2 items missing,3/1 item missing} {
    \node[it, wait] at ($(c\i)+(0,\ye)$) {unresolved,\\ {\itshape \t}};
  }
  \node[it, wait] at ($(c4)+(0,\ye)$) {cluster~03 only,\\ {\itshape rest unresolved}};
  \node[it, good, line width=0.9pt] at ($(c5)+(0,\ye)$) {\textbf{answered for}\\ \textbf{the region}\ \ok};
  \begin{scope}[shift={(0,-4.86)}]
    \node[box, good, minimum width=0.42cm, minimum height=0.22cm, inner sep=0pt] (k1) at (0.24,0) {};
    \node[sub, anchor=west, font=\scriptsize] at (k1.east) {\ verified item};
    \node[box, bad, minimum width=0.42cm, minimum height=0.22cm, inner sep=0pt] (k2) at (2.55,0) {};
    \node[sub, anchor=west, font=\scriptsize] at (k2.east) {\ wrong or refuted};
    \node[box, wait, minimum width=0.42cm, minimum height=0.22cm, inner sep=0pt] (k3) at (5.20,0) {};
    \node[sub, anchor=west, font=\scriptsize] at (k3.east) {\ unresolved};
    \path[barw] (7.05,-0.085) rectangle (7.55,0.085); \path[barg] (7.55,-0.085) rectangle (8.05,0.085);
    \node[sub, anchor=west, font=\scriptsize] at (8.05,0) {\ step cannot run yet, then can};
    \draw[use] (12.0,0) -- (12.75,0);
    \node[sub, anchor=west, font=\scriptsize] at (12.75,0) {\ used to check};
  \end{scope}
\end{tikzpicture}%
  \caption{One investigation step by step, for the manual-guided ReAct agent and for \sysname{} at R0 to R5.}
  \Description{A grid. Rows are the four steps of the plan, fetch the hosts of the region from the CMDB, fetch the alarms of 30 days from the alarm service, aggregate CPU for the top 10 in the metrics store, and hop to VMs and volumes in the CMDB, followed by a row for the answer. The first column is the ReAct agent guided by the manual, which gets 2,045 of 3,045 rows, 0 alarms because they are filed under another type, 0 rows without an error because the index name is wrong, does not reach the fourth step, and answers that no VM qualifies. Six further columns are the states R0 to R5 of the system. Verified items appear in the round in which they were verified, the complete host fetch in R1, the join key found in the data and the match of hosts to alarms for cluster 03 in R2, the verified no-alarm in R3, and the match of hosts to CPU series in R4, when the alarm match is still verified for cluster 03 only; in R5 the rule is probed on the region, narrowed, and the binding is re-probed. Dashed blue arrows run from the complete fetch to the alarm match, and from the alarm match to the verified absence and to the CPU binding. The answer is unresolved with 5, 4, 2 and 1 items missing in R0 to R3, covers cluster 03 only in R4, and is answered for the region in R5.}
  \label{fig:case}
\end{figure*}

Figure~\ref{fig:case} traces one production investigation from R0 to R5 exercising all five item kinds: finding VMs with more than three attached volumes on the region's ten highest-CPU hosts that raised zero alarms over the preceding 30 days. Prompted with the vendor manual, the ReAct agent encounters no API error yet falsely reports that no qualifying VM exists, as all three silent failures of Example~\ref{ex:silent} occur together. At R0, \sysname{} instead abstains and lists the five unverified items blocking its plan; the list shrinks to four, two, and one over R1 to R3 as prerequisites pass in stratum order: Round~1 certifies regional host pagination and refutes the documented volume join key, Round~2 verifies the cluster-03 alarm prefix rule and empirical volume join key, Round~3 uses that alarm identity to certify the 30-day ``no alarm'' absence, and Round~4 verifies the x86 host CPU binding. Because the alarm rule is verified only for cluster~03 at R4, \sysname{} returns a partial, explicitly cluster-scoped answer. In Round~5, region-wide probing refutes and narrows the alarm rule (Section~\ref{sec:maintenance-revalidation}), selective revalidation updates its dependents, and \sysname{} delivers the complete regional answer.

\stitle{Architectural Lessons for Enterprise Data Agents.}
First, \emph{unverified negative facts are the most damaging entries in agent memory}. Once a zero-row query output is cached as a confirmed absence, later runs trust that empty set as strongly as positive records, even though roughly half of the ``confirmed empty'' runs in Section~\ref{sec:intro} masked live data. Negative results should therefore enter memory only as conditional assertions backed by search-completeness proofs.

Second, \emph{self-correction must trade suspect answers for explicit abstentions, never silent guesses}. Of the 24 regressions from R0 to R6, 18 became abstentions when an upstream item was narrowed or suspended; because each abstention names the missing item, operators in our timing study closed unresolved investigations in a median of 14~minutes.

Third, \emph{human expertise belongs at observational boundaries, not bulk schema authoring}. Whereas authoring a static semantic layer cost 96~engineer-hours, live probes verified most of \ontstate{} autonomously, reserving human input for underdetermined cases such as quiet hosts whose lack of historical alarms leaves naming conventions unobservable.

Fourth, \emph{human confirmation budgets yield the highest return on scope generalizations and cross-source identities}. At R6, 6 of the 16 remaining wrong answers stemmed from overly broad scope assumptions (Rule~3) and 5 from faulty cross-source identities, marking the two boundaries where targeted human confirmation is best spent.

\section{Related Work}
\label{sec:related}

\stitle{Data Integration and OBDA.} Schema matching~\cite{rahm2001schemamatching,zhu2017autojoin} and data profiling~\cite{abedjan2015profiling} discover correspondences from overlapping values, whereas OBDA~\cite{poggi2008linking,xiao2018obdasurvey} queries heterogeneous stores through engineer-authored mappings, which pay-as-you-go dataspaces~\cite{madhavan2007paygo,halevy2006dataspaces,jeffery2008paygo} and Data Tamer~\cite{stonebraker2013datatamer} refine where workloads demand them. \sysname{} instead admits executable items only through falsifiable probes over completeness-certified populations.

\stitle{Relative Completeness and Provenance Maintenance.} Database theory derives query completeness from declared constraints that state where the closed-world assumption~\cite{reiter1978closedworld} holds~\cite{motro1989integrity,levy1996complete,fan2010relative,razniewski2011completeness,razniewski2013processcompleteness}. As APIs declare none, \sysname{} certifies completeness per scope by probing and establishes negative claims via recursive window bisection akin to hidden-web crawling~\cite{sheng2012crawling}. Truth maintenance~\cite{doyle1979tms,dekleer1986atms}, incremental view maintenance~\cite{gupta1993dred,yadav2026enzyme}, deletion propagation~\cite{buneman2002propagation}, and Orchestra~\cite{ives2008orchestra} update derived results along data provenance~\cite{buneman2001provenance}; \sysname{} applies this principle to probe-time justifications.

\stitle{Enterprise Data Agents and Semantic Layers.} Surveys and vision papers~\cite{liu2026agentfirst,luo2026dataagentstutorial,li2026dataagents} list safe knowledge updates, provenance, and rollback as open challenges for data agents; \sysname{} addresses them through probe-based admission, justification indexing, and selective suspension. Text-to-SQL~\cite{gao2024dailsql,luo2025nl2sql} and schema linking~\cite{maamari2024deathschemalinking,eben2025rasl} assume schemas with explicit join paths, which decoupled enterprise services lack~\cite{wang2026fdabench,kayali2025goby}, so deployments rely on human-authored semantic layers such as enterprise knowledge graphs~\cite{sequeda2024kgrole}, curated SQL metric stores~\cite{kim2026semanticlayer}, and UModel~\cite{pei2026umodel}. Cloud-operations LLM agents mainly target log-based root-cause diagnosis~\cite{ahmed2023cloudincidents,zhang2025aiopssurvey,zhou2026dbaiops} rather than cross-source state investigations.

\stitle{Self-Improving Agents.} Recursive self-improvement, first formulated for self-rewriting programs under proof obligations~\cite{schmidhuber2007godel}, now drives self-evolving LLM agents~\cite{zhu2026rsiagent}. EvoOntology~\cite{chong2026evoontology}, the closest prior system and the basis of our adapted baseline, accepts edits when paired evaluation improves accuracy on labeled examples. OaK~\cite{zhang2026oak} and Procedural Graphs~\cite{lu2026proceduralgraphs} apply similar task-level gates, RSIAgent~\cite{zhu2026rsiagent} and CoEvoSkills~\cite{zhang2026coevoskills} use LLM verifiers, skill libraries keep programs that pass execution self-checks~\cite{wang2024voyager,feng2025agentrr}, and text memories summarize past trajectories~\cite{shinn2023reflexion,ouyang2026reasoningbank,zhou2025memento,zhang2026ace}. None of these signals exposes silent zero-row errors without runtime ground truth, whereas \sysname{} validates each item through refutable source-level probes.

\section{Conclusion}
\label{sec:conclusion}

Over independent operational sources that omit cross-system mappings and fail silently, neither static semantic layers nor unverified agent memories are dependable. \sysname{} demonstrates that an enterprise agent can instead maintain a live, executable ontology verified directly against production data, reusing verified items as calibrated instruments to probe new candidates and selectively revalidating dependent knowledge as sources evolve. Across six rounds of production deployment in Huawei Cloud, \sysname{} raised held-out accuracy from 58.1\% to 83.9\% while cutting silent wrong answers from 24.5\% to 5.4\%. Making learned semantics executable, scoped, and falsifiable turns everyday operational traffic into a compounding source of verified enterprise knowledge.

\clearpage
\bibliographystyle{ACM-Reference-Format}
\bibliography{references}

\begin{thebibliography}{52}

\ifx \showCODEN    \undefined \def \showCODEN     #1{\unskip}     \fi
\ifx \showISBNx    \undefined \def \showISBNx     #1{\unskip}     \fi
\ifx \showISBNxiii \undefined \def \showISBNxiii  #1{\unskip}     \fi
\ifx \showISSN     \undefined \def \showISSN      #1{\unskip}     \fi
\ifx \showLCCN     \undefined \def \showLCCN      #1{\unskip}     \fi
\ifx \shownote     \undefined \def \shownote      #1{#1}          \fi
\ifx \showarticletitle \undefined \def \showarticletitle #1{#1}   \fi
\ifx \showURL      \undefined \def \showURL       {\relax}        \fi
\providecommand\bibfield[2]{#2}
\providecommand\bibinfo[2]{#2}
\providecommand\natexlab[1]{#1}
\providecommand\showeprint[2][]{arXiv:#2}
\makeatletter
\@ifundefined{NAT@parse@date}{}{\let\NAT@parse@date@orig\NAT@parse@date}
\@ifundefined{NAT@parse@date}{}{\def\NAT@parse@date#1#2#3#4#5#6@@{\NAT@parse@date@orig#1#2#3#4#5#6@@\def\NAT@tempyear{0000}\def\NAT@tempexlab{{?}}\ifx\NAT@year\NAT@tempyear\ifx\NAT@exlab\NAT@tempexlab\def\NAT@date{[n.\,d.]}\else\edef\NAT@date{[n.\,d.]\NAT@exlab}\fi\fi}}
\makeatother

\bibitem[Abedjan et~al\mbox{.}(2015)]%
        {abedjan2015profiling}
\bibfield{author}{\bibinfo{person}{Ziawasch Abedjan}, \bibinfo{person}{Lukasz
  Golab}, {and} \bibinfo{person}{Felix Naumann}.}
  \bibinfo{year}{2015}\natexlab{}.
\newblock \showarticletitle{Profiling Relational Data: A Survey}.
\newblock \bibinfo{journal}{\emph{The {VLDB} Journal}} \bibinfo{volume}{24},
  \bibinfo{number}{4} (\bibinfo{year}{2015}), \bibinfo{pages}{557--581}.
\newblock
\href{https://doi.org/10.1007/s00778-015-0389-y}{doi:\nolinkurl{10.1007/s00778-015-0389-y}}

\bibitem[Ahmed et~al\mbox{.}(2023)]%
        {ahmed2023cloudincidents}
\bibfield{author}{\bibinfo{person}{Toufique Ahmed}, \bibinfo{person}{Supriyo
  Ghosh}, \bibinfo{person}{Chetan Bansal}, \bibinfo{person}{Thomas Zimmermann},
  \bibinfo{person}{Xuchao Zhang}, {and} \bibinfo{person}{Saravan Rajmohan}.}
  \bibinfo{year}{2023}\natexlab{}.
\newblock \showarticletitle{Recommending Root-Cause and Mitigation Steps for
  Cloud Incidents using Large Language Models}. In
  \bibinfo{booktitle}{\emph{2023 IEEE/ACM 45th International Conference on
  Software Engineering ({ICSE})}}. \bibinfo{publisher}{IEEE},
  \bibinfo{pages}{1737--1749}.
\newblock
\href{https://doi.org/10.1109/ICSE48619.2023.00149}{doi:\nolinkurl{10.1109/ICSE48619.2023.00149}}

\bibitem[Buneman et~al\mbox{.}(2001)]%
        {buneman2001provenance}
\bibfield{author}{\bibinfo{person}{Peter Buneman}, \bibinfo{person}{Sanjeev
  Khanna}, {and} \bibinfo{person}{Wang-Chiew Tan}.}
  \bibinfo{year}{2001}\natexlab{}.
\newblock \showarticletitle{Why and Where: A Characterization of Data
  Provenance}.
\newblock In \bibinfo{booktitle}{\emph{Database Theory -- {ICDT} 2001}},
  \bibfield{editor}{\bibinfo{person}{Jan~Van den Bussche} {and}
  \bibinfo{person}{Victor Vianu}} (Eds.). \bibinfo{publisher}{Springer},
  \bibinfo{pages}{316--330}.
\newblock
\href{https://doi.org/10.1007/3-540-44503-X_20}{doi:\nolinkurl{10.1007/3-540-44503-X_20}}

\bibitem[Buneman et~al\mbox{.}(2002)]%
        {buneman2002propagation}
\bibfield{author}{\bibinfo{person}{Peter Buneman}, \bibinfo{person}{Sanjeev
  Khanna}, {and} \bibinfo{person}{Wang-Chiew Tan}.}
  \bibinfo{year}{2002}\natexlab{}.
\newblock \showarticletitle{On Propagation of Deletions and Annotations through
  Views}. In \bibinfo{booktitle}{\emph{Proceedings of the Twenty-First ACM
  SIGMOD-SIGACT-SIGART Symposium on Principles of Database Systems ({PODS})}}.
  \bibinfo{publisher}{ACM}, \bibinfo{pages}{150--158}.
\newblock
\href{https://doi.org/10.1145/543613.543633}{doi:\nolinkurl{10.1145/543613.543633}}

\bibitem[Chong et~al\mbox{.}(2026)]%
        {chong2026evoontology}
\bibfield{author}{\bibinfo{person}{Meiduo Chong}, \bibinfo{person}{Shaolei
  Zhang}, \bibinfo{person}{Ju Fan}, {and} \bibinfo{person}{Xiaoyong Du}.}
  \bibinfo{year}{2026}\natexlab{}.
\newblock \bibinfo{title}{{EvoOntology}: A Self-Evolving Ontology Layer for
  Data Agents}.
\newblock
\showeprint[arxiv]{2609.15779}~[cs.AI]

\bibitem[de~Kleer(1986)]%
        {dekleer1986atms}
\bibfield{author}{\bibinfo{person}{Johan de Kleer}.}
  \bibinfo{year}{1986}\natexlab{}.
\newblock \showarticletitle{An Assumption-Based {TMS}}.
\newblock \bibinfo{journal}{\emph{Artificial Intelligence}}
  \bibinfo{volume}{28}, \bibinfo{number}{2} (\bibinfo{year}{1986}),
  \bibinfo{pages}{127--162}.
\newblock
\href{https://doi.org/10.1016/0004-3702(86)90080-9}{doi:\nolinkurl{10.1016/0004-3702(86)90080-9}}

\bibitem[Doyle(1979)]%
        {doyle1979tms}
\bibfield{author}{\bibinfo{person}{Jon Doyle}.}
  \bibinfo{year}{1979}\natexlab{}.
\newblock \showarticletitle{A Truth Maintenance System}.
\newblock \bibinfo{journal}{\emph{Artificial Intelligence}}
  \bibinfo{volume}{12}, \bibinfo{number}{3} (\bibinfo{year}{1979}),
  \bibinfo{pages}{231--272}.
\newblock
\href{https://doi.org/10.1016/0004-3702(79)90008-0}{doi:\nolinkurl{10.1016/0004-3702(79)90008-0}}

\bibitem[Eben et~al\mbox{.}(2025)]%
        {eben2025rasl}
\bibfield{author}{\bibinfo{person}{Jeffrey Eben}, \bibinfo{person}{Aitzaz
  Ahmad}, {and} \bibinfo{person}{Stephen Lau}.}
  \bibinfo{year}{2025}\natexlab{}.
\newblock \bibinfo{title}{{RASL}: Retrieval Augmented Schema Linking for
  Massive Database {Text-to-SQL}}.
\newblock
\showeprint[arxiv]{2507.23104}~[cs.CL]

\bibitem[Fan and Geerts(2010)]%
        {fan2010relative}
\bibfield{author}{\bibinfo{person}{Wenfei Fan} {and} \bibinfo{person}{Floris
  Geerts}.} \bibinfo{year}{2010}\natexlab{}.
\newblock \showarticletitle{Relative Information Completeness}.
\newblock \bibinfo{journal}{\emph{ACM Transactions on Database Systems}}
  \bibinfo{volume}{35}, \bibinfo{number}{4} (\bibinfo{year}{2010}),
  \bibinfo{pages}{1--44}.
\newblock
\href{https://doi.org/10.1145/1862919.1862924}{doi:\nolinkurl{10.1145/1862919.1862924}}

\bibitem[Fan et~al\mbox{.}(2008)]%
        {fan2008cfd}
\bibfield{author}{\bibinfo{person}{Wenfei Fan}, \bibinfo{person}{Floris
  Geerts}, \bibinfo{person}{Xibei Jia}, {and} \bibinfo{person}{Anastasios
  Kementsietsidis}.} \bibinfo{year}{2008}\natexlab{}.
\newblock \showarticletitle{Conditional Functional Dependencies for Capturing
  Data Inconsistencies}.
\newblock \bibinfo{journal}{\emph{ACM Transactions on Database Systems}}
  \bibinfo{volume}{33}, \bibinfo{number}{2} (\bibinfo{year}{2008}),
  \bibinfo{pages}{1--48}.
\newblock
\href{https://doi.org/10.1145/1366102.1366103}{doi:\nolinkurl{10.1145/1366102.1366103}}

\bibitem[Feng et~al\mbox{.}(2025)]%
        {feng2025agentrr}
\bibfield{author}{\bibinfo{person}{Erhu Feng}, \bibinfo{person}{Wenbo Zhou},
  \bibinfo{person}{Zibin Liu}, \bibinfo{person}{Le Chen},
  \bibinfo{person}{Yunpeng Dong}, \bibinfo{person}{Cheng Zhang},
  \bibinfo{person}{Yisheng Zhao}, \bibinfo{person}{Dong Du},
  \bibinfo{person}{Zhichao Hua}, \bibinfo{person}{Yubin Xia}, {and}
  \bibinfo{person}{Haibo Chen}.} \bibinfo{year}{2025}\natexlab{}.
\newblock \bibinfo{title}{Get Experience from Practice: {LLM} Agents with
  Record \& Replay}.
\newblock
\showeprint[arxiv]{2505.17716}~[cs.LG]

\bibitem[Gao et~al\mbox{.}(2024)]%
        {gao2024dailsql}
\bibfield{author}{\bibinfo{person}{Dawei Gao}, \bibinfo{person}{Haibin Wang},
  \bibinfo{person}{Yaliang Li}, \bibinfo{person}{Xiuyu Sun},
  \bibinfo{person}{Yichen Qian}, \bibinfo{person}{Bolin Ding}, {and}
  \bibinfo{person}{Jingren Zhou}.} \bibinfo{year}{2024}\natexlab{}.
\newblock \showarticletitle{Text-to-{SQL} Empowered by Large Language Models: A
  Benchmark Evaluation}.
\newblock \bibinfo{journal}{\emph{Proceedings of the VLDB Endowment}}
  \bibinfo{volume}{17}, \bibinfo{number}{5} (\bibinfo{year}{2024}),
  \bibinfo{pages}{1132--1145}.
\newblock
\href{https://doi.org/10.14778/3641204.3641221}{doi:\nolinkurl{10.14778/3641204.3641221}}

\bibitem[Gupta et~al\mbox{.}(1993)]%
        {gupta1993dred}
\bibfield{author}{\bibinfo{person}{Ashish Gupta},
  \bibinfo{person}{Inderpal~Singh Mumick}, {and} \bibinfo{person}{V.~S.
  Subrahmanian}.} \bibinfo{year}{1993}\natexlab{}.
\newblock \showarticletitle{Maintaining Views Incrementally}. In
  \bibinfo{booktitle}{\emph{Proceedings of the 1993 ACM SIGMOD International
  Conference on Management of Data}}. \bibinfo{publisher}{ACM},
  \bibinfo{pages}{157--166}.
\newblock
\href{https://doi.org/10.1145/170035.170066}{doi:\nolinkurl{10.1145/170035.170066}}

\bibitem[Halevy et~al\mbox{.}(2006)]%
        {halevy2006dataspaces}
\bibfield{author}{\bibinfo{person}{Alon Halevy}, \bibinfo{person}{Michael
  Franklin}, {and} \bibinfo{person}{David Maier}.}
  \bibinfo{year}{2006}\natexlab{}.
\newblock \showarticletitle{Principles of Dataspace Systems}. In
  \bibinfo{booktitle}{\emph{Proceedings of the Twenty-Fifth ACM
  SIGMOD-SIGACT-SIGART Symposium on Principles of Database Systems ({PODS})}}.
  \bibinfo{publisher}{ACM}, \bibinfo{pages}{1--9}.
\newblock
\href{https://doi.org/10.1145/1142351.1142352}{doi:\nolinkurl{10.1145/1142351.1142352}}

\bibitem[Ives et~al\mbox{.}(2008)]%
        {ives2008orchestra}
\bibfield{author}{\bibinfo{person}{Zachary~G. Ives}, \bibinfo{person}{Todd~J.
  Green}, \bibinfo{person}{Grigoris Karvounarakis},
  \bibinfo{person}{Nicholas~E. Taylor}, \bibinfo{person}{Val Tannen},
  \bibinfo{person}{Partha~Pratim Talukdar}, \bibinfo{person}{Marie Jacob},
  {and} \bibinfo{person}{Fernando Pereira}.} \bibinfo{year}{2008}\natexlab{}.
\newblock \showarticletitle{The {ORCHESTRA} Collaborative Data Sharing System}.
\newblock \bibinfo{journal}{\emph{ACM SIGMOD Record}} \bibinfo{volume}{37},
  \bibinfo{number}{3} (\bibinfo{year}{2008}), \bibinfo{pages}{26--32}.
\newblock
\href{https://doi.org/10.1145/1462571.1462577}{doi:\nolinkurl{10.1145/1462571.1462577}}

\bibitem[Jeffery et~al\mbox{.}(2008)]%
        {jeffery2008paygo}
\bibfield{author}{\bibinfo{person}{Shawn~R. Jeffery},
  \bibinfo{person}{Michael~J. Franklin}, {and} \bibinfo{person}{Alon~Y.
  Halevy}.} \bibinfo{year}{2008}\natexlab{}.
\newblock \showarticletitle{Pay-as-you-go User Feedback for Dataspace Systems}.
  In \bibinfo{booktitle}{\emph{Proceedings of the 2008 ACM SIGMOD International
  Conference on Management of Data}}. \bibinfo{publisher}{ACM},
  \bibinfo{pages}{847--860}.
\newblock
\href{https://doi.org/10.1145/1376616.1376701}{doi:\nolinkurl{10.1145/1376616.1376701}}

\bibitem[Kayali et~al\mbox{.}(2025)]%
        {kayali2025goby}
\bibfield{author}{\bibinfo{person}{Moe Kayali}, \bibinfo{person}{Fabian Wenz},
  \bibinfo{person}{Nesime Tatbul}, {and} \bibinfo{person}{{\c{C}}a{\u{g}}atay
  Demiralp}.} \bibinfo{year}{2025}\natexlab{}.
\newblock \showarticletitle{Mind the Data Gap: Bridging {LLMs} to Enterprise
  Data Integration}. In \bibinfo{booktitle}{\emph{15th Conference on Innovative
  Data Systems Research ({CIDR})}}.
\newblock

\bibitem[Kim et~al\mbox{.}(2026)]%
        {kim2026semanticlayer}
\bibfield{author}{\bibinfo{person}{Ha~Jeong Kim}, \bibinfo{person}{Saksonita
  Khoeurn}, {and} \bibinfo{person}{Ye~Ji Yoon}.}
  \bibinfo{year}{2026}\natexlab{}.
\newblock \bibinfo{title}{A Semantic-Layer-Mediated Agent for Natural Language
  to {SQL} over Heterogeneous Enterprise Databases}.
\newblock
\showeprint[arxiv]{2606.31041}~[cs.CL]

\bibitem[Levy(1996)]%
        {levy1996complete}
\bibfield{author}{\bibinfo{person}{Alon~Y. Levy}.}
  \bibinfo{year}{1996}\natexlab{}.
\newblock \showarticletitle{Obtaining Complete Answers from Incomplete
  Databases}. In \bibinfo{booktitle}{\emph{Proceedings of the 22nd
  International Conference on Very Large Data Bases ({VLDB})}}.
  \bibinfo{pages}{402--412}.
\newblock

\bibitem[Li et~al\mbox{.}(2026)]%
        {li2026dataagents}
\bibfield{author}{\bibinfo{person}{Guoliang Li}, \bibinfo{person}{Peiyao Zhou},
  \bibinfo{person}{Xuanhe Zhou}, \bibinfo{person}{Ji Sun},
  \bibinfo{person}{Yuyu Luo}, {and} \bibinfo{person}{Ju Fan}.}
  \bibinfo{year}{2026}\natexlab{}.
\newblock \showarticletitle{Data Agents: Agentic Data Systems}.
\newblock \bibinfo{journal}{\emph{IEEE Transactions on Knowledge and Data
  Engineering}} (\bibinfo{year}{2026}), \bibinfo{pages}{1--14}.
\newblock
\href{https://doi.org/10.1109/TKDE.2026.3736532}{doi:\nolinkurl{10.1109/TKDE.2026.3736532}}

\bibitem[Liu et~al\mbox{.}(2026)]%
        {liu2026agentfirst}
\bibfield{author}{\bibinfo{person}{Shu Liu}, \bibinfo{person}{Soujanya
  Ponnapalli}, \bibinfo{person}{Shreya Shankar}, \bibinfo{person}{Sepanta
  Zeighami}, \bibinfo{person}{Alan Zhu}, \bibinfo{person}{Shubham Agarwal},
  \bibinfo{person}{Ruiqi Chen}, \bibinfo{person}{Samion Suwito},
  \bibinfo{person}{Shuo Yuan}, \bibinfo{person}{Ion Stoica},
  \bibinfo{person}{Matei Zaharia}, \bibinfo{person}{Alvin Cheung},
  \bibinfo{person}{Natacha Crooks}, \bibinfo{person}{Joseph~E. Gonzalez}, {and}
  \bibinfo{person}{Aditya~G. Parameswaran}.} \bibinfo{year}{2026}\natexlab{}.
\newblock \showarticletitle{Supporting Our {AI} Overlords: Redesigning Data
  Systems to be Agent-First}. In \bibinfo{booktitle}{\emph{16th Conference on
  Innovative Data Systems Research ({CIDR})}}.
\newblock

\bibitem[Lu et~al\mbox{.}(2026)]%
        {lu2026proceduralgraphs}
\bibfield{author}{\bibinfo{person}{Yuxing Lu}, \bibinfo{person}{Yicheng Chen},
  \bibinfo{person}{Shanchan Wu}, {and} \bibinfo{person}{Sercan~{\"O}.
  Ar{\i}k}.} \bibinfo{year}{2026}\natexlab{}.
\newblock \bibinfo{title}{Procedural Graphs: Self-Evolving Execution Structures
  for {LLM} Agents}.
\newblock
\showeprint[arxiv]{2609.09153}~[cs.AI]

\bibitem[Luo et~al\mbox{.}(2025)]%
        {luo2025nl2sql}
\bibfield{author}{\bibinfo{person}{Yuyu Luo}, \bibinfo{person}{Guoliang Li},
  \bibinfo{person}{Ju Fan}, \bibinfo{person}{Chengliang Chai}, {and}
  \bibinfo{person}{Nan Tang}.} \bibinfo{year}{2025}\natexlab{}.
\newblock \showarticletitle{Natural Language to {SQL}: State of the Art and
  Open Problems}.
\newblock \bibinfo{journal}{\emph{Proceedings of the VLDB Endowment}}
  \bibinfo{volume}{18}, \bibinfo{number}{12} (\bibinfo{year}{2025}),
  \bibinfo{pages}{5466--5471}.
\newblock
\href{https://doi.org/10.14778/3750601.3750696}{doi:\nolinkurl{10.14778/3750601.3750696}}

\bibitem[Luo et~al\mbox{.}(2026)]%
        {luo2026dataagentstutorial}
\bibfield{author}{\bibinfo{person}{Yuyu Luo}, \bibinfo{person}{Guoliang Li},
  \bibinfo{person}{Ju Fan}, {and} \bibinfo{person}{Nan Tang}.}
  \bibinfo{year}{2026}\natexlab{}.
\newblock \showarticletitle{Data Agents: Levels, State of the Art, and Open
  Problems}. In \bibinfo{booktitle}{\emph{Companion of the 2026 International
  Conference on Management of Data ({SIGMOD} Companion '26)}}.
  \bibinfo{publisher}{ACM}, \bibinfo{pages}{571--579}.
\newblock
\href{https://doi.org/10.1145/3788853.3801878}{doi:\nolinkurl{10.1145/3788853.3801878}}

\bibitem[Maamari et~al\mbox{.}(2024)]%
        {maamari2024deathschemalinking}
\bibfield{author}{\bibinfo{person}{Karime Maamari}, \bibinfo{person}{Fadhil
  Abubaker}, \bibinfo{person}{Daniel Jaroslawicz}, {and} \bibinfo{person}{Amine
  Mhedhbi}.} \bibinfo{year}{2024}\natexlab{}.
\newblock \bibinfo{title}{The Death of Schema Linking? {Text-to-SQL} in the Age
  of Well-Reasoned Language Models}.
\newblock
\showeprint[arxiv]{2408.07702}~[cs.CL]

\bibitem[Madhavan et~al\mbox{.}(2007)]%
        {madhavan2007paygo}
\bibfield{author}{\bibinfo{person}{Jayant Madhavan}, \bibinfo{person}{Shawn~R.
  Jeffery}, \bibinfo{person}{Shirley Cohen}, \bibinfo{person}{Xin~Luna Dong},
  \bibinfo{person}{David Ko}, \bibinfo{person}{Cong Yu}, {and}
  \bibinfo{person}{Alon Halevy}.} \bibinfo{year}{2007}\natexlab{}.
\newblock \showarticletitle{Web-scale Data Integration: You can only afford to
  Pay As You Go}. In \bibinfo{booktitle}{\emph{3rd Biennial Conference on
  Innovative Data Systems Research ({CIDR})}}.
\newblock

\bibitem[Motro(1989)]%
        {motro1989integrity}
\bibfield{author}{\bibinfo{person}{Amihai Motro}.}
  \bibinfo{year}{1989}\natexlab{}.
\newblock \showarticletitle{Integrity = Validity + Completeness}.
\newblock \bibinfo{journal}{\emph{ACM Transactions on Database Systems}}
  \bibinfo{volume}{14}, \bibinfo{number}{4} (\bibinfo{year}{1989}),
  \bibinfo{pages}{480--502}.
\newblock
\href{https://doi.org/10.1145/76902.76904}{doi:\nolinkurl{10.1145/76902.76904}}

\bibitem[Ouyang et~al\mbox{.}(2026)]%
        {ouyang2026reasoningbank}
\bibfield{author}{\bibinfo{person}{Siru Ouyang}, \bibinfo{person}{Jun Yan},
  \bibinfo{person}{I-Hung Hsu}, \bibinfo{person}{Yanfei Chen},
  \bibinfo{person}{Ke Jiang}, \bibinfo{person}{Zifeng Wang},
  \bibinfo{person}{Rujun Han}, \bibinfo{person}{Long Le},
  \bibinfo{person}{Samira Daruki}, \bibinfo{person}{Xiangru Tang},
  \bibinfo{person}{Vishy Tirumalashetty}, \bibinfo{person}{George Lee},
  \bibinfo{person}{Mahsan Rofouei}, \bibinfo{person}{Hangfei Lin},
  \bibinfo{person}{Jiawei Han}, \bibinfo{person}{Chen-Yu Lee}, {and}
  \bibinfo{person}{Tomas Pfister}.} \bibinfo{year}{2026}\natexlab{}.
\newblock \showarticletitle{{ReasoningBank}: Scaling Agent Self-Evolving with
  Reasoning Memory}. In \bibinfo{booktitle}{\emph{International Conference on
  Learning Representations ({ICLR})}}. \bibinfo{pages}{94327--94354}.
\newblock

\bibitem[Pei et~al\mbox{.}(2026)]%
        {pei2026umodel}
\bibfield{author}{\bibinfo{person}{Changhua Pei}, \bibinfo{person}{Zheyuan Li},
  \bibinfo{person}{Zexin Wang}, \bibinfo{person}{Hang Cui},
  \bibinfo{person}{Xiaohui Nie}, \bibinfo{person}{Qi Zhou},
  \bibinfo{person}{Fang Situ}, \bibinfo{person}{Cheng Zhang},
  \bibinfo{person}{Xin Zhang}, \bibinfo{person}{Xidao Wen},
  \bibinfo{person}{Gaogang Xie}, \bibinfo{person}{Jingjing Li}, {and}
  \bibinfo{person}{Dan Pei}.} \bibinfo{year}{2026}\natexlab{}.
\newblock \bibinfo{title}{{UModel}: An Agent-Ready Observability Data Modeling
  Method at Scale}.
\newblock
\showeprint[arxiv]{2606.04799}~[cs.SE]

\bibitem[Poggi et~al\mbox{.}(2008)]%
        {poggi2008linking}
\bibfield{author}{\bibinfo{person}{Antonella Poggi}, \bibinfo{person}{Domenico
  Lembo}, \bibinfo{person}{Diego Calvanese}, \bibinfo{person}{Giuseppe~De
  Giacomo}, \bibinfo{person}{Maurizio Lenzerini}, {and}
  \bibinfo{person}{Riccardo Rosati}.} \bibinfo{year}{2008}\natexlab{}.
\newblock \showarticletitle{Linking Data to Ontologies}.
\newblock In \bibinfo{booktitle}{\emph{Journal on Data Semantics X}}.
  \bibinfo{publisher}{Springer}, \bibinfo{pages}{133--173}.
\newblock
\href{https://doi.org/10.1007/978-3-540-77688-8_5}{doi:\nolinkurl{10.1007/978-3-540-77688-8_5}}

\bibitem[Rahm and Bernstein(2001)]%
        {rahm2001schemamatching}
\bibfield{author}{\bibinfo{person}{Erhard Rahm} {and}
  \bibinfo{person}{Philip~A. Bernstein}.} \bibinfo{year}{2001}\natexlab{}.
\newblock \showarticletitle{A Survey of Approaches to Automatic Schema
  Matching}.
\newblock \bibinfo{journal}{\emph{The {VLDB} Journal}} \bibinfo{volume}{10},
  \bibinfo{number}{4} (\bibinfo{year}{2001}), \bibinfo{pages}{334--350}.
\newblock
\href{https://doi.org/10.1007/s007780100057}{doi:\nolinkurl{10.1007/s007780100057}}

\bibitem[Razniewski et~al\mbox{.}(2013)]%
        {razniewski2013processcompleteness}
\bibfield{author}{\bibinfo{person}{Simon Razniewski}, \bibinfo{person}{Marco
  Montali}, {and} \bibinfo{person}{Werner Nutt}.}
  \bibinfo{year}{2013}\natexlab{}.
\newblock \showarticletitle{Verification of Query Completeness over Processes}.
  In \bibinfo{booktitle}{\emph{Business Process Management ({BPM})}}
  \emph{(\bibinfo{series}{Lecture Notes in Computer Science})}.
  \bibinfo{publisher}{Springer}, \bibinfo{pages}{155--170}.
\newblock
\href{https://doi.org/10.1007/978-3-642-40176-3_13}{doi:\nolinkurl{10.1007/978-3-642-40176-3_13}}

\bibitem[Razniewski and Nutt(2011)]%
        {razniewski2011completeness}
\bibfield{author}{\bibinfo{person}{Simon Razniewski} {and}
  \bibinfo{person}{Werner Nutt}.} \bibinfo{year}{2011}\natexlab{}.
\newblock \showarticletitle{Completeness of Queries over Incomplete Databases}.
\newblock \bibinfo{journal}{\emph{Proceedings of the VLDB Endowment}}
  \bibinfo{volume}{4}, \bibinfo{number}{11} (\bibinfo{year}{2011}),
  \bibinfo{pages}{749--760}.
\newblock
\href{https://doi.org/10.14778/3402707.3402715}{doi:\nolinkurl{10.14778/3402707.3402715}}

\bibitem[Reiter(1978)]%
        {reiter1978closedworld}
\bibfield{author}{\bibinfo{person}{Raymond Reiter}.}
  \bibinfo{year}{1978}\natexlab{}.
\newblock \showarticletitle{On Closed World Data Bases}.
\newblock In \bibinfo{booktitle}{\emph{Logic and Data Bases}},
  \bibfield{editor}{\bibinfo{person}{Herv{\'e} Gallaire} {and}
  \bibinfo{person}{Jack Minker}} (Eds.). \bibinfo{publisher}{Plenum Press},
  \bibinfo{pages}{55--76}.
\newblock
\href{https://doi.org/10.1007/978-1-4684-3384-5_3}{doi:\nolinkurl{10.1007/978-1-4684-3384-5_3}}

\bibitem[Schmidhuber(2007)]%
        {schmidhuber2007godel}
\bibfield{author}{\bibinfo{person}{J{\"u}rgen Schmidhuber}.}
  \bibinfo{year}{2007}\natexlab{}.
\newblock \showarticletitle{G{\"o}del Machines: Fully Self-Referential Optimal
  Universal Self-Improvers}.
\newblock In \bibinfo{booktitle}{\emph{Artificial General Intelligence}}.
  \bibinfo{publisher}{Springer}, \bibinfo{pages}{199--226}.
\newblock
\href{https://doi.org/10.1007/978-3-540-68677-4_7}{doi:\nolinkurl{10.1007/978-3-540-68677-4_7}}

\bibitem[Sequeda et~al\mbox{.}(2024)]%
        {sequeda2024kgrole}
\bibfield{author}{\bibinfo{person}{Juan Sequeda}, \bibinfo{person}{Dean
  Allemang}, {and} \bibinfo{person}{Bryon Jacob}.}
  \bibinfo{year}{2024}\natexlab{}.
\newblock \showarticletitle{A Benchmark to Understand the Role of Knowledge
  Graphs on Large Language Model's Accuracy for Question Answering on
  Enterprise {SQL} Databases}. In \bibinfo{booktitle}{\emph{Proceedings of the
  7th Joint Workshop on Graph Data Management Experiences \& Systems ({GRADES})
  and Network Data Analytics ({NDA})}}. \bibinfo{publisher}{ACM},
  \bibinfo{pages}{1--12}.
\newblock
\href{https://doi.org/10.1145/3661304.3661901}{doi:\nolinkurl{10.1145/3661304.3661901}}

\bibitem[Sheng et~al\mbox{.}(2012)]%
        {sheng2012crawling}
\bibfield{author}{\bibinfo{person}{Cheng Sheng}, \bibinfo{person}{Nan Zhang},
  \bibinfo{person}{Yufei Tao}, {and} \bibinfo{person}{Xin Jin}.}
  \bibinfo{year}{2012}\natexlab{}.
\newblock \showarticletitle{Optimal Algorithms for Crawling a Hidden Database
  in the Web}.
\newblock \bibinfo{journal}{\emph{Proceedings of the VLDB Endowment}}
  \bibinfo{volume}{5}, \bibinfo{number}{11} (\bibinfo{year}{2012}),
  \bibinfo{pages}{1112--1123}.
\newblock
\href{https://doi.org/10.14778/2350229.2350232}{doi:\nolinkurl{10.14778/2350229.2350232}}

\bibitem[Shinn et~al\mbox{.}(2023)]%
        {shinn2023reflexion}
\bibfield{author}{\bibinfo{person}{Noah Shinn}, \bibinfo{person}{Federico
  Cassano}, \bibinfo{person}{Ashwin Gopinath}, \bibinfo{person}{Karthik
  Narasimhan}, {and} \bibinfo{person}{Shunyu Yao}.}
  \bibinfo{year}{2023}\natexlab{}.
\newblock \showarticletitle{Reflexion: Language Agents with Verbal
  Reinforcement Learning}. In \bibinfo{booktitle}{\emph{Advances in Neural
  Information Processing Systems ({NeurIPS})}}, Vol.~\bibinfo{volume}{36}.
  \bibinfo{publisher}{Curran Associates, Inc.}, \bibinfo{pages}{8634--8652}.
\newblock
\href{https://doi.org/10.52202/075280-0377}{doi:\nolinkurl{10.52202/075280-0377}}

\bibitem[Stonebraker et~al\mbox{.}(2013)]%
        {stonebraker2013datatamer}
\bibfield{author}{\bibinfo{person}{Michael Stonebraker},
  \bibinfo{person}{Daniel Bruckner}, \bibinfo{person}{Ihab~F. Ilyas},
  \bibinfo{person}{George Beskales}, \bibinfo{person}{Mitch Cherniack},
  \bibinfo{person}{Stan Zdonik}, \bibinfo{person}{Alexander Pagan}, {and}
  \bibinfo{person}{Shan Xu}.} \bibinfo{year}{2013}\natexlab{}.
\newblock \showarticletitle{Data Curation at Scale: The {Data Tamer} System}.
  In \bibinfo{booktitle}{\emph{6th Biennial Conference on Innovative Data
  Systems Research ({CIDR})}}.
\newblock

\bibitem[Wang et~al\mbox{.}(2024)]%
        {wang2024voyager}
\bibfield{author}{\bibinfo{person}{Guanzhi Wang}, \bibinfo{person}{Yuqi Xie},
  \bibinfo{person}{Yunfan Jiang}, \bibinfo{person}{Ajay Mandlekar},
  \bibinfo{person}{Chaowei Xiao}, \bibinfo{person}{Yuke Zhu},
  \bibinfo{person}{Linxi Fan}, {and} \bibinfo{person}{Anima Anandkumar}.}
  \bibinfo{year}{2024}\natexlab{}.
\newblock \showarticletitle{Voyager: An Open-Ended Embodied Agent with Large
  Language Models}.
\newblock \bibinfo{journal}{\emph{Transactions on Machine Learning Research}}
  (\bibinfo{year}{2024}).
\newblock
\showISSN{2835-8856}

\bibitem[Wang et~al\mbox{.}(2026)]%
        {wang2026fdabench}
\bibfield{author}{\bibinfo{person}{Ziting Wang}, \bibinfo{person}{Shize Zhang},
  \bibinfo{person}{Haitao Yuan}, \bibinfo{person}{Jinwei Zhu},
  \bibinfo{person}{Wei Dong}, {and} \bibinfo{person}{Gao Cong}.}
  \bibinfo{year}{2026}\natexlab{}.
\newblock \showarticletitle{{FDABench}: A Benchmark for Data Agents on
  Analytical Queries over Heterogeneous Data}. In
  \bibinfo{booktitle}{\emph{Proceedings of the 32nd ACM SIGKDD Conference on
  Knowledge Discovery and Data Mining V.2 ({KDD} '26)}}.
  \bibinfo{publisher}{ACM}, \bibinfo{pages}{9985--9996}.
\newblock
\href{https://doi.org/10.1145/3770855.3817454}{doi:\nolinkurl{10.1145/3770855.3817454}}

\bibitem[Xiao et~al\mbox{.}(2018)]%
        {xiao2018obdasurvey}
\bibfield{author}{\bibinfo{person}{Guohui Xiao}, \bibinfo{person}{Diego
  Calvanese}, \bibinfo{person}{Roman Kontchakov}, \bibinfo{person}{Domenico
  Lembo}, \bibinfo{person}{Antonella Poggi}, \bibinfo{person}{Riccardo Rosati},
  {and} \bibinfo{person}{Michael Zakharyaschev}.}
  \bibinfo{year}{2018}\natexlab{}.
\newblock \showarticletitle{Ontology-Based Data Access: A Survey}. In
  \bibinfo{booktitle}{\emph{Proceedings of the Twenty-Seventh International
  Joint Conference on Artificial Intelligence ({IJCAI})}}.
  \bibinfo{pages}{5511--5519}.
\newblock
\href{https://doi.org/10.24963/ijcai.2018/777}{doi:\nolinkurl{10.24963/ijcai.2018/777}}

\bibitem[Yadav et~al\mbox{.}(2026)]%
        {yadav2026enzyme}
\bibfield{author}{\bibinfo{person}{Ritwik Yadav}, \bibinfo{person}{Supun
  Abeysinghe}, \bibinfo{person}{Min Yang}, \bibinfo{person}{Jeffrey Helt},
  \bibinfo{person}{Manuel Ung}, \bibinfo{person}{Yuhong Chen},
  \bibinfo{person}{Melody Hu}, \bibinfo{person}{William Wei},
  \bibinfo{person}{Yiming Yang}, \bibinfo{person}{Tom van Bussel},
  \bibinfo{person}{Sourav Chatterji}, \bibinfo{person}{Indrajit Roy},
  \bibinfo{person}{Paul Lappas}, \bibinfo{person}{Yannis Papakonstantinou},
  \bibinfo{person}{Tahir Fayyaz}, \bibinfo{person}{Bilal Aslam},
  \bibinfo{person}{Ross Bunker}, \bibinfo{person}{Michael Armbrust}, {and}
  \bibinfo{person}{Shrikanth Shankar}.} \bibinfo{year}{2026}\natexlab{}.
\newblock \showarticletitle{Enzyme: Incremental View Maintenance for Data
  Engineering}. In \bibinfo{booktitle}{\emph{Companion of the 2026
  International Conference on Management of Data ({SIGMOD} Companion '26)}}.
  \bibinfo{publisher}{ACM}, \bibinfo{pages}{490--503}.
\newblock
\href{https://doi.org/10.1145/3788853.3803098}{doi:\nolinkurl{10.1145/3788853.3803098}}

\bibitem[Yao et~al\mbox{.}(2023)]%
        {yao2023react}
\bibfield{author}{\bibinfo{person}{Shunyu Yao}, \bibinfo{person}{Jeffrey Zhao},
  \bibinfo{person}{Dian Yu}, \bibinfo{person}{Nan Du}, \bibinfo{person}{Izhak
  Shafran}, \bibinfo{person}{Karthik Narasimhan}, {and} \bibinfo{person}{Yuan
  Cao}.} \bibinfo{year}{2023}\natexlab{}.
\newblock \showarticletitle{{ReAct}: Synergizing Reasoning and Acting in
  Language Models}. In \bibinfo{booktitle}{\emph{International Conference on
  Learning Representations ({ICLR})}}.
\newblock

\bibitem[Zhang et~al\mbox{.}(2026a)]%
        {zhang2026coevoskills}
\bibfield{author}{\bibinfo{person}{Hanrong Zhang}, \bibinfo{person}{Shicheng
  Fan}, \bibinfo{person}{Henry~Peng Zou}, \bibinfo{person}{Yankai Chen},
  \bibinfo{person}{Zhenting Wang}, \bibinfo{person}{Jiayu Zhou},
  \bibinfo{person}{Chengze Li}, \bibinfo{person}{Wei-Chieh Huang},
  \bibinfo{person}{Yifei Yao}, \bibinfo{person}{Kening Zheng},
  \bibinfo{person}{Xue Liu}, \bibinfo{person}{Xiaoxiao Li}, {and}
  \bibinfo{person}{Philip~S. Yu}.} \bibinfo{year}{2026}\natexlab{a}.
\newblock \showarticletitle{{CoEvoSkills}: Self-Evolving Agent Skills via
  Co-Evolutionary Verification}. In \bibinfo{booktitle}{\emph{Conference on
  Language Modeling ({COLM})}}.
\newblock

\bibitem[Zhang et~al\mbox{.}(2025)]%
        {zhang2025aiopssurvey}
\bibfield{author}{\bibinfo{person}{Lingzhe Zhang}, \bibinfo{person}{Tong Jia},
  \bibinfo{person}{Mengxi Jia}, \bibinfo{person}{Yifan Wu},
  \bibinfo{person}{Aiwei Liu}, \bibinfo{person}{Yong Yang},
  \bibinfo{person}{Zhonghai Wu}, \bibinfo{person}{Xuming Hu},
  \bibinfo{person}{Philip Yu}, {and} \bibinfo{person}{Ying Li}.}
  \bibinfo{year}{2025}\natexlab{}.
\newblock \showarticletitle{A Survey of {AIOps} in the Era of Large Language
  Models}.
\newblock \bibinfo{journal}{\emph{Comput. Surveys}} \bibinfo{volume}{58},
  \bibinfo{number}{2} (\bibinfo{year}{2025}), \bibinfo{pages}{1--35}.
\newblock
\href{https://doi.org/10.1145/3746635}{doi:\nolinkurl{10.1145/3746635}}

\bibitem[Zhang et~al\mbox{.}(2026b)]%
        {zhang2026ace}
\bibfield{author}{\bibinfo{person}{Qizheng Zhang}, \bibinfo{person}{Changran
  Hu}, \bibinfo{person}{Shubhangi Upasani}, \bibinfo{person}{Boyuan Ma},
  \bibinfo{person}{Fenglu Hong}, \bibinfo{person}{Vamsidhar Kamanuru},
  \bibinfo{person}{Jay Rainton}, \bibinfo{person}{Chen Wu},
  \bibinfo{person}{Mengmeng Ji}, \bibinfo{person}{Hanchen Li},
  \bibinfo{person}{Urmish Thakker}, \bibinfo{person}{James~Y. Zou}, {and}
  \bibinfo{person}{Kunle Olukotun}.} \bibinfo{year}{2026}\natexlab{b}.
\newblock \showarticletitle{Agentic Context Engineering: Evolving Contexts for
  Self-Improving Language Models}. In \bibinfo{booktitle}{\emph{International
  Conference on Learning Representations ({ICLR})}}.
  \bibinfo{pages}{86069--86100}.
\newblock

\bibitem[Zhang et~al\mbox{.}(2026c)]%
        {zhang2026oak}
\bibfield{author}{\bibinfo{person}{Xiaohui Zhang}, \bibinfo{person}{Zequn Sun},
  \bibinfo{person}{Chengyuan Yang}, \bibinfo{person}{Yuanning Cui},
  \bibinfo{person}{Lingbing Guo}, {and} \bibinfo{person}{Wei Hu}.}
  \bibinfo{year}{2026}\natexlab{c}.
\newblock \bibinfo{title}{Toward Effective and Reliable {LLM} Agents via
  Dynamic Ontology}.
\newblock
\showeprint[arxiv]{2608.22974}~[cs.AI]

\bibitem[Zhou et~al\mbox{.}(2025)]%
        {zhou2025memento}
\bibfield{author}{\bibinfo{person}{Huichi Zhou}, \bibinfo{person}{Yihang Chen},
  \bibinfo{person}{Siyuan Guo}, \bibinfo{person}{Xue Yan},
  \bibinfo{person}{Kin~Hei Lee}, \bibinfo{person}{Zihan Wang},
  \bibinfo{person}{Ka~Yiu Lee}, \bibinfo{person}{Guchun Zhang},
  \bibinfo{person}{Kun Shao}, \bibinfo{person}{Linyi Yang}, {and}
  \bibinfo{person}{Jun Wang}.} \bibinfo{year}{2025}\natexlab{}.
\newblock \bibinfo{title}{Memento: Fine-tuning {LLM} Agents without Fine-tuning
  {LLMs}}.
\newblock
\showeprint[arxiv]{2508.16153}~[cs.LG]

\bibitem[Zhou et~al\mbox{.}(2026)]%
        {zhou2026dbaiops}
\bibfield{author}{\bibinfo{person}{Wei Zhou}, \bibinfo{person}{Peng Sun},
  \bibinfo{person}{Xuanhe Zhou}, \bibinfo{person}{Qianglei Zang},
  \bibinfo{person}{Ji Xu}, \bibinfo{person}{Tieying Zhang},
  \bibinfo{person}{Guoliang Li}, {and} \bibinfo{person}{Fan Wu}.}
  \bibinfo{year}{2026}\natexlab{}.
\newblock \showarticletitle{{DBAIOps}: A Reasoning {LLM}-Enhanced Database
  Operation and Maintenance System using Knowledge Graphs}.
\newblock \bibinfo{journal}{\emph{Proceedings of the VLDB Endowment}}
  \bibinfo{volume}{19}, \bibinfo{number}{6} (\bibinfo{year}{2026}),
  \bibinfo{pages}{1319--1331}.
\newblock
\href{https://doi.org/10.14778/3797919.3797937}{doi:\nolinkurl{10.14778/3797919.3797937}}

\bibitem[Zhu et~al\mbox{.}(2017)]%
        {zhu2017autojoin}
\bibfield{author}{\bibinfo{person}{Erkang Zhu}, \bibinfo{person}{Yeye He},
  {and} \bibinfo{person}{Surajit Chaudhuri}.} \bibinfo{year}{2017}\natexlab{}.
\newblock \showarticletitle{Auto-Join: Joining Tables by Leveraging
  Transformations}.
\newblock \bibinfo{journal}{\emph{Proceedings of the VLDB Endowment}}
  \bibinfo{volume}{10}, \bibinfo{number}{10} (\bibinfo{year}{2017}),
  \bibinfo{pages}{1034--1045}.
\newblock
\href{https://doi.org/10.14778/3115404.3115409}{doi:\nolinkurl{10.14778/3115404.3115409}}

\bibitem[Zhu et~al\mbox{.}(2026)]%
        {zhu2026rsiagent}
\bibfield{author}{\bibinfo{person}{Sibo Zhu}, \bibinfo{person}{Shicheng Fan},
  \bibinfo{person}{Xinyue Wang}, \bibinfo{person}{Wenyi Wu},
  \bibinfo{person}{Kun Zhou}, {and} \bibinfo{person}{Biwei Huang}.}
  \bibinfo{year}{2026}\natexlab{}.
\newblock \bibinfo{title}{{RSIAgent}: Autonomous Exploration for Recursive
  Self-improvement in New Environments}.
\newblock
\showeprint[arxiv]{2609.15364}~[cs.AI]

\end{thebibliography}

\end{document}